\documentclass[11pt]{article}
\usepackage[margin=1in]{geometry}
\usepackage{amsmath,amssymb,amsthm}
\usepackage{graphicx}
\usepackage{booktabs}
\usepackage{xcolor}
\usepackage{listings}
\usepackage[font=small]{caption}
\usepackage[colorlinks=true,linkcolor=blue,citecolor=blue,urlcolor=blue]{hyperref}
\graphicspath{{./}}

\newtheorem{theorem}{Theorem}
\newtheorem{lemma}{Lemma}
\newtheorem{corollary}{Corollary}
\newtheorem{proposition}{Proposition}

\newcommand{\tr}{\operatorname{tr}}
\newcommand{\cB}{\mathcal{B}}
\newcommand{\cR}{\mathcal{R}}
\newcommand{\vphi}{\varphi}
\newcommand{\cD}{\boldsymbol{\mathcal{D}}}
\newcommand{\eps}{\boldsymbol\varepsilon}
\newcommand{\sig}{\boldsymbol\sigma}
\newcommand{\dd}{\cdot\!\cdot}
\definecolor{blockA}{HTML}{1F5FA8}
\definecolor{blockB}{HTML}{C0392B}
\definecolor{blockC}{HTML}{1E7D45}
\newcommand{\HS}{\mathrm{HS}}
\newcommand{\BM}{\mathrm{BM}}
\newcommand{\bA}[1]{\textcolor{blockA}{#1}}
\newcommand{\bB}[1]{\textcolor{blockB}{#1}}
\newcommand{\bC}[1]{\textcolor{blockC}{#1}}
\newcommand{\z}{\textcolor{black!35}{\cdot}}
\newcommand{\sixmat}[1]{\mbox{\small$\arraycolsep=4pt\renewcommand{\arraystretch}{1.35}\left(\begin{array}{cccccc}#1\end{array}\right)$}}

\title{The bulk and shear moduli of three-dimensional\\ two-phase elastic isotropic composites:\\ the $G$-closure bounds and their attainability}
\author{L.~V.~Gibiansky\\ \small QuantPharm LLC,\\ \small North Potomac, MD, USA}
\date{December 2026}

\hypersetup{pdftitle={The bulk and shear moduli of three-dimensional two-phase elastic isotropic composites: the G-closure bounds and their attainability},pdfauthor={L. V. Gibiansky}}
\begin{document}
\emergencystretch=1.5em
\maketitle

\begin{abstract}
We consider the pairs $(\kappa_*,\mu_*)$ of the effective bulk and shear moduli of three-dimensional isotropic composites of
two isotropic elastic phases taken in any proportion, that is, the isotropic part of the $G$-closure.  For badly ordered phases,
when one phase has the larger bulk modulus and the other one the larger shear modulus, we find this set completely: it is the closed region
between two hyperbolas, the curves of the Hashin--Shtrikman composites, and all its points are attained by laminates.  For many pairs of phases
this follows from the bounds of Berryman and Milton (1988); our proof holds for all pairs.  For well-ordered phases we prove that the set lies between two hyperbolas too,
given in closed form up to one root of a polynomial of degree four.  If the bulk moduli of the phases are close enough, they are again the curves
of the Hashin--Shtrikman composites, and the set is found completely.  Otherwise at least one of the two curves is not known to be attained.
The bounds are proved by the translation method.  We compare them numerically with laminates and other composites.
For phases with the Poisson ratio $0.3$ and the stiffness ratio $10$ laminates come closest to both curves.  The structures found attain about $90$ per cent of the area of the bound,
and differ from it by at most $6.5$ per cent (lower curve) and $7.4$ per cent (upper curve) of the shear modulus.  For some other pairs composites that are not laminates come closer to a part of the lower curve
than all laminates found, so laminates may not be enough to describe the whole set.
Following the ideas of Sigmund (2000), we also found several new composites with the extreme bulk modulus.  They consist of polyhedral cores of one phase, flat walls made of laminates, rods, which can be made of extruded planar structures of Sigmund, and nodes of the other phase.
\end{abstract}

\section{Introduction}\label{sec:intro}
Which pairs $(\kappa_*,\mu_*)$ of a bulk and a shear modulus can be obtained by mixing two given isotropic elastic materials into an
isotropic composite?  If the volume fractions are prescribed, the pairs form the isotropic part of the $G_m$-closure.  If they are free, the
pairs form the isotropic part of the $G$-closure, in the terminology of Lurie and Cherkaev~\cite{LC84,LC84a}.  In this paper we study the second
set, in three dimensions.

For prescribed volume fractions, $\kappa_*$ and $\mu_*$ are restricted by the bounds of Hashin and Shtrikman~\cite{HS63}, Hill~\cite{Hill63}
and Walpole~\cite{Walpole66}, and the pair is restricted by the coupled bounds of Berryman and Milton~\cite{BM88}.  Milton~\cite{Milton21}
listed better coupled bounds as an open problem.  Such bounds were obtained recently by the translation method, with six loadings and translations that are invariant
under rotations: first by Kern~\cite{Kern26}, numerically and in one case in closed form, and then in~\cite{Gm3D}, where one formula gives the
bound for all moduli.  It is not known whether these bounds are attained, except at the Hashin--Shtrikman points.  Kern notes that bounds for free volume fractions
 follow by taking the union over all volume fractions.  Here we find this union in closed form, prove the resulting bound directly, without the bounds
for prescribed volume fractions, and find cases in which it is attained everywhere.  The union is found by the method of~\cite{GL93,GL97}, where it was used for the complex moduli of viscoelastic composites.

The set for free volume fractions is simpler than the sets for prescribed ones.  In two dimensions it was studied in~\cite{G2D}, on the basis of the coupled bounds
of~\cite{CG93} (see also~\cite{Gibiansky99} and \cite[Sect.~16.2]{CherkaevBook}).  The present paper is the three-dimensional companion of~\cite{G2D}, and the two papers can be read independently.  Our main results are the following.
\begin{enumerate}
\item \emph{Badly ordered phases} (Theorem~\ref{th:badly}).  The isotropic part of the $G$-closure is the closed region between two hyperbolas, the
curves of the Hashin--Shtrikman composites (laminates of rank six, Section~\ref{sec:HS}) with one or the other phase as the matrix.  The same is true in two dimensions~\cite{G2D}.  For many
but not all pairs of phases this already follows from the bounds of Berryman and Milton (Section~\ref{sec:union}).
\item \emph{Well-ordered phases} (Theorem~\ref{th:direct}).  The isotropic part of the $G$-closure lies between two hyperbolas given in closed form up to one root of a
polynomial of degree four. Two explicit polynomial inequalities say when the two curves are again those of the
Hashin--Shtrikman composites.  Then the bound is attained everywhere, and the isotropic part of the $G$-closure is known.  In two dimensions this never
happens for well-ordered phases~\cite{G2D}.
\item \emph{Attainability for the other well-ordered phases}.  When at least one of the two curves is not a curve of the Hashin--Shtrikman composites, it is not known whether the bound is attained.  We compare it numerically with laminates and with periodic structures whose bulk modulus is that of the Hashin--Shtrikman composites.
For a pair of phases with the Poisson ratio $0.3$ and the stiffness ratio $10$ the laminates come closest to the bound.  The structures that we found attain about $90$ per cent of the area of the bound, and the largest difference between the bound and these structures is $6.5$ per cent (lower curve) and $7.4$ per cent (upper curve) of the shear modulus.  For some other pairs composites that are not laminates come closer to a part of the lower curve 
than all laminates found, so laminates may not be enough to describe the whole set.
\item \emph{New composites with the extreme bulk modulus} (Section~\ref{sec:khs}).  Sigmund~\cite{Sigmund00} found periodic structures whose bulk modulus equals the Hashin--Shtrikman bound.  We generalise his ideas and construct such a structure for every tiling of the space by Voronoi cells.  The cells, moved apart, are the cores of one phase.
The space between them is filled by flat walls made of laminates, rods, which can be made of extruded planar structures of Sigmund, and nodes of the other phase.
\end{enumerate}

\section{The setting and the main results}\label{sec:setting}
\subsection{Basic equations and notation}\label{sec:basic}
Let $\eps$ be the strain and $\sig$ the stress,
\begin{equation}\label{eq:elast}
\eps=\tfrac12\bigl(\nabla\boldsymbol u+(\nabla\boldsymbol u)^T\bigr),\qquad\nabla\cdot\sig=0,\quad\sig=\sig^T,\qquad\sig=\boldsymbol C(\kappa,\mu)\dd\eps,
\end{equation}
where $\boldsymbol u$ is the displacement, and $\kappa$ and $\mu$ are the bulk and the shear moduli.  In the space of the symmetric tensors we take the orthonormal basis
\begin{equation}\label{eq:basis}
\begin{gathered}
\boldsymbol a_1=\tfrac1{\sqrt3}(\boldsymbol{ii}+\boldsymbol{jj}+\boldsymbol{kk}),\qquad\boldsymbol a_2=\tfrac1{\sqrt6}(2\boldsymbol{ii}-\boldsymbol{jj}-\boldsymbol{kk}),\qquad
\boldsymbol a_3=\tfrac1{\sqrt2}(\boldsymbol{ij}+\boldsymbol{ji}),\\
\boldsymbol a_4=\tfrac1{\sqrt2}(\boldsymbol{ik}+\boldsymbol{ki}),\qquad\boldsymbol a_5=\tfrac1{\sqrt2}(\boldsymbol{jj}-\boldsymbol{kk}),\qquad\boldsymbol a_6=\tfrac1{\sqrt2}(\boldsymbol{jk}+\boldsymbol{kj}),
\end{gathered}
\end{equation}
where $\boldsymbol i$, $\boldsymbol j$, $\boldsymbol k$ are the unit vectors of the axes: $\boldsymbol a_1$ is hydrostatic, and $\boldsymbol a_2,\dots,\boldsymbol a_6$ are five orthogonal shears.  In this basis the tensors of rigidity and of compliance are diagonal matrices of order six,
\begin{equation}\label{eq:CS}
\boldsymbol C(\kappa,\mu)=\operatorname{diag}(3\kappa,\,2\mu,\,2\mu,\,2\mu,\,2\mu,\,2\mu),\qquad
\boldsymbol S=\boldsymbol C^{-1}=\operatorname{diag}\bigl(\tfrac1{3\kappa},\,\tfrac1{2\mu},\,\tfrac1{2\mu},\,\tfrac1{2\mu},\,\tfrac1{2\mu},\,\tfrac1{2\mu}\bigr).
\end{equation}
The energy is $\eps\dd\boldsymbol C\dd\eps$ as a form of strains and $\sig\dd\boldsymbol S\dd\sig$ as a form of stresses.  We denote by $\langle\cdot\rangle$ the average over the composite.  The effective tensor $\boldsymbol C_*$, $\boldsymbol S_*=\boldsymbol C_*^{-1}$, is defined by
\begin{equation}\label{eq:eff}
\langle\eps\dd\boldsymbol C\dd\eps\rangle=\langle\eps\rangle\dd\boldsymbol C_*\dd\langle\eps\rangle,\qquad
\langle\sig\dd\boldsymbol S\dd\sig\rangle=\langle\sig\rangle\dd\boldsymbol S_*\dd\langle\sig\rangle .
\end{equation}
For an isotropic composite $\boldsymbol C_*=\boldsymbol C(\kappa_*,\mu_*)$.

The phases~1 and~2 have the moduli $(\kappa_1,\mu_1)$ and $(\kappa_2,\mu_2)$, all positive, and we number them so that $\kappa_1>\kappa_2$.  The phases are
\emph{well ordered} if $\mu_1>\mu_2$ and \emph{badly ordered} if $\mu_1<\mu_2$.   (In~\cite{Gm3D} the phases are called $a$ and $b$, and $a$ is the phase with the larger shear modulus.)
We define the set $G$ as the isotropic part of the $G$-closure: the set of the pairs $(\kappa_*,\mu_*)$ of the isotropic effective tensors of composites of the
two phases with any volume fractions $f_1+f_2=1$, $0\le f_1\le1$. 

In the plane of the moduli the phases are represented by the two \emph{phase points} $(\kappa_1,\mu_1)$ and $(\kappa_2,\mu_2)$.  
When $\kappa_1=\kappa_2$ or $\mu_1=\mu_2$, the set $G$ is the segment of the straight line between the two phase points.

\subsection{The Hashin--Shtrikman composites}\label{sec:HS}
For every volume fraction a core of phase $i$ laminated six times with layers of the matrix phase $j$, with the normals along the six axes of a regular icosahedron and equal weights, is isotropic and has the moduli~\cite{FM86} (see also~\cite{Avellaneda87b} and \cite[Sect.~23.5]{MiltonBook})
\begin{equation}\label{eq:HS}
\begin{gathered}
\kappa_*=\kappa_j+f_i\Bigl[\frac1{\kappa_i-\kappa_j}+\frac{f_j}{\kappa_j+\frac43\mu_j}\Bigr]^{-1},\qquad
\mu_*=\mu_j+f_i\Bigl[\frac1{\mu_i-\mu_j}+\frac{f_j}{M_j}\Bigr]^{-1},\\
M_j=\frac{5\mu_j(3\kappa_j+4\mu_j)}{6(\kappa_j+2\mu_j)} .
\end{gathered}
\end{equation}
We call these rank-6 laminates the \emph{HS composites} with matrix $j$.

\subsection{The main results}\label{sec:main}
Every hyperbola in the plane $(\kappa_*,\mu_*)$ that passes through the two phase points and has the asymptotes parallel to the axes is given, with a constant $c$, by the equation
\begin{equation}\label{eq:curve}
\mu_*=\mu_2+(\mu_1-\mu_2)\,\frac{t_\kappa}{t_\kappa+c\,(1-t_\kappa)},\qquad t_\kappa=\frac{\kappa_*-\kappa_2}{\kappa_1-\kappa_2} .
\end{equation}
It passes also through a point $(\kappa_0,\mu_0)$ if
\begin{equation}\label{eq:c0}
c=\frac{(\kappa_0-\kappa_2)(\mu_1-\mu_0)}{(\kappa_1-\kappa_0)(\mu_0-\mu_2)} .
\end{equation}
The bound for the set $G$ is the region between two such hyperbolas, the \emph{lower curve} and the \emph{upper curve}, for $\kappa_2\le\kappa_*\le\kappa_1$ (Fig.~\ref{fig:bounds}c,\,d).  Table~\ref{tab:third} gives the \emph{third point} $(\kappa_0,\mu_0)$ of each curve.

\begin{table}[htbp]\centering\small
\caption{The bound: the third points $(\kappa_0,\mu_0)$ of the two hyperbolas~\eqref{eq:curve}.  The conditions are given in~\eqref{eq:HSl}--\eqref{eq:BMu}; those of the cases~1 and~2 exclude each other.  The polynomials $P_\mp$, $Q_\mp$, $\Phi_\mp$ are given in~\eqref{eq:PQm}--\eqref{eq:Phi}.}\label{tab:third}
\setlength{\tabcolsep}{5pt}
\begin{tabular}{lllll}
\toprule
phases & curve & case & $\kappa_0$ & $\mu_0$\\
\midrule
badly ordered & lower & always & $-\frac43\mu_1$ & $-\dfrac{\mu_1(9\kappa_1+8\mu_1)}{6(\kappa_1+2\mu_1)}$\\[9pt]
 & upper & always & $-\frac43\mu_2$ & $-\dfrac{\mu_2(9\kappa_2+8\mu_2)}{6(\kappa_2+2\mu_2)}$\\[7pt]
\midrule
well ordered & lower & 1. (\ref{eq:HSl}) holds & $-\frac43\mu_2$ & $-\dfrac{\mu_2(9\kappa_2+8\mu_2)}{6(\kappa_2+2\mu_2)}$\\[9pt]
 & & 2. (\ref{eq:BMl}) holds & $-\frac43\mu_1$ & $-\dfrac{48\kappa_1\mu_2+56\mu_1\mu_2+15\kappa_1\mu_1}{2(21\kappa_1+2\mu_1+40\mu_2)}$\\[9pt]
 & & 3. otherwise; $s$ is the only & $-\frac43\mu_s$ & $-\dfrac{P_-(s)}{2Q_-(s)}$\\
 & & \phantom{3. }root of $\Phi_-$ in $(0,1)$ & & \\[4pt]
\cmidrule(l){2-5}
 & upper & 1. (\ref{eq:HSu}) holds & $-\frac43\mu_1$ & $-\dfrac{\mu_1(9\kappa_1+8\mu_1)}{6(\kappa_1+2\mu_1)}$\\[9pt]
 & & 2. (\ref{eq:BMu}) holds & $-\frac43\mu_2$ & $-\dfrac{48\kappa_2\mu_1+56\mu_1\mu_2+15\kappa_2\mu_2}{2(21\kappa_2+2\mu_2+40\mu_1)}$\\[9pt]
 & & 3. otherwise; $s$ is the only & $-\frac43\mu_s$ & $-\dfrac{P_+(s)}{2Q_+(s)}$\\
 & & \phantom{3. }root of $\Phi_+$ in $(0,1)$ & & \\[4pt]
\bottomrule
\end{tabular}
\end{table}

For well-ordered phases let $\Delta_\kappa=\kappa_1-\kappa_2$, $\Delta_\mu=\mu_1-\mu_2$, and
\begin{equation}\label{eq:ER}
\begin{gathered}
E=3\kappa_1(3\mu_1+4\mu_2)+4\mu_2(5\mu_1+2\mu_2),\qquad H=21\kappa_2(\mu_1+\mu_2)+8\mu_1(3\mu_1+4\mu_2),\\
R_-=(3\kappa_2+8\mu_2)^2\Delta_\mu+42\mu_2^2\Delta_\kappa+9(\kappa_2+2\mu_2)\Delta_\kappa\Delta_\mu,\\
R_+=(3\kappa_1+8\mu_1)^2\Delta_\mu+42\mu_1^2\Delta_\kappa-9(\kappa_1+2\mu_1)\Delta_\kappa\Delta_\mu .
\end{gathered}
\end{equation}
The conditions are, for the lower curve,
\begin{gather}
\begin{aligned}
&6\Delta_\kappa(6\kappa_2\mu_1+9\kappa_2\mu_2+12\mu_1\mu_2+8\mu_2^2)\,E\\
&\quad\le\ (3\kappa_1+4\mu_2)\bigl[(3\kappa_2+4\mu_2)R_-+36\mu_2(5\kappa_2+12\mu_2)\Delta_\kappa\Delta_\mu\bigr],
\end{aligned}\label{eq:HSl}\\[6pt]
\begin{aligned}
&6\mu_2\Delta_\kappa(3\kappa_2+4\mu_2)(57\kappa_1\mu_1+48\kappa_1\mu_2+136\mu_1\mu_2+4\mu_1^2)(3\kappa_1\mu_1+18\kappa_1\mu_2+12\mu_1\mu_2+16\mu_2^2)\\
&\quad\ge\ (3\kappa_1+4\mu_1)(3\kappa_2+4\mu_1)\bigl[E\,R_--12\mu_2(114\kappa_1\mu_2-9\kappa_1\mu_1-20\mu_1\mu_2+272\mu_2^2)\Delta_\kappa\Delta_\mu\bigr],
\end{aligned}\label{eq:BMl}
\end{gather}
and for the upper curve
\begin{gather}
\begin{aligned}
&3\mu_1\Delta_\kappa(9\kappa_1\mu_1+6\kappa_1\mu_2+12\mu_1\mu_2+8\mu_1^2)\,H\\
&\quad\le\ \mu_2(3\kappa_2+4\mu_1)\bigl[(3\kappa_1+4\mu_1)R_+-3\mu_1(27\kappa_1+40\mu_1)\Delta_\kappa\Delta_\mu\bigr],
\end{aligned}\label{eq:HSu}\\[6pt]
\begin{aligned}
&12\mu_2\Delta_\kappa(3\kappa_1+4\mu_1)(18\kappa_2\mu_1+3\kappa_2\mu_2+12\mu_1\mu_2+16\mu_1^2)(48\kappa_2\mu_1+57\kappa_2\mu_2+136\mu_1\mu_2+4\mu_2^2)\\
&\quad\ge\ (3\kappa_1+4\mu_2)(3\kappa_2+4\mu_2)\bigl[H\,R_++6\mu_1(168\kappa_2\mu_1+21\kappa_2\mu_2+88\mu_1\mu_2+192\mu_1^2)\Delta_\kappa\Delta_\mu\bigr].
\end{aligned}\label{eq:BMu}
\end{gather}
In the third case let $\mu_s=s\mu_1+(1-s)\mu_2$ and $\delta=s(1-s)\Delta_\kappa\Delta_\mu$.  The polynomials in $s$ are, for the lower curve,
\begin{equation}\label{eq:PQm}
\begin{aligned}
P_-&=\mu_2\bigl[s\,(3\kappa_2+4\mu_2)(48\kappa_1\mu_2+56\mu_1\mu_2+15\kappa_1\mu_1)+(1-s)(9\kappa_2+8\mu_2)\,E+408\,\mu_2\,\delta\bigr],\\
Q_-&=s\,\mu_2(3\kappa_2+4\mu_2)(21\kappa_1+2\mu_1+40\mu_2)+3(1-s)(\kappa_2+2\mu_2)\,E+36\,\mu_2\,\delta,
\end{aligned}
\end{equation}
and for the upper curve
\begin{equation}\label{eq:PQp}
\begin{aligned}
P_+&=\mu_s\bigl[s\,\mu_1(9\kappa_1+8\mu_1)\,H+2(1-s)\mu_2(3\kappa_1+4\mu_1)(48\kappa_2\mu_1+56\mu_1\mu_2+15\kappa_2\mu_2)\bigr]\\
&\quad+144\,\mu_1^2\mu_2\,\delta,\\
Q_+&=\mu_s\bigl[3s\,(\kappa_1+2\mu_1)\,H+2(1-s)\mu_2(3\kappa_1+4\mu_1)(21\kappa_2+2\mu_2+40\mu_1)\bigr]-42\,\mu_1\mu_2\,\delta .
\end{aligned}
\end{equation}
Let also
\begin{equation}\label{eq:DD}
\begin{aligned}
D_-&=5\mu_2(3\kappa_2+4\mu_2)\,E\,R_-+60\,\mu_2^2\,\Delta_\kappa\Delta_\mu\bigl[3(1-s)^2(5\kappa_2+12\mu_2)\,E\\
&\quad-s^2(3\kappa_2+4\mu_2)(114\kappa_1\mu_2-9\kappa_1\mu_1-20\mu_1\mu_2+272\mu_2^2)\bigr],\\
D_+&=10\,\mu_2\,\mu_s^2(3\kappa_1+4\mu_1)\,H\,R_++30\,\mu_1\mu_2\,\Delta_\kappa\Delta_\mu\bigl[2(1-s)^2\mu_2^2(3\kappa_1+4\mu_1)\\
&\quad\times(168\kappa_2\mu_1+21\kappa_2\mu_2+88\mu_1\mu_2+192\mu_1^2)-s^2\mu_1^2(27\kappa_1+40\mu_1)\,H\bigr].
\end{aligned}
\end{equation}
Then for both curves, with $P=P_\mp$, $Q=Q_\mp$, $D=D_\mp$,
\begin{equation}\label{eq:Phi}
\Phi_\mp=6\Delta_\kappa(P+2\mu_1Q)(P+2\mu_2Q)-(4\mu_s+3\kappa_1)(4\mu_s+3\kappa_2)\,D .
\end{equation}
$P_\mp$ and $Q_\mp$ are of degree two, and $\Phi_\mp$ of degree four.  The conditions~\eqref{eq:HSl}, \eqref{eq:BMl} are $\Phi_-(0)\le0$, $\Phi_-(1)\ge0$, and~\eqref{eq:HSu}, \eqref{eq:BMu} are $\Phi_+(1)\le0$, $\Phi_+(0)\ge0$.  So in the third case the polynomial has different signs at $s=0$ and $s=1$, and it has exactly one root in $(0,1)$ (Proposition~\ref{pr:well}).

\begin{theorem}[Badly ordered phases]\label{th:badly}
Let $\kappa_1>\kappa_2$ and $\mu_1<\mu_2$.  Then $G$ is the closed region between the lower and the upper curve of Table~\ref{tab:third}.  They are the curves of the HS composites with matrix~1 and with matrix~2, respectively, and every point of $G$ is attained by a laminate.
\end{theorem}

\begin{theorem}[Well-ordered phases]\label{th:direct}
Let $\kappa_1>\kappa_2$ and $\mu_1>\mu_2$.  Then $G$ lies in the closed region $\cB$ between the lower and the upper curve of Table~\ref{tab:third}.
\end{theorem}

\begin{corollary}\label{cor:close}
Let the phases be well ordered.  If~\eqref{eq:HSl} holds, the lower boundary of $G$ is the curve of the HS composites with matrix~2.  If~\eqref{eq:HSu} holds, the upper boundary of $G$ is the curve of the HS composites with matrix~1.  If both conditions hold, $G=\cB$, and every point of $G$ is attained by a laminate.
For given $\kappa_2$, $\mu_1$ and $\mu_2$ both conditions hold if $\kappa_1-\kappa_2$ is positive and small enough.
\end{corollary}

R code that computes the bounds is given in Appendix~\ref{sec:code}.

\section{The plane of the \texorpdfstring{$Y$}{Y}-transformed moduli}\label{sec:Y}
In this section we write the bound in the form in which we prove it.

\subsection{The generating point of a curve}\label{sec:gen}
The $Y$-transform of an effective quantity $x_*$ with the phase values $x_1$, $x_2$ is~\cite{CG92}, \cite[Sect.~19.1]{MiltonBook}
\begin{equation}\label{eq:Y}
y(x_*)=-f_2x_1-f_1x_2+\frac{f_1f_2(x_1-x_2)^2}{f_1x_1+f_2x_2-x_*}.
\end{equation}
We use the coordinates $X=y(3\kappa_*)$ and $Y=y(2\mu_*)$.  A direct computation shows that~\eqref{eq:Y} is the same as
\begin{equation}\label{eq:ratio}
\frac{\kappa_*-\kappa_2}{\kappa_1-\kappa_*}=\frac{f_1}{f_2}\;\frac{X+3\kappa_2}{X+3\kappa_1},\qquad
\frac{\mu_*-\mu_2}{\mu_1-\mu_*}=\frac{f_1}{f_2}\;\frac{Y+2\mu_2}{Y+2\mu_1} .
\end{equation}
The factor $f_1/f_2$ is the same in both equalities, so it drops out when we divide the first one by the second one.  Therefore the main role is played by the functions
\begin{equation}\label{eq:psi}
c(\kappa_*,\mu_*)=\frac{(\kappa_*-\kappa_2)(\mu_1-\mu_*)}{(\kappa_1-\kappa_*)(\mu_*-\mu_2)},\qquad
\psi(X,Y)=\frac{(X+3\kappa_2)(Y+2\mu_1)}{(X+3\kappa_1)(Y+2\mu_2)} .
\end{equation}
Both are positive, and $c(\kappa_*,\mu_*)=\psi(X,Y)$ for every volume fraction.  For positive $X$ and $Y$ the function $\psi$ increases in $X$; in $Y$ it decreases for well-ordered phases and increases for badly ordered ones.

In the plane of the moduli the level curves of the function $c$ are the hyperbolas~\eqref{eq:curve}.
They join the two phase points (by a straight line if $c=1$).  At a fixed $\kappa_*$ the modulus $\mu_*$ is a decreasing function of $c$ for well-ordered phases and an increasing one for badly ordered phases.  So of two such curves the lower one has the larger $c$ in the first case and the smaller $c$ in the second.  By~\eqref{eq:ratio}, a point $(X,Y)$ of the $Y$-plane draws the whole curve~\eqref{eq:curve} with $c=\psi(X,Y)$ when $f_1$
runs from $0$ to $1$.  The continuation of this hyperbola passes through the point
\begin{equation}\label{eq:three}
(\kappa,\mu)=\Bigl(-\frac X3,\,-\frac Y2\Bigr),
\end{equation}
taken as a point of the plane $(\kappa_*,\mu_*)$, as one checks by a substitution.  So the curve drawn by the point $(X,Y)$ of the $Y$-plane is the hyperbola in the plane $(\kappa_*,\mu_*)$ through three points: the two phase points and the third point~\eqref{eq:three}.  We call $(X,Y)$ the \emph{generating point} of this curve.  It does not depend on the volume fraction.  The same construction was used in~\cite{GL93,GL97} for the complex moduli of viscoelastic composites: there a point $y$ of the complex $Y$-plane draws an arc of a circle that joins the two phase moduli, and the continuation of this arc passes through the point $-y$.

\subsection{The Hashin--Shtrikman and Berryman--Milton points}\label{sec:HSBM}
Let
\begin{equation}\label{eq:Psi}
\Psi(m,k,n)=\frac{48mk+56mn+15kn}{40m+21k+2n} .
\end{equation}
In the $Y$-plane we use the four points
\begin{equation}\label{eq:corners}
\HS_i=\bigl(4\mu_i,\,\Psi(\mu_i,\kappa_i,\mu_i)\bigr),\qquad\BM_i=\bigl(4\mu_i,\,\Psi(\mu_j,\kappa_i,\mu_i)\bigr),\qquad i=1,2,\quad j=3-i .
\end{equation}
$\HS_i$ is the \emph{Hashin--Shtrikman (HS) point} of phase $i$; it corresponds to the composites of Section~\ref{sec:HS} with matrix $i$.  We call $\BM_i$ the \emph{Berryman--Milton points}.  The coupled bounds of Berryman and Milton~\cite{BM88} do not depend on the volume fractions in the $Y$-plane.  They contain a parameter of the microstructure, and at its two extreme values they give the segments that join
$\HS_1$ to $\BM_1$ and $\HS_2$ to $\BM_2$ (see~\eqref{eq:BM} in Section~\ref{sec:union}).  The translation bounds for prescribed volume fractions pass through all four points~\cite{Kern26,Gm3D}.  It is not known whether the points $\BM_i$ are attained.  In two dimensions the Walpole points $W_i$ of~\cite{G2D} play the same role.

In the $Y$-plane the HS composites~\eqref{eq:HS} with matrix $j$ are the same point for all volume fractions, the HS point $\HS_j$:
\begin{equation}\label{eq:HSpt}
X=4\mu_j,\qquad Y=Y_j:=2(M_j-\mu_j)=\Psi(\mu_j,\kappa_j,\mu_j)=\frac{\mu_j(9\kappa_j+8\mu_j)}{3(\kappa_j+2\mu_j)} .
\end{equation}
So as $f_i$ runs from $0$ to $1$ their moduli draw the curve~\eqref{eq:curve} with $c=c_j:=\psi(4\mu_j,Y_j)$, the \emph{HS curve} with matrix $j$.  Its third point~\eqref{eq:three} is $(-\frac43\mu_j,-\frac12Y_j)$.  So the badly ordered phases have the generating points $\HS_1$ (lower curve) and $\HS_2$ (upper curve) in Table~\ref{tab:third}.  We put $c_{\min}=c_1$ and $c_{\max}=c_2$ for them.

\begin{figure}[t]\centering
\includegraphics[width=0.86\textwidth,trim=0 22 0 0,clip]{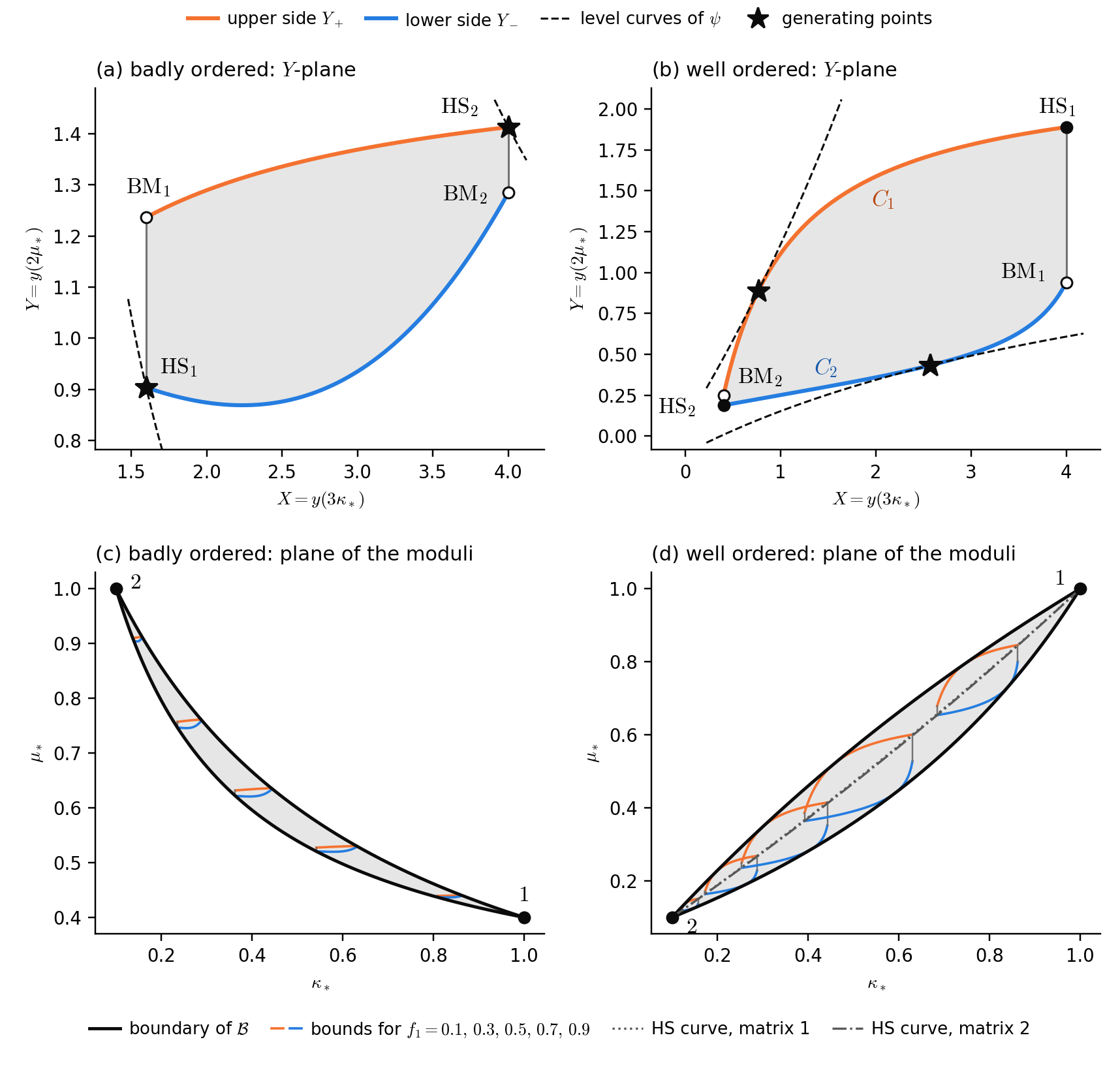}
\caption{The badly ordered phases $(\kappa_1,\mu_1)=(1,0.4)$, $(\kappa_2,\mu_2)=(0.1,1)$ (left) and the well-ordered phases $(1,1)$, $(0.1,0.1)$ (right).  (a), (b): the region $\cR$ of Section~\ref{sec:union} in the $Y$-plane, with its four corners~\eqref{eq:corners}, the generating points (stars) and the level curves of $\psi$ through them (dashed).  In (a) the generating points are the HS points.  In (b) the sides of $\cR$ are the curves $C_1$ and $C_2$; for other pairs of phases they can differ.  (c), (d): the bounds for five volume fractions and their union (grey) in the plane of the moduli.
In (c) the boundary consists of the two HS curves; in (d) the two HS curves almost coincide.}\label{fig:bounds}
\end{figure}

\subsection{The generating points for well-ordered phases}\label{sec:C}
Now the generating points lie on two rational curves of~\cite{Gm3D}, which join the HS points to the Berryman--Milton points~\eqref{eq:corners}.  With the polynomials~\eqref{eq:PQm} and~\eqref{eq:PQp} they are
\begin{equation}\label{eq:C}
\begin{aligned}
C_1:&\quad X=4\mu_s,\quad Y=Y_{C_1}(s)=P_+(s)/Q_+(s),\\
C_2:&\quad X=4\mu_s,\quad Y=Y_{C_2}(s)=P_-(s)/Q_-(s),
\end{aligned}
\qquad 0\le s\le1 .
\end{equation}
$C_1$ joins $\BM_2$ ($s=0$) to $\HS_1$ ($s=1$), and $C_2$ joins $\HS_2$ ($s=0$) to $\BM_1$ ($s=1$).  The polynomials are positive for $0\le s\le1$; for $Q_+$ this is so because its second term is not less than $240\,\mu_1\mu_2\,\delta$.  Let
\begin{equation}\label{eq:Fs}
F_1(s)=\psi\bigl(4\mu_s,Y_{C_1}\bigr),\qquad F_2(s)=\psi\bigl(4\mu_s,Y_{C_2}\bigr),\qquad 0\le s\le1 .
\end{equation}
These are the constants $c$ of the hyperbolas drawn by the points of $C_1$ and of $C_2$.  At the HS points $F_1(1)=c_1$ and $F_2(0)=c_2$, the constants of the two HS curves.  Let
\begin{equation}\label{eq:cc}
c_{\min}=\min_{0\le s\le1}F_1(s),\qquad c_{\max}=\max_{0\le s\le1}F_2(s) .
\end{equation}

\begin{proposition}\label{pr:well}
Let the phases be well ordered.
\begin{itemize}
\item[(a)] Every isotropic composite that contains both phases satisfies
\[
c_{\min}\ \le\ c(\kappa_*,\mu_*)\ \le\ c_{\max} .
\]
Each of the two inequalities follows from one translation, the same for all volume fractions.
\item[(b)] $F_2$ has its maximum at only one point of $C_2$.  It is $\HS_2$ if $F_2'(0)\le0$, and $\BM_1$ if $F_2'(1)\ge0$; these two cases exclude each other.  Otherwise it is the point with $s=s_0$, where $s_0$ is the only zero of $F_2'$ in $(0,1)$.
\item[(c)] $F_1$ has its minimum at only one point of $C_1$.  It is $\HS_1$ if $F_1'(1)\le0$, and $\BM_2$ if $F_1'(0)\ge0$; these two cases exclude each other.  Otherwise it is the point with $s=s_0$, where $s_0$ is the only zero of $F_1'$ in $(0,1)$.
\end{itemize}
\end{proposition}
Theorem~\ref{th:direct} is another form of this proposition.  Indeed, by~(a) $G$ lies between the hyperbolas~\eqref{eq:curve} with $c=c_{\max}$ (lower curve) and $c=c_{\min}$ (upper curve), and their generating points are the points of~(b) and~(c).
For $Y=P/Q$ we have $\psi=\frac{(4\mu_s+3\kappa_2)(P+2\mu_1Q)}{(4\mu_s+3\kappa_1)(P+2\mu_2Q)}$, and the differentiation gives
\begin{equation}\label{eq:dF}
\frac{F_2'}{F_2}=\frac{2(\mu_1-\mu_2)\,\Phi_-}{(4\mu_s+3\kappa_1)(4\mu_s+3\kappa_2)(P_-+2\mu_1Q_-)(P_-+2\mu_2Q_-)},
\end{equation}
and the same formula with $\Phi_+$, $P_+$, $Q_+$ for $F_1'/F_1$.  Here we used that $D_\mp=P_\mp'Q_\mp-P_\mp Q_\mp'$, which is checked by a direct computation.  So $F_2'$ has the sign of $\Phi_-$, and $F_1'$ has the sign of $\Phi_+$.  At $s=0$ and $s=1$ the points $(-\frac13X,-\frac12Y)$ of the curves~\eqref{eq:C} are the points of the cases~1 and~2 of Table~\ref{tab:third}.

\section{The functionals and the translation method}\label{sec:method}
\subsection{The functionals}\label{sec:func}
\begin{figure}[htbp]\centering
\includegraphics[width=0.86\textwidth,trim=0 12 0 0,clip]{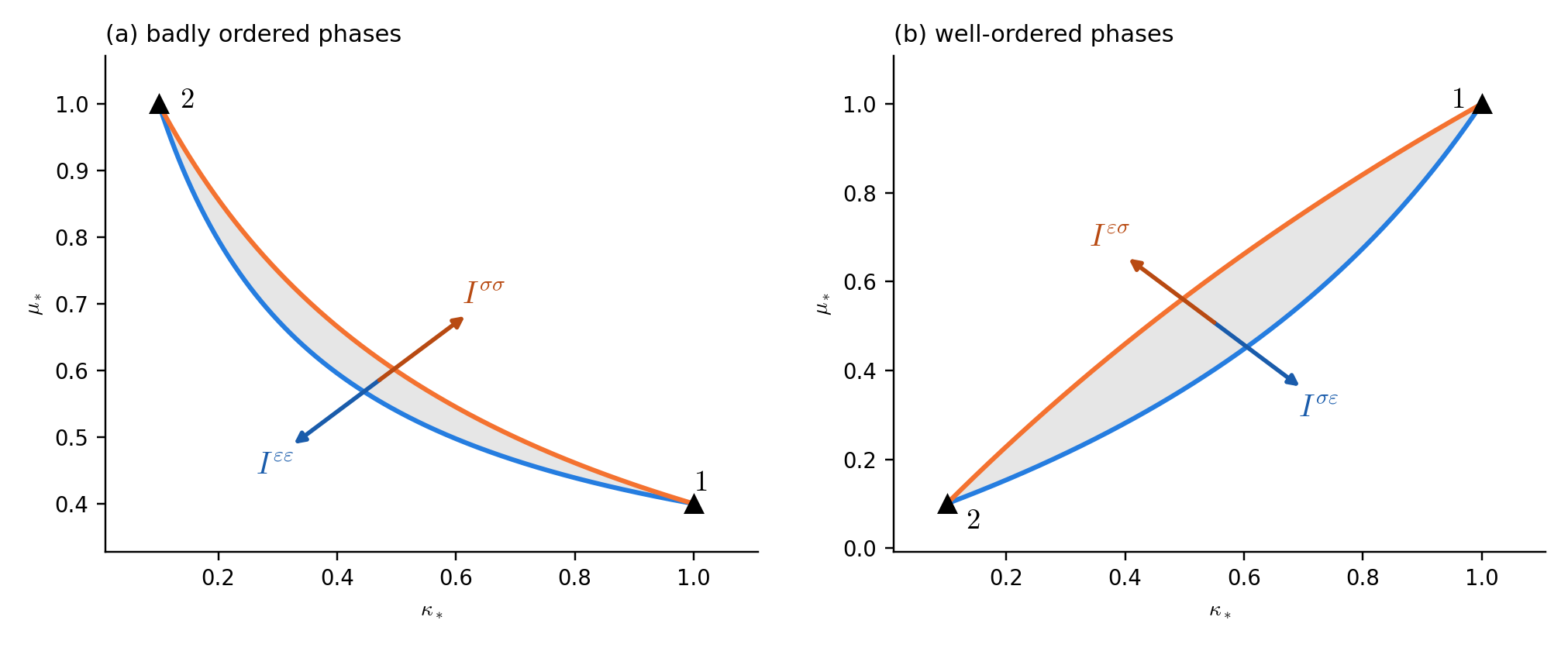}
\caption{The four functionals and the four curves.  An arrow shows the direction in the plane $(\kappa_*,\mu_*)$ in which the functional decreases; its lower bound gives the
curve of the same colour.  The phases: (a) $(\kappa_1,\mu_1)=(1,0.4)$, $(\kappa_2,\mu_2)=(0.1,1)$; (b) $(1,1)$ and $(0.1,0.1)$.}\label{fig:functionals}
\end{figure}

We expose the composite to six fields $\boldsymbol e^{(1)},\dots,\boldsymbol e^{(6)}$ with the mean values $\langle\boldsymbol e^{(n)}\rangle=\beta_n\boldsymbol a_n$.  So the mean value of the first field is hydrostatic, and the mean values of the other five are the five shears.  For the first field we take a strain or a
stress, and for the other fields five strains or five stresses.  This gives four functionals, equal to the sums of the six energies:
\begin{equation}\label{eq:four}
\begin{aligned}
I^{\varepsilon\varepsilon}&=\Bigl\langle\eps^{(1)}\dd\boldsymbol C\dd\eps^{(1)}+\sum_{n=2}^6\eps^{(n)}\dd\boldsymbol C\dd\eps^{(n)}\Bigr\rangle=3\kappa_*\,\beta_1^2+2\mu_*\sum_{n=2}^6\beta_n^2,\\
I^{\sigma\sigma}&=\Bigl\langle\sig^{(1)}\dd\boldsymbol S\dd\sig^{(1)}+\sum_{n=2}^6\sig^{(n)}\dd\boldsymbol S\dd\sig^{(n)}\Bigr\rangle=\frac1{3\kappa_*}\,\beta_1^2+\frac1{2\mu_*}\sum_{n=2}^6\beta_n^2,\\
I^{\sigma\varepsilon}&=\Bigl\langle\sig^{(1)}\dd\boldsymbol S\dd\sig^{(1)}+\sum_{n=2}^6\eps^{(n)}\dd\boldsymbol C\dd\eps^{(n)}\Bigr\rangle=\frac1{3\kappa_*}\,\beta_1^2+2\mu_*\sum_{n=2}^6\beta_n^2,\\
I^{\varepsilon\sigma}&=\Bigl\langle\eps^{(1)}\dd\boldsymbol C\dd\eps^{(1)}+\sum_{n=2}^6\sig^{(n)}\dd\boldsymbol S\dd\sig^{(n)}\Bigr\rangle=3\kappa_*\,\beta_1^2+\frac1{2\mu_*}\sum_{n=2}^6\beta_n^2 .
\end{aligned}
\end{equation}
The first superscript is the type of the field with the hydrostatic mean value, the second one the type of the five fields with the shear mean values.  A lower bound on $I^{\varepsilon\varepsilon}$ bounds both moduli from
below, a lower bound on $I^{\sigma\sigma}$ bounds both from above, and the two mixed functionals bound one modulus from below and the other from above.  For each ordering of the phases we need the lower and the upper curve.
So each functional corresponds to one of the four curves, as Fig.~\ref{fig:functionals} and Table~\ref{tab:four} show.

\begin{table}[htbp]\centering\small
\caption{The four functionals.  Phase $j$ is the phase that the translation touches in the sense of~\eqref{eq:T}.}\label{tab:four}
\begin{tabular}{lllll}
\toprule
phases & curve & functional & $j$ & Section\\
\midrule
badly ordered & lower & $I^{\varepsilon\varepsilon}$ & 1 & \ref{sec:ee}\\
 & upper & $I^{\sigma\sigma}$ & 2 & \ref{sec:ss}\\
well ordered & lower & $I^{\sigma\varepsilon}$ & 2 & \ref{sec:se}\\
 & upper & $I^{\varepsilon\sigma}$ & 1 & \ref{sec:es}\\
\bottomrule
\end{tabular}
\end{table}

\subsection{The translation method}\label{sec:tm}
We collect the components $e^{(n)}_m=\boldsymbol a_m\dd\boldsymbol e^{(n)}$ of the six fields in one vector $\boldsymbol E$ of dimension $36$.  The functional is $I=\langle\boldsymbol E\cdot\cD\cdot\boldsymbol E\rangle$, where $\cD=\cD_i$ in the phase $i$, and $\cD_i$ is a diagonal matrix of order $36$, for example
$\cD_i=\operatorname{diag}(\boldsymbol C_i,\boldsymbol C_i,\boldsymbol C_i,\boldsymbol C_i,\boldsymbol C_i,\boldsymbol C_i)$ for $I^{\varepsilon\varepsilon}$ and $\cD_i=\operatorname{diag}(\boldsymbol S_i,\boldsymbol C_i,\boldsymbol C_i,\boldsymbol C_i,\boldsymbol C_i,\boldsymbol C_i)$ for $I^{\sigma\varepsilon}$.
By~\eqref{eq:eff} $I=\boldsymbol E_0\cdot\cD_*\cdot\boldsymbol E_0$, where $\boldsymbol E_0=\langle\boldsymbol E\rangle$ and $\cD_*$ is the same matrix with the moduli $\kappa_*$, $\mu_*$.

Let $\boldsymbol T$ be a constant symmetric matrix of order $36$ with two properties:
\begin{equation}\label{eq:cond}
\text{(i)}\ \ \cD_1-\boldsymbol T\ge0,\quad\cD_2-\boldsymbol T\ge0;\qquad
\text{(ii)}\ \ \langle\boldsymbol E\cdot\boldsymbol T\cdot\boldsymbol E\rangle\ \ge\ \boldsymbol E_0\cdot\boldsymbol T\cdot\boldsymbol E_0
\end{equation}
for all fields $\boldsymbol E$ that satisfy the differential restrictions~\eqref{eq:elast}.  Property (ii) is the quasiconvexity of the form $\boldsymbol E\cdot\boldsymbol T\cdot\boldsymbol E$, and $\boldsymbol T$ is called a \emph{translation}.  Then
\[
\boldsymbol E_0\cdot\cD_*\cdot\boldsymbol E_0=\langle\boldsymbol E\cdot\cD\cdot\boldsymbol E\rangle\ \ge\ \langle\boldsymbol E\cdot\boldsymbol T\cdot\boldsymbol E\rangle\ \ge\ \boldsymbol E_0\cdot\boldsymbol T\cdot\boldsymbol E_0
\]
for all mean fields, that is
\begin{equation}\label{eq:comp}
\cD_*-\boldsymbol T\ \ge\ 0 .
\end{equation}
The volume fractions do not appear: the composite satisfies the same matrix inequality as the phases.  Milton~\cite[Sect.~24.1]{MiltonBook} calls such an inequality the \emph{comparison bound}; the translation method is described in~\cite{CherkaevBook,MiltonBook}.  For the conductivity of two isotropic
phases in two dimensions such bounds give the whole $G$-closure~\cite[Sect.~24.13]{MiltonBook}.  Except for~\cite{G2D}, we have not found an application of this method to the pair $(\kappa_*,\mu_*)$ in the literature.

\subsection{The blocks}\label{sec:blocks}
In two dimensions there are three fields with three components, and the matrices of order nine can be printed element by element~\cite{G2D}.  Here the matrices are of order $36$, and we first choose coordinates in which they split into small blocks.

\emph{The components.}  We recall the notation.  The upper index $n=1,\dots,6$ is the number of the field: $\boldsymbol e^{(1)}$ is the field with the hydrostatic mean value, and $\boldsymbol e^{(2)},\dots,\boldsymbol e^{(6)}$ are the five fields with the shear mean values.  Each field is a strain or a stress, as the functional~\eqref{eq:four} requires.
The lower index $m=1,\dots,6$ of the component $e^{(n)}_m=\boldsymbol a_m\dd\boldsymbol e^{(n)}$ is the number of the basis tensor~\eqref{eq:basis}: $e^{(n)}_1$ is the hydrostatic part of the field $n$, and $e^{(n)}_2,\dots,e^{(n)}_6$ are its five shear components.  So the $36$ components form a table with one row for each field, and it has four parts:
\[
\left(\begin{array}{c|ccc}
\bA{e^{(1)}_1}&\bB{e^{(1)}_2}&\bB{\cdots}&\bB{e^{(1)}_6}\\[3pt]\hline
\bB{e^{(2)}_1}&e^{(2)}_2&\cdots&e^{(2)}_6\\
\bB{\vdots}&\vdots&&\vdots\\
\bB{e^{(6)}_1}&e^{(6)}_2&\cdots&e^{(6)}_6
\end{array}\right)
\qquad
\begin{array}{l}
\text{first row: }\bA{e^{(1)}_1}\text{ and }\bB{\boldsymbol U},\\[2pt]
\text{first column: }\bA{e^{(1)}_1}\text{ and }\bB{\boldsymbol V},\\[2pt]
\text{the }25\text{ components with }n,m\ge2\text{: }\bA{R},\ \bB{\boldsymbol W},\ \bC{\boldsymbol Z}.
\end{array}
\]
The mean values of the fields are on the diagonal of this table: $\langle e^{(n)}_n\rangle=\beta_n$, and all other components have the mean value zero.

\emph{The new coordinates.}  We keep $e^{(1)}_1$ and form
\begin{equation}\label{eq:coord}
\begin{gathered}
R=\frac1{\sqrt5}\sum_{n=2}^6e^{(n)}_n,\qquad U_m=e^{(1)}_m,\qquad V_m=e^{(m)}_1,\qquad
W_m=\sqrt{\frac{12}7}\,\sum_{n,k=2}^6d_{nkm}\,e^{(n)}_k,\\
d_{nkm}=\tr(\boldsymbol a_n\cdot\boldsymbol a_k\cdot\boldsymbol a_m),\qquad m=2,\dots,6 .
\end{gathered}
\end{equation}
\begin{itemize}
\item $\bA{e^{(1)}_1}$ is the hydrostatic part of the first field.
\item $\bB{\boldsymbol U}=(U_2,\dots,U_6)$ is the shear part of the first field.
\item $\bB{\boldsymbol V}=(V_2,\dots,V_6)$ consists of the hydrostatic parts of the five shear fields, one number from each field.
\item $\bA{R}$ is the sum of the diagonal elements $e^{(n)}_n$ of the block of the $25$ components, that is, of the shear components of the five fields in the directions of their own mean values.  The factor $1/\sqrt5$ makes the combination normalised.
\item $\bB{\boldsymbol W}=(W_2,\dots,W_6)$ consists of five other combinations of the $25$ components.  Let $\boldsymbol s^{(n)}=\sum_{k=2}^6e^{(n)}_k\boldsymbol a_k$ be the shear part of the field $n$, and let $\boldsymbol P=\sum_{n=2}^6\boldsymbol a_n\cdot\boldsymbol s^{(n)}$.  Then $\tr\boldsymbol P=\sqrt5\,R$, and
$\sum_mW_m\boldsymbol a_m$ is the symmetric part of $\boldsymbol P$ without its trace, multiplied by $\sqrt{12/7}$.  So $R$ is the hydrostatic part and $\boldsymbol W$ is the shear part of one and the same tensor of order two made of the five shear fields.  For example,
\[
W_2=\sqrt{\tfrac27}\,\bigl(e^{(2)}_2+\tfrac12e^{(3)}_3+\tfrac12e^{(4)}_4-e^{(5)}_5-e^{(6)}_6\bigr) .
\]
In two dimensions there is no such vector: the symmetric part of the product of two planar deviators is proportional to the unit tensor, so it gives only the analogue of $R$.
\end{itemize}

The numbers $d_{nkm}$ do not depend on the order of the indices, and
\begin{equation}\label{eq:d}
\sum_{n,k=2}^6d_{nkm}d_{nkl}=\tfrac7{12}\,\delta_{ml},\qquad\sum_{n=2}^6d_{nnm}=0 .
\end{equation}
So $R$ and $W_2,\dots,W_6$ are six orthonormal combinations of the $25$ components $e^{(n)}_k$ with $n,k\ge2$.  We complete them by $19$ more orthonormal combinations, the vector $\bC{\boldsymbol Z}$.  We do not write them down: the translations below do not connect them with anything, and all of them have the same coefficient, so any orthonormal choice gives the same matrices.  The new coordinates of $\boldsymbol E$ are
\[
\boldsymbol E=(\,\bA{e^{(1)}_1},\ \bA{R}\,;\ \bB{\boldsymbol U},\ \bB{\boldsymbol V},\ \bB{\boldsymbol W}\,;\ \bC{\boldsymbol Z}\,),\qquad 36=1+1+5+5+5+19 .
\]
The matrices $\cD_i$ stay diagonal, because the $25$ components have the same coefficient in the energy.

\begin{figure}[htbp]\centering
\includegraphics[width=0.9\textwidth,trim=0 12 0 0,clip]{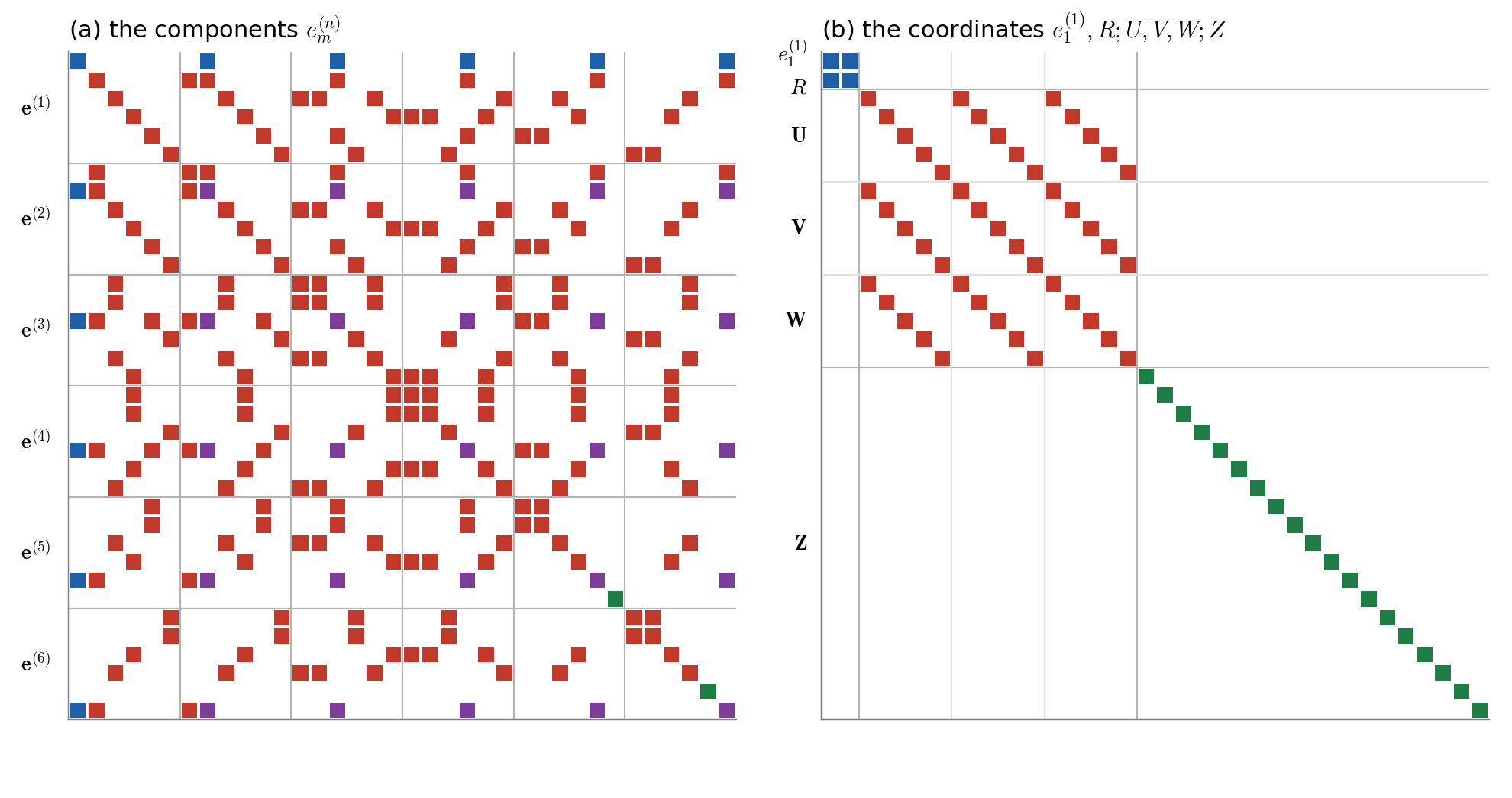}
\caption{The nonzero elements of a translation $\boldsymbol T$ of order $36$.  (a) In the components $e^{(n)}_m$: the lines separate the six fields.  Blue: the elements that come from $e^{(1)}_1$ and $R$; red: from $\boldsymbol U$, $\boldsymbol V$, $\boldsymbol W$; purple: from both; green: the other diagonal elements.  (b) The same matrix in the coordinates~\eqref{eq:coord}: the blocks of~\eqref{eq:T}.}\label{fig:matrix}
\end{figure}

\emph{Why these coordinates.}  The reason is the symmetry.  Let us rotate the space, and let the five shear fields be mixed in the same way as the five tensors $\boldsymbol a_2,\dots,\boldsymbol a_6$, so that their mean values remain five orthogonal shears.  Then the numbers $e^{(1)}_1$ and $R$ do not change, and each of $\boldsymbol U$, $\boldsymbol V$, $\boldsymbol W$ changes as the five components of a shear tensor.
The $25$ components are transformed as the products of the components of two shear tensors, and it is well known that such products split into parts of the dimensions $1$, $3$, $5$, $7$ and $9$ that are transformed separately.  $R$ is the part of dimension $1$, $\boldsymbol W$ is the part of dimension $5$, and $\boldsymbol Z$ consists of the parts of dimensions $3$, $7$ and $9$.
A translation that does not depend on the orientation of the axes can connect only the parts that are transformed in the same way: $e_1^{(1)}$ only with $R$, and $\boldsymbol U$, $\boldsymbol V$, $\boldsymbol W$ only with each other (Fig.~\ref{fig:matrix}).  For the same reason the five components of $\boldsymbol U$, $\boldsymbol V$ and $\boldsymbol W$ enter with the same coefficients.
So instead of a matrix of order $36$ we have one block of order two, for $e^{(1)}_1$ and $R$, one block of order three, for $\boldsymbol U$, $\boldsymbol V$ and $\boldsymbol W$, repeated five times, and, in the translations that we use, one number for all components of $\boldsymbol Z$.

All translations of this paper have five parameters $t_1,\dots,t_5$ and the form
\begin{equation}\label{eq:T}
\boldsymbol T=\cD_j-\sixmat{
\bA{t_1^2}&\bA{\sqrt5\,t_1t_2}&\z&\z&\z&\z\\
\bA{\sqrt5\,t_1t_2}&\bA{5t_2^2}&\z&\z&\z&\z\\
\z&\z&\bB{t_3^2}&\bB{t_3t_4}&\bB{\sqrt7\,t_3t_5}&\z\\
\z&\z&\bB{t_3t_4}&\bB{t_4^2}&\bB{\sqrt7\,t_4t_5}&\z\\
\z&\z&\bB{\sqrt7\,t_3t_5}&\bB{\sqrt7\,t_4t_5}&\bB{7t_5^2}&\z\\
\z&\z&\z&\z&\z&\bC{0}}
\end{equation}
where $j$ is one of the phases (Table~\ref{tab:four}).  In this and in the following matrices the rows and the columns correspond to $e^{(1)}_1,R,\boldsymbol U,\boldsymbol V,\boldsymbol W,\boldsymbol Z$; an element of the red block is multiplied by the unit matrix of order five, and the last element by the unit matrix of order $19$.
The moduli of phase $j$ enter $\boldsymbol T$ through the diagonal matrix $\cD_j$.  In the same coordinates the matrices $\cD_i$ of the four functionals are
\begin{equation}\label{eq:Di}
\begin{array}{r@{\ \ }r@{\,}c@{\ }c@{\ }c@{\ }c@{\ }c@{\ }c@{\,}l}
&&e^{(1)}_1&R&\boldsymbol U&\boldsymbol V&\boldsymbol W&\boldsymbol Z&\\[3pt]
I^{\varepsilon\varepsilon}:&\cD_i=\operatorname{diag}\Bigl(&\bA{3\kappa_i},&\bA{2\mu_i};&\bB{2\mu_i},&\bB{3\kappa_i},&\bB{2\mu_i};&\bC{2\mu_i}&\Bigr),\\[5pt]
I^{\sigma\sigma}:&\cD_i=\operatorname{diag}\Bigl(&\bA{\dfrac1{3\kappa_i}},&\bA{\dfrac1{2\mu_i}};&\bB{\dfrac1{2\mu_i}},&\bB{\dfrac1{3\kappa_i}},&\bB{\dfrac1{2\mu_i}};&\bC{\dfrac1{2\mu_i}}&\Bigr),\\[9pt]
I^{\sigma\varepsilon}:&\cD_i=\operatorname{diag}\Bigl(&\bA{\dfrac1{3\kappa_i}},&\bA{2\mu_i};&\bB{\dfrac1{2\mu_i}},&\bB{3\kappa_i},&\bB{2\mu_i};&\bC{2\mu_i}&\Bigr),\\[9pt]
I^{\varepsilon\sigma}:&\cD_i=\operatorname{diag}\Bigl(&\bA{3\kappa_i},&\bA{\dfrac1{2\mu_i}};&\bB{2\mu_i},&\bB{\dfrac1{3\kappa_i}},&\bB{\dfrac1{2\mu_i}};&\bC{\dfrac1{2\mu_i}}&\Bigr)
\end{array}
\end{equation}
($i=1,2$), and $\cD_*$ has the same form with the moduli $\kappa_*$, $\mu_*$.

Each block of the matrix in~\eqref{eq:T} is a product of a vector with itself.  So $\cD_j-\boldsymbol T$ has only two nonzero eigenvalues, $t_1^2+5t_2^2$ and $t_3^2+t_4^2+7t_5^2$, the second one of multiplicity five; the other $30$ eigenvalues are zero.  Hence $\cD_j-\boldsymbol T\ge0$ for all values of the parameters, and we say that the translation \emph{touches} the phase $j$.

For the other phase $i$ the blocks of $\cD_i-\boldsymbol T$ are the blocks of the matrix in~\eqref{eq:T} plus the diagonal matrix $\cD_i-\cD_j$.  Its signs follow from~\eqref{eq:Di}.  The phase $j$ of Table~\ref{tab:four} is the one with the smaller coefficient at $R$ and with the larger coefficient at $e^{(1)}_1$.  So the element added at $R$ is positive, and so are those at $\boldsymbol W$ and $\boldsymbol Z$, which are equal to it; the element added at $e^{(1)}_1$ is negative.
If all six fields are strains or all are stresses, the elements added at $\boldsymbol U$ and $\boldsymbol V$ are equal to those at $R$ and $e^{(1)}_1$, so the one at $\boldsymbol V$ is negative.  In the two mixed cases the coefficients at $\boldsymbol U$ and $\boldsymbol V$ are the reciprocals of those at $R$ and $e^{(1)}_1$, so the one at $\boldsymbol U$ is negative.  Thus exactly one of the added elements is negative in the blue block and exactly one in the red block, and we use the simple rule
\begin{equation}\label{eq:rule}
\begin{pmatrix}s_1^2-m_1&s_1s_2&s_1s_3\\s_1s_2&s_2^2+m_2&s_2s_3\\s_1s_3&s_2s_3&s_3^2+m_3\end{pmatrix}\ge0\quad\text{if and only if}\quad
\frac{s_1^2}{m_1}-\frac{s_2^2}{m_2}-\frac{s_3^2}{m_3}\ge1\qquad(m_1,m_2,m_3>0),
\end{equation}
and the same without the third row and column.

\emph{The block that gives the bound.}  For the mean fields with $\beta_2=\dots=\beta_6$ only the first two coordinates of $\boldsymbol E_0$ are different from zero: $e^{(1)}_1=\beta_1$, $R=\sqrt5\,\beta_2$, and $\boldsymbol W=0$ by~\eqref{eq:d}.  So the bound comes from the blue block of~\eqref{eq:comp}, and the other blocks are needed only for the conditions~\eqref{eq:cond}.

\subsection{Quasiconvexity}\label{sec:qc}
The Fourier transformation reduces (ii) to the inequality $\hat{\boldsymbol E}\cdot\boldsymbol T\cdot\hat{\boldsymbol E}\ge0$ for the fields $\hat{\boldsymbol E}$ of the plane waves with every wave vector $\boldsymbol k\ne0$; the matrix $\boldsymbol T$ is real, so it is enough to consider real $\hat{\boldsymbol E}$.  By the symmetry described above we can choose the axes so that $\boldsymbol i$ is parallel to $\boldsymbol k$.  Then a strain has only the elements $\hat\varepsilon_{11}$, $\hat\varepsilon_{12}$, $\hat\varepsilon_{13}$, and a stress
only $\hat\sigma_{22}$, $\hat\sigma_{33}$, $\hat\sigma_{23}$.  By~\eqref{eq:T} $\boldsymbol E\cdot\boldsymbol T\cdot\boldsymbol E=\boldsymbol E\cdot\cD_j\cdot\boldsymbol E-|\boldsymbol p|^2$, where the vector $\boldsymbol p$ of order six depends linearly on the six fields.  So the inequality says that $(\boldsymbol m\cdot\hat{\boldsymbol p})^2\le\hat{\boldsymbol E}\cdot\cD_j\cdot\hat{\boldsymbol E}$ for every unit vector $\boldsymbol m$ of order six.
On the right is the sum of the energies of six independent fields, and the largest value of the ratio of the two sides is found by the Cauchy inequality.  As shown in Appendix~\ref{sec:waves}, (ii) is equivalent to the inequality $\boldsymbol Q\ge0$ for a matrix of order six only, and in all cases
\begin{equation}\label{eq:Qform}
\setlength{\arraycolsep}{4pt}
\boldsymbol Q=\begin{pmatrix}
\bA{1{-}q_{11}}&\bA{-q_{12}}&\z&\z&\z&\z\\
\bA{-q_{12}}&\bA{1{-}q_{22}}&\z&\z&\z&\z\\
\z&\z&\bB{1{-}q_{33}}&\z&\z&\z\\
\z&\z&\z&\bB{1{-}q_{33}}&\z&\z\\
\z&\z&\z&\z&\bC{1{-}q_{44}}&\z\\
\z&\z&\z&\z&\z&\bC{1{-}q_{44}}\end{pmatrix},
\end{equation}
so the quasiconvexity is equivalent to the scalar inequalities
\begin{equation}\label{eq:wave}
q_{44}\le1,\qquad q_{33}\le1,\qquad q_{11}\le1,\qquad q_{22}\le1,\qquad(1-q_{11})(1-q_{22})\ge q_{12}^2 .
\end{equation}
The numbers $q_{mn}$ are quadratic forms of $t_1,\dots,t_5$, and we give them in each case.

\section{Proof for badly ordered phases}\label{sec:badly}
In this section $\mu_1<\mu_2$, and we prove Theorem~\ref{th:badly}.  By~\eqref{eq:HSpt} the curves of Table~\ref{tab:third} are the HS curves with matrix~1 (lower) and with matrix~2 (upper).
The HS curves are attained.  Mixing two HS composites with the same bulk modulus, one from each curve, by the same laminate~\eqref{eq:HS}, one obtains all the points between the curves.  It remains to prove that no composite lies below the curve with matrix~1 or above the curve with matrix~2.  In both cases $t_5=0$, so $\boldsymbol W$ is separated from $\boldsymbol U$ and $\boldsymbol V$.

\subsection{The lower bound: \texorpdfstring{$I^{\varepsilon\varepsilon}$}{six strains}}\label{sec:ee}
We need the lower bounds for both moduli, so all six fields are strains.

\emph{The translation} touches phase~1 and has four parameters,
\begin{equation}\label{eq:Tee}
\boldsymbol T^{\varepsilon\varepsilon}=\sixmat{
\bA{3\kappa_1{-}t_1^2}&\bA{-\sqrt5\,t_1t_2}&\z&\z&\z&\z\\
\bA{-\sqrt5\,t_1t_2}&\bA{2\mu_1{-}5t_2^2}&\z&\z&\z&\z\\
\z&\z&\bB{2\mu_1{-}t_3^2}&\bB{-t_3t_4}&\z&\z\\
\z&\z&\bB{-t_3t_4}&\bB{3\kappa_1{-}t_4^2}&\z&\z\\
\z&\z&\z&\z&\bB{2\mu_1}&\z\\
\z&\z&\z&\z&\z&\bC{2\mu_1}}.
\end{equation}

\emph{Conditions (i).}  For phase~1 they hold by~\eqref{eq:T}.  For phase~2
\[
\cD_2-\boldsymbol T^{\varepsilon\varepsilon}=\sixmat{
\bA{t_1^2{-}3(\kappa_1{-}\kappa_2)}&\bA{\sqrt5\,t_1t_2}&\z&\z&\z&\z\\
\bA{\sqrt5\,t_1t_2}&\bA{5t_2^2{+}2(\mu_2{-}\mu_1)}&\z&\z&\z&\z\\
\z&\z&\bB{t_3^2{+}2(\mu_2{-}\mu_1)}&\bB{t_3t_4}&\z&\z\\
\z&\z&\bB{t_3t_4}&\bB{t_4^2{-}3(\kappa_1{-}\kappa_2)}&\z&\z\\
\z&\z&\z&\z&\bB{2(\mu_2{-}\mu_1)}&\z\\
\z&\z&\z&\z&\z&\bC{2(\mu_2{-}\mu_1)}}\ge0 .
\]
By the rule~\eqref{eq:rule} the two blocks give the scalar inequalities
\begin{equation}\label{eq:ee1}
\frac{t_1^2}{3(\kappa_1-\kappa_2)}-\frac{5t_2^2}{2(\mu_2-\mu_1)}\ge1,\qquad\frac{t_4^2}{3(\kappa_1-\kappa_2)}-\frac{t_3^2}{2(\mu_2-\mu_1)}\ge1 .
\end{equation}

\emph{Quasiconvexity.}  By Appendix~\ref{sec:waves} the numbers in~\eqref{eq:Qform} are
\begin{equation}\label{eq:ee2}
\begin{gathered}
q_{11}=\frac{t_1^2}{h_1}+\Bigl(\frac1{\mu_1}+\frac2{h_1}\Bigr)t_2^2,\qquad q_{12}=\frac{\sqrt2}{h_1}\,(t_1t_3+t_2t_4),\qquad q_{22}=\frac{t_4^2+2t_3^2}{h_1},\\
q_{33}=\frac{t_4^2}{h_1}+\frac{t_3^2}{2\mu_1},\qquad q_{44}=\frac{t_4^2}{h_1},\qquad h_1=3\kappa_1+4\mu_1 .
\end{gathered}
\end{equation}

\emph{The critical values.}  We choose the four parameters so that both inequalities~\eqref{eq:ee1} are equalities, $q_{11}=1$ and $q_{12}=0$.  The first equation~\eqref{eq:ee1} gives, with a positive parameter $\theta$,
\begin{equation}\label{eq:ee3}
t_1^2=3(\kappa_1-\kappa_2)(1+\theta),\qquad5t_2^2=2(\mu_2-\mu_1)\,\theta,\qquad t_1,t_2>0 .
\end{equation}
Then $q_{11}=1$ is a linear equation for $\theta$, and $q_{12}=0$ and the second equation~\eqref{eq:ee1} give $t_3$ and $t_4$:
\begin{equation}\label{eq:ee4}
\theta=\frac{5\mu_1(3\kappa_2+4\mu_1)}{3\,[\,5\mu_1(\kappa_1-\kappa_2)+2(\mu_2-\mu_1)(\kappa_1+2\mu_1)\,]},\qquad t_3=-r\,t_2,\quad t_4=r\,t_1,\quad r^2=\frac5{5+4\theta}<1 .
\end{equation}
The remaining conditions~\eqref{eq:wave} hold: by~\eqref{eq:ee2} the numbers $q_{22}$, $q_{33}$ and $q_{44}$ are not larger than $r^2q_{11}=r^2<1$.

\emph{The bound.}  The first block of $\cD_*-\boldsymbol T\ge0$ gives
\begin{equation}\label{eq:eeb}
\bigl(3\kappa_*-3\kappa_1+t_1^2\bigr)\bigl(2\mu_*-2\mu_1+5t_2^2\bigr)\ \ge\ 5t_1^2t_2^2 .
\end{equation}
Since $\kappa_*\ge\kappa_2$~\cite{Hill63}, the first factor is at least $3(\kappa_1-\kappa_2)\theta>0$, so this is a lower bound for $\mu_*$ at a given $\kappa_*$.  The equality describes a hyperbola with the asymptotes parallel to the axes.  It passes through the two phase points, by~\eqref{eq:ee3}, and
through the third point $(-\frac43\mu_1,-\frac12Y_1)$ of the HS curve with matrix~1: there the two factors are $t_1^2-h_1$ and $5t_2^2-2M_1$, where $\frac5{2M_1}=\frac1{\mu_1}+\frac2{h_1}$, and their product is $5t_1^2t_2^2$ if and only if $q_{11}=1$.
So~\eqref{eq:eeb} says that the composite does not lie below the HS curve with matrix~1.

\subsection{The upper bound: \texorpdfstring{$I^{\sigma\sigma}$}{six stresses}}\label{sec:ss}
Now we need the upper bounds for both moduli, so all six fields are stresses.

\emph{The translation} touches phase~2, which has the smaller shear compliance:
\begin{equation}\label{eq:Tss}
\boldsymbol T^{\sigma\sigma}=\sixmat{
\bA{\frac1{3\kappa_2}{-}t_1^2}&\bA{-\sqrt5\,t_1t_2}&\z&\z&\z&\z\\
\bA{-\sqrt5\,t_1t_2}&\bA{\frac1{2\mu_2}{-}5t_2^2}&\z&\z&\z&\z\\
\z&\z&\bB{\frac1{2\mu_2}{-}t_3^2}&\bB{-t_3t_4}&\z&\z\\
\z&\z&\bB{-t_3t_4}&\bB{\frac1{3\kappa_2}{-}t_4^2}&\z&\z\\
\z&\z&\z&\z&\bB{\frac1{2\mu_2}}&\z\\
\z&\z&\z&\z&\z&\bC{\frac1{2\mu_2}}}.
\end{equation}

\emph{Conditions (i).}  Let
\begin{equation}\label{eq:dd}
\delta_\kappa=\frac1{3\kappa_2}-\frac1{3\kappa_1}>0,\qquad\delta_\mu=\Bigl|\frac1{2\mu_1}-\frac1{2\mu_2}\Bigr|>0 .
\end{equation}
For phase~2 the conditions hold by~\eqref{eq:T}.  For phase~1
\[
\cD_1-\boldsymbol T^{\sigma\sigma}=\sixmat{
\bA{t_1^2{-}\delta_\kappa}&\bA{\sqrt5\,t_1t_2}&\z&\z&\z&\z\\
\bA{\sqrt5\,t_1t_2}&\bA{5t_2^2{+}\delta_\mu}&\z&\z&\z&\z\\
\z&\z&\bB{t_3^2{+}\delta_\mu}&\bB{t_3t_4}&\z&\z\\
\z&\z&\bB{t_3t_4}&\bB{t_4^2{-}\delta_\kappa}&\z&\z\\
\z&\z&\z&\z&\bB{\delta_\mu}&\z\\
\z&\z&\z&\z&\z&\bC{\delta_\mu}}\ge0 ,
\]
and the rule~\eqref{eq:rule} gives
\begin{equation}\label{eq:ss1}
\frac{t_1^2}{\delta_\kappa}-\frac{5t_2^2}{\delta_\mu}\ge1,\qquad\frac{t_4^2}{\delta_\kappa}-\frac{t_3^2}{\delta_\mu}\ge1 .
\end{equation}

\emph{Quasiconvexity.}  With $\gamma_2=6\kappa_2\mu_2/h_2$, $h_2=3\kappa_2+4\mu_2$ the numbers in~\eqref{eq:Qform} are
\begin{equation}\label{eq:ss2}
\begin{gathered}
q_{11}=2\gamma_2t_1^2+(4\mu_2+\gamma_2)\,t_2^2,\qquad q_{12}=-\sqrt2\,\gamma_2(t_1t_3+t_2t_4),\qquad q_{22}=\gamma_2(2t_4^2+t_3^2),\\
q_{33}=2\gamma_2t_4^2,\qquad q_{44}=2\gamma_2t_4^2+2\mu_2t_3^2 .
\end{gathered}
\end{equation}

\emph{The critical values.}  Again both inequalities~\eqref{eq:ss1} are equalities, $q_{11}=1$ and $q_{12}=0$.  This gives
\begin{equation}\label{eq:ss3}
\begin{gathered}
t_1^2=\delta_\kappa(1+\theta),\qquad5t_2^2=\delta_\mu\,\theta,\qquad t_3=-r\,t_2,\quad t_4=r\,t_1,\quad r^2=\frac5{5+4\theta}<1,\\
\theta=\frac{5\kappa_2\mu_1(3\kappa_1+4\mu_2)}{20\mu_1\mu_2(\kappa_1-\kappa_2)+\kappa_1(\mu_2-\mu_1)(9\kappa_2+8\mu_2)} .
\end{gathered}
\end{equation}
By~\eqref{eq:ss2} the numbers $q_{22}$, $q_{33}$ and $q_{44}$ are not larger than $r^2q_{11}=r^2<1$.

\emph{The bound.}  The first block of $\cD_*-\boldsymbol T\ge0$ gives
\begin{equation}\label{eq:ssb}
\Bigl(\frac1{3\kappa_*}-\frac1{3\kappa_2}+t_1^2\Bigr)\Bigl(\frac1{2\mu_*}-\frac1{2\mu_2}+5t_2^2\Bigr)\ \ge\ 5t_1^2t_2^2 .
\end{equation}
Since $\kappa_*\le\kappa_1$, the first factor is at least $\delta_\kappa\theta>0$, so this is an upper bound for $\mu_*$ at a given $\kappa_*$.  Multiplied by $\kappa_*\mu_*$, the equality is linear in $\kappa_*$ and in $\mu_*$, so it is again a hyperbola with the asymptotes parallel to the axes.  It passes
through the two phase points and through the third point $(-\frac43\mu_2,-\frac12Y_2)$ of the HS curve with matrix~2: there the two factors are $t_1^2-\frac1{2\gamma_2}$ and $5t_2^2-\frac5{4\mu_2+\gamma_2}$, and their product is $5t_1^2t_2^2$ if and only if $q_{11}=1$.
So no composite lies above the HS curve with matrix~2.  This completes the proof of Theorem~\ref{th:badly}.\qed

\section{Proof for well-ordered phases}\label{sec:well}
In this section $\mu_1>\mu_2$, and we prove Proposition~\ref{pr:well}, and with it Theorem~\ref{th:direct}, and Corollary~\ref{cor:close}.  Sections~\ref{sec:se} and~\ref{sec:es} treat the two curves one after the other: they give the translation, its blocks and the conditions.  The conditions contain three free numbers $\sigma$, $\tau$, $B$, from which $t_3,t_4,t_5$ are found.  Section~\ref{sec:crit} shows, for both curves together, that suitable numbers exist, and this completes the proof of part~(a) of the proposition.  Parts~(b) and~(c) and the corollary are proved in Section~\ref{sec:where}, which ends with the critical values of $t_1,\dots,t_5$.

\subsection{The lower bound: \texorpdfstring{$I^{\sigma\varepsilon}$}{a stress and five strains}}\label{sec:se}
The lower curve bounds $\mu_*$ from below and $\kappa_*$ from above, so the hydrostatic field is a stress and the shear fields are strains.

\emph{The translation} touches phase~2 and has five parameters,
\begin{equation}\label{eq:Tse}
\boldsymbol T^{\sigma\varepsilon}=\sixmat{
\bA{\frac1{3\kappa_2}{-}t_1^2}&\bA{-\sqrt5\,t_1t_2}&\z&\z&\z&\z\\
\bA{-\sqrt5\,t_1t_2}&\bA{2\mu_2{-}5t_2^2}&\z&\z&\z&\z\\
\z&\z&\bB{\frac1{2\mu_2}{-}t_3^2}&\bB{-t_3t_4}&\bB{-\sqrt7\,t_3t_5}&\z\\
\z&\z&\bB{-t_3t_4}&\bB{3\kappa_2{-}t_4^2}&\bB{-\sqrt7\,t_4t_5}&\z\\
\z&\z&\bB{-\sqrt7\,t_3t_5}&\bB{-\sqrt7\,t_4t_5}&\bB{2\mu_2{-}7t_5^2}&\z\\
\z&\z&\z&\z&\z&\bC{2\mu_2}}.
\end{equation}

\emph{Conditions (i).}  For phase~2 they hold by~\eqref{eq:T}.  With the notation~\eqref{eq:dd}, for phase~1
\[
\cD_1-\boldsymbol T^{\sigma\varepsilon}=\sixmat{
\bA{t_1^2{-}\delta_\kappa}&\bA{\sqrt5\,t_1t_2}&\z&\z&\z&\z\\
\bA{\sqrt5\,t_1t_2}&\bA{5t_2^2{+}2(\mu_1{-}\mu_2)}&\z&\z&\z&\z\\
\z&\z&\bB{t_3^2{-}\delta_\mu}&\bB{t_3t_4}&\bB{\sqrt7\,t_3t_5}&\z\\
\z&\z&\bB{t_3t_4}&\bB{t_4^2{+}3(\kappa_1{-}\kappa_2)}&\bB{\sqrt7\,t_4t_5}&\z\\
\z&\z&\bB{\sqrt7\,t_3t_5}&\bB{\sqrt7\,t_4t_5}&\bB{7t_5^2{+}2(\mu_1{-}\mu_2)}&\z\\
\z&\z&\z&\z&\z&\bC{2(\mu_1{-}\mu_2)}}\ge0 .
\]
We take the equality in both inequalities that follow from the rule~\eqref{eq:rule}:
\begin{equation}\label{eq:se1}
\frac{t_1^2}{\delta_\kappa}-\frac{5t_2^2}{2(\mu_1-\mu_2)}=1,\qquad\frac{t_3^2}{\delta_\mu}-\frac{t_4^2}{3(\kappa_1-\kappa_2)}-\frac{7t_5^2}{2(\mu_1-\mu_2)}=1 .
\end{equation}
The first equation gives, with a positive parameter $\theta$,
\begin{equation}\label{eq:se2}
t_1^2=\delta_\kappa(1+\theta),\qquad5t_2^2=2(\mu_1-\mu_2)\,\theta,\qquad t_1,t_2>0 .
\end{equation}

\emph{Quasiconvexity.}  The numbers $q_{mn}$ in~\eqref{eq:Qform} are given in~\eqref{eq:se3}, Appendix~\ref{sec:blue}.

\emph{The parameters $t_3,t_4,t_5$.}  They satisfy the second equation~\eqref{eq:se1}, so two of them are free.  We express them by a pair of numbers $z=(\sigma,\tau)$ and a number $B>0$:
\begin{equation}\label{eq:se4}
t_3=\frac r{2\mu_2}\sqrt{3(\mu_1-\mu_2)B},\qquad t_4=\sqrt3\,r\sigma,\qquad t_5=\sqrt3\,r\tau,\qquad r^{-2}=\frac32\Bigl[\frac{\mu_1}{\mu_2}B-\phi(z)\Bigr],
\end{equation}
where $r>0$ and the form $\phi$ is given in~\eqref{eq:forms}.  Then
\begin{equation}\label{eq:se5}
\begin{gathered}
1-q_{44}=\tfrac32r^2\,\bigl[B-\vphi_2(z)\bigr],\qquad1-q_{33}=\frac{3\mu_1}{2\mu_2}\,r^2\,\bigl[B-\vphi_1(z)\bigr],\\
1-q_{22}=\frac{3(3\kappa_2+4\mu_1)}{2(3\kappa_2+4\mu_2)}\,r^2\,\bigl[B-\chi_2(z)\bigr]
\end{gathered}
\end{equation}
with three quadratic forms of $\sigma$ and $\tau$.  We write these forms for this and for the next case at once: here $j=2$, $i=1$, and in the next case $j=1$, $i=2$.  Let
\begin{equation}\label{eq:forms}
\begin{aligned}
\phi&=\frac{2\sigma^2}{3(\kappa_i-\kappa_j)}+\frac{7\tau^2}{\mu_i-\mu_j},\qquad
\ell=\frac{\sqrt5\,[2\mu_j\sigma+(3\kappa_j+8\mu_j)\tau]}{3(\kappa_j+2\mu_j)},\qquad
\vphi_0=\phi+\frac{2(\sigma+\tau)^2}{3(\kappa_j+2\mu_j)},\\
\vphi_1&=\frac{\mu_j}{\mu_i}\Bigl[\phi+\frac{4\mu_j\sigma^2+8\mu_j\sigma\tau+(21\kappa_j+32\mu_j)\tau^2}{2\mu_j(3\kappa_j+4\mu_j)}\Bigr],\\
\vphi_2&=\phi+\frac{2\mu_j\sigma^2-8\mu_j\sigma\tau+(9\kappa_j+20\mu_j)\tau^2}{\mu_j(3\kappa_j+4\mu_j)},\\
\chi_p&=\frac{3\kappa_p+4\mu_j}{3\kappa_p+4\mu_i}\Bigl[\vphi_0+\frac{\ell^2}{Y_j+2\mu_p}\Bigr]\quad(p=1,2).
\end{aligned}
\end{equation}
So three of the conditions~\eqref{eq:wave} say that $B$ is not smaller than the forms $\vphi_1$, $\vphi_2$, $\chi_2$ at the pair $z$.

\emph{The condition for the blue block of $\boldsymbol Q$} contains also $\theta$, and it has a geometric meaning.  Let $z$ be normalised by the condition $\ell(z)=1$.  We introduce, again for both cases, the variables
\begin{equation}\label{eq:lam}
\lambda=\frac{4\mu_i-X}{X-4\mu_j},\qquad u=\frac\epsilon{Y-Y_j},\qquad\epsilon=1\ \text{(lower curve)},\quad\epsilon=-1\ \text{(upper curve)}
\end{equation}
in the $Y$-plane and consider the straight line
\begin{equation}\label{eq:L}
u=L(\lambda)=\epsilon\vphi_0(z)+\lambda B
\end{equation}
and the level curve $\psi(X,Y)=c$ with
\begin{equation}\label{eq:disc}
c=\frac{\kappa_2}{\kappa_1}\,\frac{1+\theta}\theta .
\end{equation}
We say that the line \emph{touches} the level curve if it is tangent to it, and also if the level curve is itself a straight line in the variables $(\lambda,u)$ and $L$ is parallel to it.  As shown in Appendix~\ref{sec:blue}, if the line~\eqref{eq:L} touches the level curve, then the determinant of the blue block is not negative:
\begin{equation}\label{eq:se6}
(1-q_{11})(1-q_{22})-q_{12}^2\ge0 .
\end{equation}

\emph{The bound.}  The first block of $\cD_*-\boldsymbol T\ge0$ gives
\begin{equation}\label{eq:seb}
\Bigl(\frac1{3\kappa_*}-\frac1{3\kappa_2}+t_1^2\Bigr)\bigl(2\mu_*-2\mu_2+5t_2^2\bigr)\ \ge\ 5t_1^2t_2^2 .
\end{equation}
Since $\kappa_*\le\kappa_1$, the first factor is at least $\delta_\kappa\theta>0$, so this is a lower bound for $\mu_*$ at a given $\kappa_*$.  By~\eqref{eq:se2} the equality describes the hyperbola through the two phase points
with the value of $c$ given in~\eqref{eq:disc}, and~\eqref{eq:seb} is the inequality $c(\kappa_*,\mu_*)\le c$.  A larger $\theta$ gives a stronger bound; the quasiconvexity limits it.  As in Section~\ref{sec:ee}, the hyperbola passes through the third point $(-\frac43\mu_2,-\frac12Y_2)$ of the HS curve if and only if $q_{11}=1$.  So $q_{11}=1$ for $c=c_2$.
The result is the following.

\begin{lemma}\label{lem:se}
Let $\ell(z)=1$ and $B>0$, let $\vphi_1(z)$, $\vphi_2(z)$ and $\chi_2(z)$ be at most $B$, let $c\ge c_2$ and $c>\kappa_2/\kappa_1$, and let the line~\eqref{eq:L} touch the level curve $\psi=c$.  Then the matrix~\eqref{eq:Tse} with the parameters~\eqref{eq:se2}, \eqref{eq:se4} and with $\theta$ from~\eqref{eq:disc} satisfies the conditions~\eqref{eq:cond}, and $c(\kappa_*,\mu_*)\le c$ for every isotropic composite that contains both phases.
\end{lemma}
\begin{proof}
From $c>\kappa_2/\kappa_1$ we have $\theta>0$.  In~\eqref{eq:se4} $r^{-2}>0$, because $B\ge\vphi_2(z)>0$, $\vphi_2\ge\phi$ and $\mu_1>\mu_2$.  The conditions (i) hold by~\eqref{eq:se1}, and $q_{22},q_{33},q_{44}\le1$ by~\eqref{eq:se5}.  By~\eqref{eq:se3} the number $q_{11}$ increases with $\theta$, so it decreases when $c$ increases, and it is $1$ for $c=c_2$.  So
$q_{11}\le1$ for $c\ge c_2$.  The last condition~\eqref{eq:wave} is~\eqref{eq:se6}.
\end{proof}

\subsection{The upper bound: \texorpdfstring{$I^{\varepsilon\sigma}$}{a strain and five stresses}}\label{sec:es}
The upper curve bounds $\mu_*$ from above and $\kappa_*$ from below, so the hydrostatic field is a strain and the shear fields are stresses.

\emph{The translation} touches phase~1, which has the smaller shear compliance:
\begin{equation}\label{eq:Tes}
\boldsymbol T^{\varepsilon\sigma}=\sixmat{
\bA{3\kappa_1{-}t_1^2}&\bA{-\sqrt5\,t_1t_2}&\z&\z&\z&\z\\
\bA{-\sqrt5\,t_1t_2}&\bA{\frac1{2\mu_1}{-}5t_2^2}&\z&\z&\z&\z\\
\z&\z&\bB{2\mu_1{-}t_3^2}&\bB{-t_3t_4}&\bB{-\sqrt7\,t_3t_5}&\z\\
\z&\z&\bB{-t_3t_4}&\bB{\frac1{3\kappa_1}{-}t_4^2}&\bB{-\sqrt7\,t_4t_5}&\z\\
\z&\z&\bB{-\sqrt7\,t_3t_5}&\bB{-\sqrt7\,t_4t_5}&\bB{\frac1{2\mu_1}{-}7t_5^2}&\z\\
\z&\z&\z&\z&\z&\bC{\frac1{2\mu_1}}}.
\end{equation}

\emph{Conditions (i).}  For phase~1 they hold by~\eqref{eq:T}.  For phase~2
\[
\cD_2-\boldsymbol T^{\varepsilon\sigma}=\sixmat{
\bA{t_1^2{-}3(\kappa_1{-}\kappa_2)}&\bA{\sqrt5\,t_1t_2}&\z&\z&\z&\z\\
\bA{\sqrt5\,t_1t_2}&\bA{5t_2^2{+}\delta_\mu}&\z&\z&\z&\z\\
\z&\z&\bB{t_3^2{-}2(\mu_1{-}\mu_2)}&\bB{t_3t_4}&\bB{\sqrt7\,t_3t_5}&\z\\
\z&\z&\bB{t_3t_4}&\bB{t_4^2{+}\delta_\kappa}&\bB{\sqrt7\,t_4t_5}&\z\\
\z&\z&\bB{\sqrt7\,t_3t_5}&\bB{\sqrt7\,t_4t_5}&\bB{7t_5^2{+}\delta_\mu}&\z\\
\z&\z&\z&\z&\z&\bC{\delta_\mu}}\ge0 .
\]
Again we take the equality in both inequalities that follow from the rule~\eqref{eq:rule},
\begin{equation}\label{eq:es1}
\frac{t_1^2}{3(\kappa_1-\kappa_2)}-\frac{5t_2^2}{\delta_\mu}=1,\qquad\frac{t_3^2}{2(\mu_1-\mu_2)}-\frac{t_4^2}{\delta_\kappa}-\frac{7t_5^2}{\delta_\mu}=1,
\end{equation}
and solve the first one with a positive parameter $\theta$:
\begin{equation}\label{eq:es2}
t_1^2=3(\kappa_1-\kappa_2)(1+\theta),\qquad5t_2^2=\delta_\mu\,\theta,\qquad t_1,t_2>0 .
\end{equation}

\emph{Quasiconvexity.}  The numbers $q_{mn}$ in~\eqref{eq:Qform} are given in~\eqref{eq:es3}, Appendix~\ref{sec:blue}.

\emph{The parameters $t_3,t_4,t_5$.}  The second equation~\eqref{eq:es1} is satisfied by
\begin{equation}\label{eq:es4}
\begin{gathered}
t_3=2r\sqrt{3(\mu_1-\mu_2)B},\qquad t_4=\frac{2r\sigma}{\sqrt3\,\kappa_1},\qquad t_5=\frac{\sqrt3\,r\tau}{\mu_1},\\
r^{-2}=6\Bigl[B+\phi(z)+\frac{2\sigma^2}{3\kappa_1}+\frac{7\tau^2}{\mu_1}\Bigr],\qquad r>0,
\end{gathered}
\end{equation}
where $z=(\sigma,\tau)$, $B>0$, and $\phi$ is the form~\eqref{eq:forms} with $j=1$, $i=2$; now $\phi$ is negative definite.  With the other forms~\eqref{eq:forms}
\begin{equation}\label{eq:es5}
\begin{gathered}
1-q_{44}=6r^2\,\bigl[B+\vphi_2(z)\bigr],\qquad1-q_{33}=\frac{6\mu_2}{\mu_1}\,r^2\,\bigl[B+\vphi_1(z)\bigr],\\
1-q_{22}=\frac{6(3\kappa_1+4\mu_2)}{3\kappa_1+4\mu_1}\,r^2\,\bigl[B+\chi_1(z)\bigr] .
\end{gathered}
\end{equation}

\emph{The condition for the blue block of $\boldsymbol Q$.}  Let $\ell(z)=1$.  Again~\eqref{eq:se6} holds if the line~\eqref{eq:L}, now for $\epsilon=-1$, touches the level curve $\psi(X,Y)=c$, now with
\begin{equation}\label{eq:disc2}
c=\frac{\mu_1}{\mu_2}\,\frac\theta{1+\theta}
\end{equation}
(Appendix~\ref{sec:blue}).

\emph{The bound.}  The first block of $\cD_*-\boldsymbol T\ge0$ gives
\begin{equation}\label{eq:esb}
\bigl(3\kappa_*-3\kappa_1+t_1^2\bigr)\Bigl(\frac1{2\mu_*}-\frac1{2\mu_1}+5t_2^2\Bigr)\ \ge\ 5t_1^2t_2^2 .
\end{equation}
Since $\kappa_*\ge\kappa_2$, the first factor is positive, so this is an upper bound for $\mu_*$ at a given $\kappa_*$.  The equality describes the hyperbola through the two phase points with the value of $c$ given in~\eqref{eq:disc2}, and~\eqref{eq:esb} is the inequality $c(\kappa_*,\mu_*)\ge c$.  As in Section~\ref{sec:ss}, $q_{11}=1$ for $c=c_1$.

\begin{lemma}\label{lem:es}
Let $\ell(z)=1$ and $B>0$, let $-\vphi_1(z)$, $-\vphi_2(z)$ and $-\chi_1(z)$ be at most $B$, let $c\le c_1$ and $c<\mu_1/\mu_2$, and let the line~\eqref{eq:L} touch the level curve $\psi=c$.  Then the matrix~\eqref{eq:Tes} with the parameters~\eqref{eq:es2}, \eqref{eq:es4} and with $\theta$ from~\eqref{eq:disc2} satisfies the conditions~\eqref{eq:cond}, and $c(\kappa_*,\mu_*)\ge c$ for every isotropic composite that contains both phases.
\end{lemma}
\begin{proof}
From $c<\mu_1/\mu_2$ we have $\theta>0$.  By a direct computation $\frac{2\sigma^2}{3\kappa_1}+\frac{7\tau^2}{\mu_1}>\vphi_2-\phi$ for all $z\ne0$, so $r^{-2}>6[B+\vphi_2(z)]\ge0$ in~\eqref{eq:es4}.  The rest is as in the proof of Lemma~\ref{lem:se}, with~\eqref{eq:es1}, \eqref{eq:es5} and~\eqref{eq:es3}; now $c$ increases with $\theta$, so
$q_{11}\le1$ for $c\le c_1$.
\end{proof}

\subsection{The critical values}\label{sec:crit}
\begin{figure}[htbp]\centering
\includegraphics[width=0.88\textwidth,trim=0 12 0 0,clip]{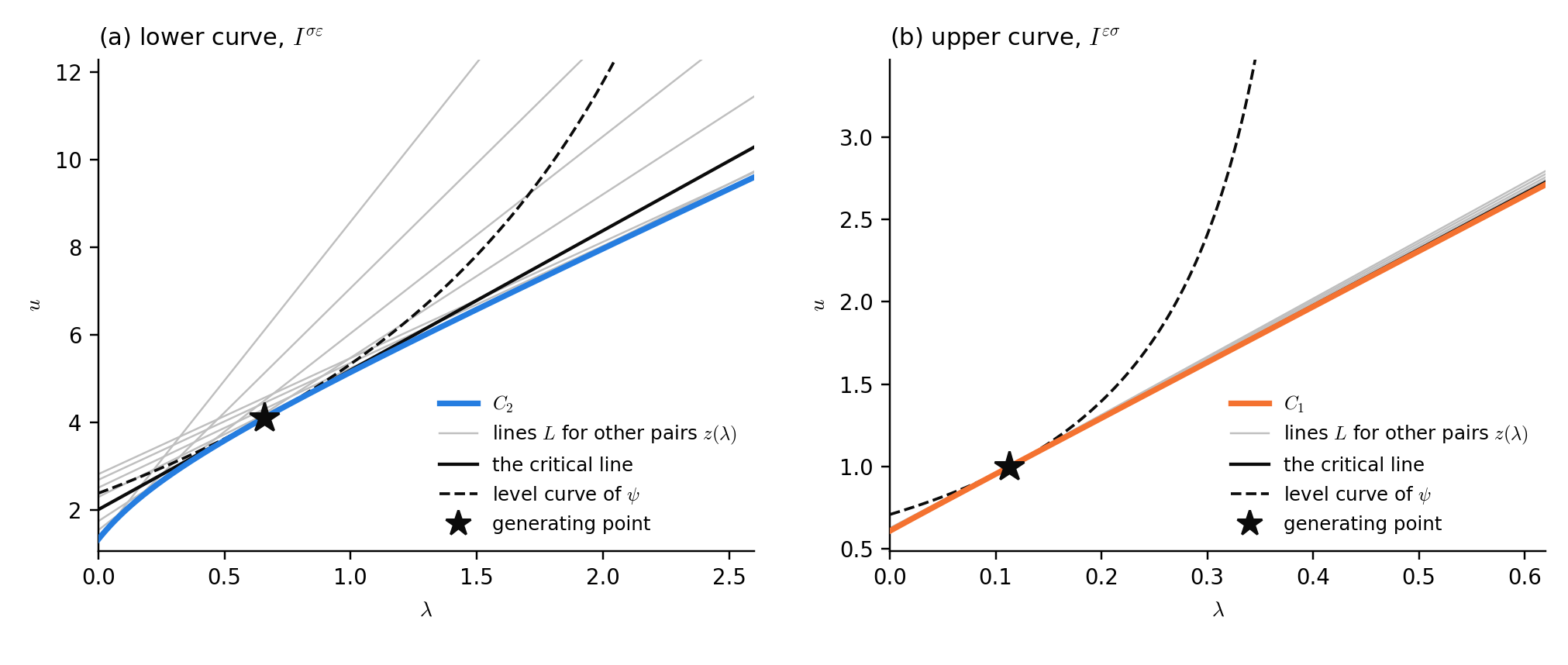}
\caption{The choice of $z$ and $B$ for the phases $(1,1)$ and $(0.1,0.1)$ of Fig.~\ref{fig:bounds}b, in the variables~\eqref{eq:lam}.  The curve $C_2$ or $C_1$ is the envelope of the lines~\eqref{eq:L} of the pairs $z(\lambda)$ with $B=\vphi_2(z)$ or $B=-\vphi_1(z)$.  The critical line touches it at the generating point and lies between it and the level curve of $\psi$ through this point.}\label{fig:lines}
\end{figure}

It remains to find the pair $z=(\sigma,\tau)$ and the number $B$ that satisfy the conditions of Lemma~\ref{lem:se} with $c=c_{\max}$ and those of Lemma~\ref{lem:es} with $c=c_{\min}$.  The idea is seen in the variables $(\lambda,u)$ of~\eqref{eq:lam}.  There the curve $C_2$ (or $C_1$) is the envelope of the straight lines~\eqref{eq:L} with $B=\vphi_2(z)$ (or $B=-\vphi_1(z)$) for a family of pairs $z$, and the generating point is the
point where this envelope touches a level curve of $\psi$.  The line that we need is their common tangent at this point (Fig.~\ref{fig:lines}).

We treat the two curves together.  As before, $j=2$, $i=1$, $\epsilon=1$ for the lower and $j=1$, $i=2$, $\epsilon=-1$ for the upper curve.  Let $k=2$, $k'=1$ for the lower and $k=1$, $k'=2$ for the upper curve.  So we look for the maximum of $\epsilon F_k$.

\paragraph{The curves $C_1$ and $C_2$ as envelopes.}
The interval $4\mu_2<X<4\mu_1$ is $0<\lambda<\infty$.  The end $\lambda=0$ is $X=4\mu_i$, and $\lambda=\infty$ is the abscissa $X=4\mu_j$ of the HS point.
The forms $\epsilon\vphi_0$ and $\epsilon\vphi_k$ are positive definite (Appendix~\ref{sec:blue}).  Let
\begin{equation}\label{eq:Uk}
u_k(\lambda)=\min_{\ell(z)=1}\bigl[\epsilon\vphi_0(z)+\lambda\,\epsilon\vphi_k(z)\bigr],\qquad0\le\lambda<\infty .
\end{equation}
The graph of $u_k$ is the curve $C_k$, with $s=1/(1+\lambda)$ on $C_2$ and $s=\lambda/(1+\lambda)$ on $C_1$; from here on we use $\lambda$ as the parameter and write $F_k(\lambda)$.  That the graph is $C_k$ is an algebraic identity: the minimum is $1/(\hat\ell\cdot\boldsymbol M^{-1}\cdot\hat\ell)$, where $\boldsymbol M$ is the matrix of
the form $\epsilon\vphi_0+\lambda\,\epsilon\vphi_k$ and $\ell(z)=\hat\ell\cdot z$, and it is equal to $\epsilon/(Y-Y_j)$ with $Y$ from~\eqref{eq:C}.
(The forms~\eqref{eq:forms} are also those of the bounds of~\cite{Gm3D} for prescribed volume fractions, see~\eqref{eq:U}; the proof of Proposition~\ref{pr:well} does not use these bounds.)

The minimum is attained at one pair $z(\lambda)$, which depends continuously on $\lambda\in[0,\infty]$; $z(\infty)$ is the minimiser of $\epsilon\vphi_k$ under $\ell=1$.  Let
\[
A(\lambda)=\epsilon\vphi_0(z(\lambda)),\qquad B(\lambda)=\epsilon\vphi_k(z(\lambda)),\qquad u_k=A+\lambda B .
\]
As a minimum of linear functions of $\lambda$, $u_k$ is concave, and $u_k'=B$.  So $B$ is nonincreasing, and $B(\infty)=\lim_{\lambda\to\infty}u_k(\lambda)/\lambda$.

\paragraph{The level curves of $\psi$.}
In the variables $(\lambda,u)$ the level curve $\Gamma$ of $\psi$ with the level $c$, that is $(X+3\kappa_2)(Y+2\mu_1)=c\,(X+3\kappa_1)(Y+2\mu_2)$, is the graph of a fractional linear function $u_\Gamma(\lambda)$.  For every $c$ it passes through the points with
$X=-3\kappa_p$, $Y=-2\mu_p$, $p=1,2$, that is
\begin{equation}\label{eq:pp}
\bar\lambda_p=-\frac{3\kappa_p+4\mu_i}{3\kappa_p+4\mu_j}<0,\qquad \bar u_p=-\frac{\epsilon}{Y_j+2\mu_p} .
\end{equation}
This explains the form $\chi_p$: for every pair $z$ with $\ell(z)=1$
\begin{equation}\label{eq:chord}
\epsilon\chi_p(z)=\frac{\epsilon\vphi_0(z)-\bar u_p}{0-\bar\lambda_p},
\end{equation}
the slope of the line from $(\bar\lambda_p,\bar u_p)$ to $(0,\epsilon\vphi_0(z))$.  We call a point $(\lambda,u)$ \emph{admissible} if $0\le\lambda<\infty$, $u>0$ and $Y>0$.  The points of $C_k$ with $\lambda<\infty$ are admissible.

\begin{lemma}\label{lem:level}
Let $c=c_j$, or let $\epsilon c>\epsilon c_j$ and let $\Gamma$ contain an admissible point with the abscissa $\lambda_1$.
\begin{itemize}
\item[(a)] If $c=c_j$, then $u_\Gamma$ is an increasing linear function, and we put $\lambda_*=\infty$.  Otherwise $u_\Gamma$ has a pole $\lambda_*\in(\lambda_1,\infty)$, and it is increasing and strictly convex on $(-\infty,\lambda_*)$.
\item[(b)] At an admissible point $\epsilon\psi\le\epsilon c$ if and only if $\lambda\ge\lambda_*$ or $u\le u_\Gamma(\lambda)$, and $\epsilon\psi<\epsilon c$ if and only if $\lambda\ge\lambda_*$ or $u<u_\Gamma(\lambda)$.
\end{itemize}
\end{lemma}
\begin{proof}
(a) On $\Gamma$ the ratio $(Y+2\mu_2)/(Y+2\mu_1)$ is a constant positive multiple of $(X+3\kappa_2)/(X+3\kappa_1)$, and both are increasing functions.  So $Y$ increases with $X$ on $\Gamma$.  By~\eqref{eq:lam} $\lambda$ decreases with $X$ and $u$ decreases with $Y$ for the lower curve, and both increase for the upper curve.  In both cases $u_\Gamma$ increases with $\lambda$.  Hence $u_\Gamma$ is an increasing linear function, or it is a constant plus a
positive multiple of $1/(\lambda_*-\lambda)$, which is increasing and strictly convex for $\lambda<\lambda_*$.  It remains to find the pole, that is, the point where $\Gamma$ crosses the line $Y=Y_j$.  Let $q(\lambda)=\epsilon\psi(X(\lambda),Y_j)$.  As $\psi$ increases with $X$, $q$ is decreasing, and
$q(\infty)=\epsilon c_j$.  At a fixed $\lambda$, among the admissible points, $\epsilon\psi$ increases with $u$ and tends to $q(\lambda)$ as $u\to\infty$, because $\psi$ decreases with $Y$.  If $c=c_j$, then $\Gamma$ crosses the line $Y=Y_j$ at $\lambda=\infty$, and $u_\Gamma$ is linear.  Otherwise
$q(\lambda_1)>\epsilon c>\epsilon c_j$, so $q(\lambda_*)=\epsilon c$ for some $\lambda_*\in(\lambda_1,\infty)$.

(b) If $\lambda\ge\lambda_*$, then $\epsilon\psi<q(\lambda)\le\epsilon c$.  Let $\lambda<\lambda_*$.  The admissible points with the abscissa $\lambda$ form an interval $u>u_0(\lambda)$, on which $\epsilon\psi$ increases to $q(\lambda)>\epsilon c$.  Either $\epsilon\psi=\epsilon c$ at one point of this interval, $u=u_\Gamma(\lambda)$, or
$\epsilon\psi>\epsilon c$ on the whole interval, and then $u_\Gamma(\lambda)\le u_0(\lambda)$.  In both cases the statement holds.
\end{proof}

\paragraph{The pair $z$ and the number $B$.}
We need two facts about the forms~\eqref{eq:forms}.  They are polynomial inequalities in the moduli, proved in Appendix~\ref{sec:algebra}.
\begin{itemize}
\item[(A1)] Lower curve: $\vphi_1\le\frac14\vphi_2+\frac34\chi_2$ for all pairs $z$.
\item[(A2)] Upper curve: if $\vphi_2\ge\vphi_1$ at the pair $z(0)$, then $\vphi_2\ge\vphi_1$ at all pairs $z(\lambda)$, $0\le\lambda\le\infty$.  If $\vphi_2<\vphi_1$ at the pair $z(0)$, then $\psi(\BM_2)<c_1$, and $-\vphi_2(z(0))<u_\Gamma'(0)$ for the level curve $\Gamma$ through $\BM_2$.
\end{itemize}

\begin{lemma}\label{lem:pair}
Let $\epsilon c$ be the maximum of $\epsilon F_k$, let it be reached at $\lambda_1\in[0,\infty]$, and let $\Gamma$ be the level curve of the level $c$.  Let $L_0(\lambda)=A_0+B_0\lambda$ be the function $u_\Gamma$ itself if $c=c_j$, and the tangent to $u_\Gamma$ at $\lambda_1$ otherwise.  Then $u_k\le L_0$ on $[0,\infty)$, and there is a
pair $z$ with $\ell(z)=1$ such that
\begin{equation}\label{eq:key}
\epsilon\vphi_0(z)\le A_0,\qquad\max\bigl(\epsilon\vphi_1(z),\epsilon\vphi_2(z),\epsilon\chi_1(z),\epsilon\chi_2(z)\bigr)\le B_0 .
\end{equation}
If $c\ne c_j$, then $\epsilon\vphi_0(z)=A_0$.
\end{lemma}
\begin{proof}
At $\lambda=\infty$ the curve $C_k$ is at the HS point, so $\epsilon c\ge\epsilon c_j$, and if $c\ne c_j$, then $\lambda_1<\infty$.  So Lemma~\ref{lem:level} applies.

\emph{The inequality $u_k\le L_0$.}  If $c=c_j$, it is Lemma~\ref{lem:level}(b).  If $c\ne c_j$, then $u_k\le u_\Gamma$ on $[0,\lambda_*)$ by Lemma~\ref{lem:level}(b), with equality at $\lambda_1$.  So $u_k'(\lambda_1)=B_0$ if $\lambda_1>0$, and $u_k'(0)\le B_0$ if $\lambda_1=0$.  As $u_k$ is concave, $u_k\le L_0$.

\emph{The forms $\vphi_0$ and $\vphi_k$.}  Let $c\ne c_j$ and $z=z(\lambda_1)$.  If $\lambda_1>0$, then $B(\lambda_1)=B_0$ and $A(\lambda_1)=A_0$.  If $\lambda_1=0$, then $A(0)=u_k(0)=A_0$ and $B(0)\le B_0$.  Now let $c=c_j$.  Then $B(\infty)=\lim u_k(\lambda)/\lambda\le B_0$.  Let $\lambda'$ be the smallest
$\lambda\in[0,\infty]$ with $B(\lambda)\le B_0$, and $z=z(\lambda')$.  If $\lambda'=0$, then $A(0)=u_k(0)\le A_0$.  If $\lambda'>0$, then $B\ge B_0$ on $[0,\lambda')$, so $A(\lambda)=u_k(\lambda)-\lambda B(\lambda)\le L_0(\lambda)-\lambda B_0=A_0$ there, and $A(\lambda')\le A_0$ by continuity.  In all cases
$\epsilon\vphi_0(z)\le A_0$ and $\epsilon\vphi_k(z)\le B_0$.

\emph{The forms $\chi_1$ and $\chi_2$.}  By Lemma~\ref{lem:level}(a) a tangent to $u_\Gamma$ lies below $u_\Gamma$ on $(-\infty,\lambda_*)$, and $\bar\lambda_p<0\le\lambda_1$.  So $\bar u_p=u_\Gamma(\bar\lambda_p)\ge A_0+B_0\bar\lambda_p$, and by~\eqref{eq:chord} $\epsilon\chi_p(z)\le(A_0-\bar u_p)/(-\bar\lambda_p)\le B_0$.

\emph{The form $\vphi_{k'}$.}  For the lower curve use (A1).  For the upper curve let first $\vphi_2\ge\vphi_1$ at $z(0)$.  By (A2) $-\vphi_2(z)\le-\vphi_1(z)\le B_0$, because $z$ is one of the pairs $z(\lambda)$.  Now let $\vphi_2<\vphi_1$ at $z(0)$, and let $\Gamma_L$ be the level curve through $\BM_2$.  By (A2) Lemma~\ref{lem:level} applies to it with
$\lambda_1=0$, and $u_1'(0)=-\vphi_1(z(0))<-\vphi_2(z(0))<u_{\Gamma_L}'(0)$.  So the tangent to $u_{\Gamma_L}$ at $\lambda=0$ lies above the concave function $u_1$ and below $u_{\Gamma_L}$, strictly for $\lambda>0$.  By Lemma~\ref{lem:level}(b) $\epsilon F_1$ has its maximum at $\BM_2$ and only there.  Hence $\Gamma=\Gamma_L$,
$\lambda_1=0$, $z=z(0)$, and $-\vphi_2(z)<u_\Gamma'(0)=B_0$.
\end{proof}

\begin{proof}[Proof of Proposition~\ref{pr:well}(a)]
Take one of the two curves, let $\epsilon c$ be the maximum of $\epsilon F_k$, and take $z$ and $B=B_0$ from Lemma~\ref{lem:pair}; $B_0>0$, because $u_\Gamma$ is increasing.  By~\eqref{eq:key} the forms $\epsilon\vphi_1$, $\epsilon\vphi_2$ and $\epsilon\chi_j$ are at most $B$ at the pair $z$.  Since $C_k$ contains the HS point, $\epsilon c\ge\epsilon c_j$, and
$\kappa_2/\kappa_1<c<\mu_1/\mu_2$, because $c$ is the value of $\psi$ at a point with positive $X$ and $Y$.
If $c=c_j$, then the line~\eqref{eq:L} is parallel to $L_0=u_\Gamma$.  If $c\ne c_j$, then $\epsilon\vphi_0(z)=A_0$, so the line~\eqref{eq:L} is $L_0$, which is tangent to $\Gamma$.  In both cases the line touches $\Gamma$, and Lemma~\ref{lem:se} (lower curve) or Lemma~\ref{lem:es} (upper curve) gives the inequality.
\end{proof}

\subsection{The extremal points and the Hashin--Shtrikman curves}\label{sec:where}
It remains to show where $F_2$ has its maximum and $F_1$ its minimum.  On the curves $C_2$ and $C_1$ the abscissa $X=4\mu_s$ takes only the values between $4\mu_2$ and $4\mu_1$, that is, $0\le s\le1$.  So the answer depends on where the stationary points of $F_2$ and $F_1$ lie relative to this interval.
By~\eqref{eq:dF} it is enough to know the sign of the polynomials $\Phi_-$ and $\Phi_+$ on this interval.  We write them in the form
\begin{equation}\label{eq:Bern}
\Phi_-=\sum_{i=0}^4\binom4i\,b_i^-\,s^i(1-s)^{4-i},\qquad\Phi_+=\sum_{i=0}^4\binom4i\,b_i^+\,s^{4-i}(1-s)^i .
\end{equation}
So $b_0^\mp$ is the value at the HS point, and $b_4^\mp$ is the value at the Berryman--Milton point.  We use the following fact, proved in Appendix~\ref{sec:algebra}.
\begin{itemize}
\item[(A3)] For each of the two curves, if $b_i\le0$, then $b_{i+1}<0$, $i=0,1,2,3$.
\end{itemize}

\begin{proof}[Proof of Proposition~\ref{pr:well}(b),\,(c)]
Consider first $F_2$ and $\Phi_-$.
\begin{itemize}
\item $F_2'(0)\le0$, that is, $b_0\le0$.  By (A3) all other coefficients are negative, so $F_2'<0$ for $0<s\le1$.  $F_2$ decreases, and the maximum is only at the end $s=0$, the point $\HS_2$.
\item $F_2'(1)\ge0$, that is, $b_4\ge0$.  By (A3) all other coefficients are positive, so $F_2'>0$ for $0\le s<1$.  $F_2$ increases, and the maximum is only at the other end $s=1$, the point $\BM_1$.
\item $F_2'(0)>0$ and $F_2'(1)<0$, that is, $b_0>0$ and $b_4<0$.  By (A3) the sequence $b_0,\dots,b_4$ changes its sign only once.  Divided by $(1-s)^4$, $\Phi_-$ is a polynomial in $s/(1-s)$ with the coefficients $\binom4ib_i$.  By the rule of Descartes it has exactly one positive root.  So $F_2'$ has exactly one zero $s_0$ in $(0,1)$, $F_2$ increases up to $s_0$ and decreases after it, and the maximum is only at $s_0$.  The level curve of $\psi$ is tangent to $C_2$ there.
\end{itemize}
In the first case $F_2'(1)<0$, so the first two cases exclude each other.  For $F_1$ and $\Phi_+$ the proof is the same, with the ends exchanged and with a minimum instead of the maximum: the HS point $\HS_1$ is at $s=1$, and the point $\BM_2$ is at $s=0$.
\end{proof}

\begin{proof}[Proof of Corollary~\ref{cor:close}]
The HS curves and the points between them are attained, as in Section~\ref{sec:badly}.  The first three statements follow from this and from Theorem~\ref{th:direct}.  For $\Delta_\kappa\to0$ the left sides of~\eqref{eq:HSl} and~\eqref{eq:HSu} tend to zero, and the right sides have positive limits.
\end{proof}
If the phases are close to each other, so that $\Delta_\kappa$ and $\Delta_\mu$ are small, both conditions become
\begin{equation}\label{eq:weak}
\frac{\kappa_1-\kappa_2}{\mu_1-\mu_2}<\frac{(3\kappa+8\mu)^2}{168\,\mu^2},
\end{equation}
to the leading order, where $\kappa$ and $\mu$ are the common values of the moduli.  If the two phases have the same Poisson ratio $\nu$, the left side is $\kappa/\mu$, and the inequality fails
for $-0.06<\nu<0.46$; for example, for $\nu=0.3$ the left side is $2.17$ and the right side $1.25$.  So two phases with the same Poisson ratio in this range and nearly equal moduli do not satisfy the conditions.

\begin{figure}[htbp]\centering
\includegraphics[width=0.93\textwidth,trim=0 22 0 0,clip]{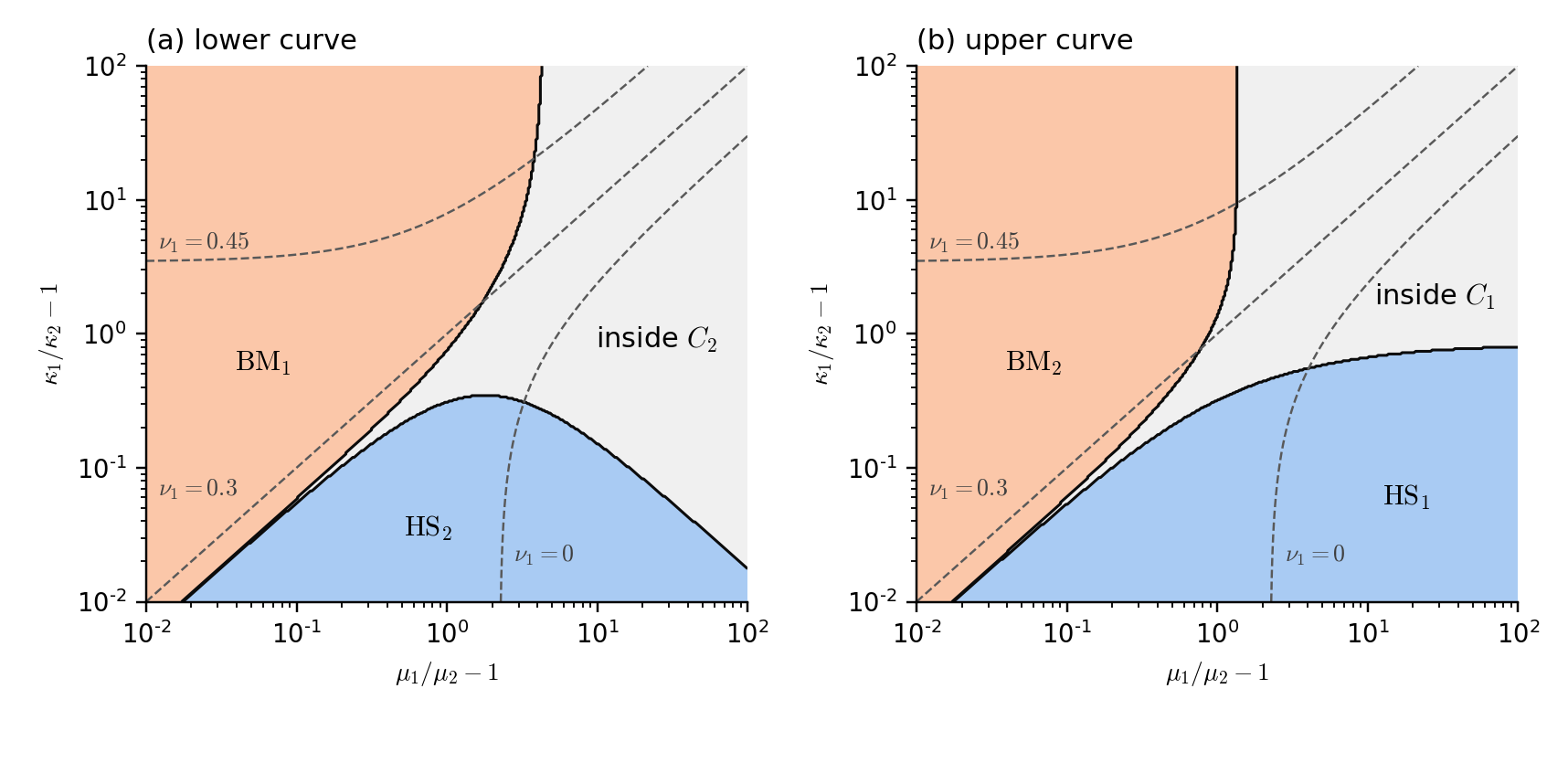}
\caption{Well-ordered phases, Poisson ratio $\nu_2=0.3$ of the softer phase: the points that give the two curves (Table~\ref{tab:third}).  Blue: the HS point, so that the curve is attained.  Orange: the Berryman--Milton point, the other end of $C_2$ or $C_1$.  Grey: an interior point of $C_2$ or $C_1$.  Dashed: phase~1 with the Poisson ratio $\nu_1$.}\label{fig:map}
\end{figure}

Figure~\ref{fig:map} shows the three cases for the Poisson ratio $0.3$ of phase~2.  It can happen that only one of the two curves is an HS curve.  For example, for $(\kappa_2,\mu_2)=(\frac{13}6,1)$, $\kappa_1=1.45\,\kappa_2$ and $\mu_1=4.6$ the upper curve is the HS curve with matrix~1, but the lower curve is given by an interior point of $C_2$, $s_0=0.106$.

\paragraph{The critical values of $t_1,\dots,t_5$.}  Now the translation of each of the two curves can be written down.  Find $c=c_{\max}$ or $c=c_{\min}$ by Proposition~\ref{pr:well}; $\theta$ follows from~\eqref{eq:disc} or~\eqref{eq:disc2}, and $t_1,t_2$ from~\eqref{eq:se2} or~\eqref{eq:es2}.  The pair $z(\lambda)$ is found from two linear equations: it is proportional to
$\boldsymbol M^{-1}\cdot\hat\ell$, with the factor given by $\ell(z)=1$.  By the proof of Lemma~\ref{lem:pair} we take
\begin{itemize}
\item an extremum inside the interval, at $\lambda_1$: $z=z(\lambda_1)$ and $B=\epsilon\vphi_k(z)$;
\item an extremum at the end $\lambda=0$ (the point $\BM_1$ or $\BM_2$): $z=z(0)$ and $B=u_\Gamma'(0)$, the slope of the level curve through this point;
\item an extremum at the HS point: $B$ is the slope of the straight line $u_\Gamma$, and $z=z(\lambda)$ for the smallest $\lambda\in[0,\infty]$ with $\epsilon\vphi_k(z(\lambda))\le B$.
\end{itemize}
Then~\eqref{eq:se4} or~\eqref{eq:es4} gives $t_3,t_4,t_5$.  In the first case also $q_{44}=1$ (lower curve) or $q_{33}=1$ (upper curve).

\section{Relation to the bounds for prescribed volume fractions}\label{sec:union}
\paragraph{The bounds of~\cite{Gm3D}.}  For prescribed volume fractions the point $(X,Y)$ of every isotropic composite lies in a region
\begin{equation}\label{eq:R}
\cR=\{\,4\mu_{\min}\le X\le4\mu_{\max},\ Y_-(X)\le Y\le Y_+(X)\,\}
\end{equation}
that does not depend on the volume fractions, where $\mu_{\min}$ and $\mu_{\max}$ are the smaller and the larger of $\mu_1$, $\mu_2$, and $Y_\pm$ are continuous positive functions.  Its corners are the points~\eqref{eq:corners}: for well-ordered phases the upper side $Y_+$ joins $\BM_2$ to $\HS_1$ and the lower side $Y_-$ joins $\HS_2$ to $\BM_1$, for badly ordered phases $Y_+$ joins $\BM_1$ to $\HS_2$ and $Y_-$ joins $\HS_1$ to $\BM_2$ (Fig.~\ref{fig:bounds}a,\,b).  For well-ordered phases the sides are given by one formula~\cite{Gm3D}: for $0<\lambda<\infty$
\begin{equation}\label{eq:U}
u(\lambda):=\frac{\epsilon}{Y_\mp-Y_j}=\min_{\ell(z)=1}\Bigl[\epsilon\vphi_0(z)+\lambda\max\bigl(\epsilon\vphi_1(z),\epsilon\vphi_2(z),\epsilon\chi_1(z),\epsilon\chi_2(z)\bigr)\Bigr],
\end{equation}
with $Y_-$ for the lower and $Y_+$ for the upper side.

For $f_1=f$ let $\cB_m(f)$ be the image of $\cR$ in the plane of the moduli.  By~\eqref{eq:ratio} it consists of the pairs $(\kappa_*,\mu_*)$ for which the two
fractions on the left are $\frac f{1-f}\,\frac{X+3\kappa_2}{X+3\kappa_1}$ and $\frac f{1-f}\,\frac{Y+2\mu_2}{Y+2\mu_1}$ with $(X,Y)\in\cR$.  Their quotient is $c(\kappa_*,\mu_*)=\psi(X,Y)$, and $\frac f{1-f}$ takes all positive values.  So the union of the sets $\cB_m(f)$, $0<f<1$, is the set of the pairs with $\kappa_2<\kappa_*<\kappa_1$ and
\begin{equation}\label{eq:un}
\min_{\cR}\psi\ \le\ c(\kappa_*,\mu_*)\ \le\ \max_{\cR}\psi .
\end{equation}
This argument is the same in two dimensions~\cite{G2D}.

\begin{theorem}\label{th:union}
For well-ordered phases $\min_{\cR}\psi=c_{\min}$ and $\max_{\cR}\psi=c_{\max}$.  So the bound $\cB$ of Theorem~\ref{th:direct} is the union of the sets $\cB_m(f)$, $0<f<1$, and of the two phase points.  If $c_{\max}\ne c_2$, then $\psi=c_{\max}$ at one point of $\cR$ only, the generating point of Proposition~\ref{pr:well}(b).  The same holds for $c_{\min}\ne c_1$ and the point of Proposition~\ref{pr:well}(c).
\end{theorem}
\begin{proof}
Take one of the curves.  Since $\psi$ decreases in $Y$, the maximum of $\epsilon\psi$ over $\cR$ is attained on the side~\eqref{eq:U}.  By continuity~\eqref{eq:U} holds at $\lambda=0$ too, and for $\lambda=\infty$ the side is at the HS point, where $\psi=c_j$.  Let $z$ and $L_0$ be as in Lemma~\ref{lem:pair}.  By~\eqref{eq:key} $u(\lambda)\le\epsilon\vphi_0(z)+\lambda B_0\le L_0(\lambda)\le u_\Gamma(\lambda)$ for $\lambda<\lambda_*$, so $\epsilon\psi\le\epsilon c$ on the side, by Lemma~\ref{lem:level}(b), and $\epsilon\psi<\epsilon c$ for $\lambda\ge\lambda_*$.  If $c=c_j$, this value
is attained at the HS point, a corner of $\cR$.  If $c\ne c_j$, then $L_0<u_\Gamma$ for $\lambda<\lambda_*$, $\lambda\ne\lambda_1$, so $\epsilon\psi<\epsilon c$ there too; and $u_k\le u$ by~\eqref{eq:Uk} and~\eqref{eq:U}, so $L_0(\lambda_1)=u_k(\lambda_1)\le u(\lambda_1)\le L_0(\lambda_1)$, and the point of $C_k$ at $\lambda_1$ lies on the side.
\end{proof}
When $f_1$ runs from $0$ to $1$, a point $(X,Y)\in\cR$ with $\psi(X,Y)=c_{\max}$ (or $c_{\min}$) draws the whole lower (or upper) curve.  If $c_{\max}\ne c_2$ (or $c_{\min}\ne c_1$), the generating point is the only such point, and
a point of the curve, other than the phase points, is attained if and only if the generating point is attained for the corresponding volume fraction.

For badly ordered phases the union of the sets $\cB_m(f)$ is $G$ without the phase points.  Indeed, the translations of Section~\ref{sec:badly} do not change under joint
rotations of the space and of the five shear fields, so they are among the translations from which $\cR$ is obtained in~\cite{Gm3D}, and the bound that a translation gives for fixed volume fractions implies~\eqref{eq:comp}.  Hence $c_1\le\psi\le c_2$ on $\cR$.  The generating points are $\HS_1$, where $\psi=c_1$ (lower curve), and $\HS_2$, where $\psi=c_2$ (upper curve).

\paragraph{The bounds of Berryman and Milton.}  In the $Y$-plane the bounds~\cite{BM88} do not depend on the volume fractions either.  They depend on a parameter $\vartheta\in[0,1]$ of the microstructure: with $\langle x\rangle=\vartheta x_1+(1-\vartheta)x_2$,
the point $(X,Y)$ lies in the union over $\vartheta$ of the boxes~\cite{Gm3D}
\begin{equation}\label{eq:BM}
4\,\langle1/\mu\rangle^{-1}\le X\le4\,\langle\mu\rangle,\qquad
\Psi\bigl(\mu_{\min},\langle1/\kappa\rangle^{-1},\langle1/\mu\rangle^{-1}\bigr)\le Y\le\Psi\bigl(\mu_{\max},\langle\kappa\rangle,\langle\mu\rangle\bigr).
\end{equation}
So~\eqref{eq:un} holds for this region as well.  As $\psi$ is monotone in $X$ and in $Y$, its extrema over a box are at two corners, and only $\vartheta$ remains.  The box is the segment from $\HS_2$ to $\BM_2$ for $\vartheta=0$, and the segment from $\HS_1$ to $\BM_1$ for $\vartheta=1$.  Let the phases be badly ordered.  If the maximum of $\psi$ is
attained at $\vartheta=0$ and the minimum at $\vartheta=1$, then the bounds~\eqref{eq:BM} give $G$, without the new translations.  Numerically this is so for many badly ordered pairs, for example for $(\kappa_1,\mu_1)=(1,0.4)$, $(\kappa_2,\mu_2)=(0.5,1)$, but not for all.
For 17289 random badly ordered pairs (Poisson ratios uniform between $0$ and $0.5$, shear moduli log-uniform between $0.01$ and $100$) the bounds~\eqref{eq:BM} gave the lower HS curve always and the upper one in 87 per cent of the pairs.

\section{Examples}\label{sec:examples}
\begin{table}[t]\centering\small
\caption{The bound $\cB$.  For each curve: the generating point, one of the points~\eqref{eq:corners} or the point of $C_2$ (lower curve) or $C_1$ (upper curve) with the given $s_0$, and the constant $c$ of the curve~\eqref{eq:curve}: $c_{\max}$ for the lower and $c_{\min}$ for the upper curve, for the badly ordered pairs G and H the opposite.  HS: the area between the two HS curves divided by the area of $\cB$.
BM: the area of $\cB$ divided by the area of the union of the Berryman--Milton bounds.}\label{tab:ex}
\setlength{\tabcolsep}{4.5pt}
\renewcommand{\arraystretch}{1.3}
\begin{tabular}{lcclrlrcc}
\toprule
  & & & \multicolumn{2}{c}{lower curve} & \multicolumn{2}{c}{upper curve} & & \\
\cmidrule(lr){4-5}\cmidrule(lr){6-7}
 & $(\kappa_1,\mu_1)$ & $(\kappa_2,\mu_2)$ & point & $c$ & point & $c$ & HS & BM\\
\midrule
A & $(1,\,1)$ & $(0.1,\,0.1)$ & $s_0=0.603$ & $1.9820$ & $s_0=0.101$ & $0.7510$ & 0.01 & 0.77\\
B & $(\frac{13}{6},\,1)$ & $(\frac{13}{60},\,0.1)$ & $s_0=0.678$ & $1.3567$ & $s_0=0.107$ & $0.4665$ & 0.04 & 0.79\\
C & $(\frac{13}{6},\,1)$ & $(\frac{13}{12},\,0.5)$ & $\BM_1$ & $0.9494$ & $s_0=0.068$ & $0.8765$ & 0.08 & 0.92\\
D & $(\frac{4}{3},\,1)$ & $(\frac{7}{15},\,0.1)$ & $s_0=0.428$ & $2.3577$ & $s_0=0.192$ & $1.0414$ & 0.63 & 0.84\\
E & $(\frac{14}{3},\,1)$ & $(\frac{2}{15},\,0.1)$ & $s_0=0.790$ & $0.7066$ & $s_0=0.085$ & $0.1835$ & 0.21 & 0.79\\
F & $(1.2,\,2)$ & $(1,\,1)$ & $\HS_2$ & $1.3947$ & $\HS_1$ & $1.2972$ & 1.00 & 1.00\\
G & $(1,\,0.4)$ & $(0.1,\,1)$ & $\HS_1$ & $0.2423$ & $\HS_2$ & $0.3983$ & 1.00 & 1.00\\
H & $(100,\,0.5)$ & $(1,\,1)$ & $\HS_1$ & $0.01181$ & $\HS_2$ & $0.01711$ & 1.00 & 0.90\\
I & $(\frac{13}{4},\,1)$ & $(\frac{13}{12},\,0.5)$ & $\BM_1$ & $0.7215$ & $\BM_2$ & $0.6344$ & 0.28 & 0.95\\
\bottomrule
\end{tabular}
\end{table}
Table~\ref{tab:ex} gives the bound for seven pairs of well-ordered phases (A--F and I) and for two badly ordered pairs (G, H).  For the badly ordered pairs $\cB$ is $G$; the lower curve has $c=c_{\min}=c_1$ and the upper one $c=c_{\max}=c_2$.  The part of $\cB$ between the two HS curves is attained.  In the last column $\cB$ is compared with the union over all volume fractions of the bounds~\eqref{eq:BM} of Berryman and Milton.

In the pairs A--E and I neither curve of $\cB$ is an HS curve.  In pairs B and C both phases have the Poisson ratio $0.3$, and the stiffness ratios are $10$ and $2$.  There the HS curves are close to each other and far
from the boundary of $\cB$, and the region between them is only a small part of $\cB$.  Other composites attain much more (Section~\ref{sec:attain}).  The Poisson ratios of the phases~1 and~2 are $0.2$ and $0.4$ in pair D, and $0.4$ and $0.2$ in pair E.  In pair E the HS curve with matrix~1 lies below the one with matrix~2.  In the pairs A--E and I the area of $\cB$ is smaller than that of the union of the Berryman--Milton bounds by $5$ to $23$ per cent.

In pair F the bulk moduli are close, both conditions~\eqref{eq:HSl} and~\eqref{eq:HSu} hold, and $\cB=G$.  In this pair the bounds
of Berryman and Milton also give $G$.  For the badly ordered phases of pair~G, where the Poisson ratio of phase~2 is $-0.65$, they give the upper HS curve and almost the lower one, with the constant $0.242344$ instead of $0.242347$.  In pair H, where phase~1 is nearly incompressible, they give the lower HS curve but not the upper one, and the area of $G$ is 10 per cent smaller than that of their union.

\section{Attainability of the bound for well-ordered phases}\label{sec:attain}
If both conditions of Corollary~\ref{cor:close} hold, the bound is attained.  Otherwise at least one of the two curves is drawn by a generating point that is not an HS point, and we know no
composite that attains such a point.  In this section we study numerically how closely composites approach the two curves, as was done in two dimensions in~\cite{G2D}.  The
main example is pair B of Table~\ref{tab:ex},
\[
(\kappa_1,\mu_1)=\bigl(\tfrac{13}6,\,1\bigr),\qquad(\kappa_2,\mu_2)=\bigl(\tfrac{13}{60},\,\tfrac1{10}\bigr):
\]
both phases have the Poisson ratio $0.3$, and phase~1 is ten times stiffer.  Pair I, for which other composites are closer to a part of the bound than laminates, is studied in Section~\ref{sec:pairI}, and the pairs A, C, D and E are considered in Section~\ref{sec:others}.

The volume fraction is a free parameter.  For each type of structures we look, at a given $\kappa_*$, for the smallest $\mu_*$ (lower curve) or the largest $\mu_*$ (upper curve).  The distance in $\mu_*$, at the same
$\kappa_*$, between the boundary curve and a structure is called the \emph{gap} of this structure.  The results are numerical: they show which part of $\cB$ is attained, but they do not show that the rest is not.

\subsection{Laminates}\label{sec:lam}
A laminate is described by a binary tree.  The leaves are the two phases; every internal vertex laminates its two children in given proportions with a given normal.  The result is an anisotropic ``crystal'' with the elasticity
tensor $\mathcal C$.  We make it isotropic in two steps.

\emph{The rotation steps.}  $\mathcal C$ is laminated with a rotated copy of itself; the rotation, the normal and the proportions are free.  The result is treated in the same way, and this is done up to three times.  These steps replace the mirror step used in two dimensions~\cite{G2D}.

\emph{The polycrystal step.}  From the crystal $\mathcal C$ obtained in this way we make a polycrystal by the self-consistent scheme with spherical grains: the isotropic tensor $\mathcal C_*$ with the moduli $(\kappa_*,\mu_*)$ is the solution of
\begin{equation}\label{eq:sc}
\Bigl\langle(\mathcal C-\mathcal C_*)\bigl[\mathcal I+P_*(\mathcal C-\mathcal C_*)\bigr]^{-1}\Bigr\rangle=0,\qquad
P_*=\frac1{3\kappa_*+4\mu_*}\,\Lambda_h+\frac{3(\kappa_*+2\mu_*)}{5\mu_*(3\kappa_*+4\mu_*)}\,\Lambda_s,
\end{equation}
where the average is over all orientations of the crystal, $\mathcal I$ is the identity on the symmetric tensors, $\Lambda_h$ and $\Lambda_s$ are the projectors onto the spherical and the deviatoric tensors, and $\mathcal C_*=3\kappa_*\Lambda_h+2\mu_*\Lambda_s$.  The scheme is realisable: its solution is approached by the effective tensors of hierarchical arrangements of
grains of widely different sizes.  This was proved by Milton~\cite{Milton85} for the conductivity of aggregates of spheres of two phases and extended by Avellaneda~\cite{Avellaneda87} to the elastic moduli of aggregates of anisotropic grains; see \cite[Sect.~10.5]{MiltonBook}.  So $\mathcal C_*$ is a limit of effective tensors of composites made of the crystal, and $(\kappa_*,\mu_*)\in G$.

\emph{The search.}  For a tree and a given $t_\kappa$ we maximise $\pm\ln c(\kappa_*,\mu_*)$, with the plus sign for the lower and the minus sign for the upper curve.  The variables are the proportions and the normals of all internal vertices and the parameters of the rotation steps; the volume fraction is free.  The trees have up to $40$ leaves.  The details of the search and an independent check of its results are given in Appendix~\ref{sec:num}.

\subsection{Composites with the bulk modulus of the HS composites}\label{sec:khs}
We describe a class of composites whose bulk modulus is equal to that of the HS composites.  Let $i$ and $j$ be the two phases, let $\omega\ne0$ be a number, and let the numbers $\eta$ and $\xi$ be given by
\begin{equation}\label{eq:theta}
(3\kappa_i+4\mu_j)\,\omega =\bigl(\kappa_j+\tfrac43\mu_j\bigr)\,\eta,\qquad\xi=\tfrac13\eta-\omega .
\end{equation}
Here $\xi\ne0$, since $\kappa_i\ne\kappa_j$.
For a symmetric tensor $N$ we say that a composite is \emph{of the class} $H_j(N)$ if under the mean strain $\omega I+\xi N$ its strain is equal to $\omega I$ in phase $i$ and has the trace $\eta$ in phase $j$.  By linearity this property does not depend on $\omega$.  For example, phase $i$ is of the class $H_j(0)$, and
phase $j$ is of the class $H_j(N)$ for every $N$ with $\tr N=3$.  As usual, in a composite with several scales the fields are taken in the limit of separated scales.

\begin{lemma}\label{lem:khs}
(a) If a composite with the volume fractions $f_i$, $f_j$ is of the class $H_j(N)$, then $\tr N=3f_j$, and its mean stress is $(3\kappa_i\omega -2\mu_j\xi\tr N)I+2\mu_j\xi N$.

(b) An isotropic composite of the class $H_j(f_jI)$ has the bulk modulus~\eqref{eq:HS} of the HS composite with matrix $j$, that is, $X=4\mu_j$.

(c) Let the space be divided periodically into layers, prisms or polyhedra, and let the region $r$ be filled with a composite of the class $H_j(N_r)$.  If $N_r-N_s=\alpha_{rs}\,n\otimes n$ with a number $\alpha_{rs}$ for all regions $r$, $s$ with a common face, where $n$ is the normal of
this face, then the whole composite is of the class $H_j(\langle N\rangle)$, where $\langle N\rangle$ is the volume average of $N_r$.
\end{lemma}
\begin{proof}
(a) The mean strain has the trace $3f_i\omega +f_j\eta=3\omega +3f_j\xi$, so $\tr N=3f_j$.  The stress is $3\kappa_i\omega I$ in phase $i$ and $(\kappa_j-\frac23\mu_j)\eta I+2\mu_j\varepsilon$ in phase $j$, where $\varepsilon$ is the strain.  The integral of
$\varepsilon$ over phase $j$ is $\omega I+\xi N-f_i\omega I=f_j\omega I+\xi N$.  By~\eqref{eq:theta} $\kappa_j\eta=3\kappa_i\omega -4\mu_j\xi$, and the mean stress takes the form given.

(b) For $N=f_jI$ the mean strain is $(\omega +f_j\xi)I$ and the mean stress is $(3\kappa_i\omega -4f_j\mu_j\xi)I$.  Their ratio is $3\kappa_*$, which with~\eqref{eq:theta} gives~\eqref{eq:HS}.

(c) Consider the piecewise constant strain $\omega I+\xi N_r$ and the mean stresses of part (a).  On a common boundary the displacement gradient $\omega I+\xi N_r$ jumps by $\xi\alpha_{rs}\,n\otimes n$, so there is a continuous displacement with this gradient.  The traction jumps by
$-2\mu_j\xi\alpha_{rs}n+2\mu_j\xi\alpha_{rs}n=0$.  So these are the strain and the stress on the scale of the regions, and inside the regions they are resolved by the fields of the class $H_j(N_r)$.
\end{proof}

By part (b) the composites of this section have $X=4\mu_j$ for all volume fractions.  In the bounds~\eqref{eq:BM} this is possible only for $\vartheta=0$ if $j=2$, and only for $\vartheta=1$ if $j=1$.  So in the $Y$-plane these composites lie on the segment between $\HS_j$ and $\BM_j$.  For $j=2$ they satisfy $c(\kappa_*,\mu_*)\ge\psi(\BM_2)$, and for $j=1$ they
satisfy $c(\kappa_*,\mu_*)\le\psi(\BM_1)$.  So for $j=2$ they can reach the upper curve only if its generating point is $\BM_2$, and for $j=1$ the lower curve only if its generating point is $\BM_1$.  The other curve they can reach only at the HS point.

\paragraph{Simple laminates.}  Let layers of the phases $i$ and $j$ with the normal $m$ alternate.  Take $N=0$ in phase $i$ and $N=3\,m\otimes m$ in phase~$j$.  By Lemma~\ref{lem:khs}(c) the laminate is of the class
$H_j(3f_j\,m\otimes m)$.

\paragraph{Structures of Sigmund.}  Sigmund~\cite{Sigmund00} found periodic structures whose bulk modulus equals the Hashin--Shtrikman bound; see also~\cite{GS00}.  In the plane they consist of polygons of the two phases connected by laminates.  He also showed that there are related structures in three dimensions; see \cite[Sect.~23.9]{MiltonBook}.
Here we generalise his ideas: we construct such a structure for every tiling of the space by the Voronoi cells of a periodic set of points, and prove that it has this bulk modulus.  We call all of them structures of Sigmund.

\begin{figure}[t]\centering
\includegraphics[width=0.95\textwidth,trim=0 12 0 0,clip]{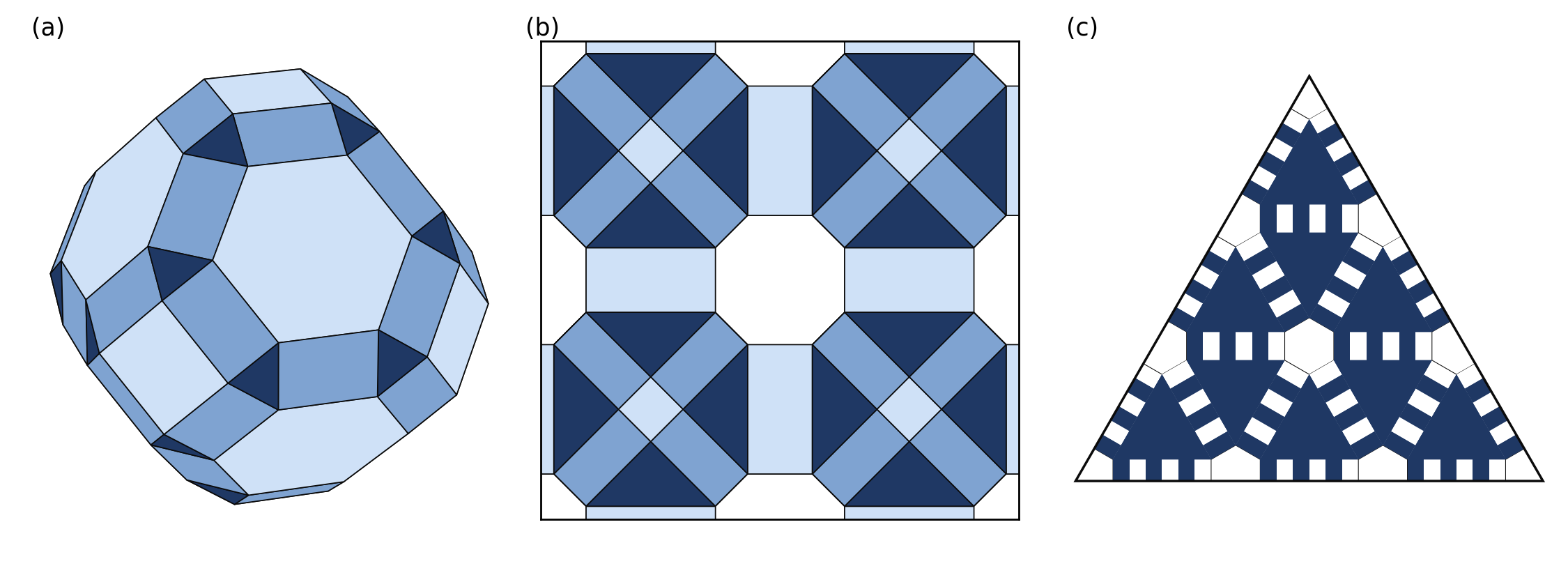}
\caption{The structure for the tiling by Kelvin cells (truncated octahedra): cores (white), walls (light blue), rods (blue) and nodes (dark blue).  (a) A core together with the walls, rods and nodes that touch it, $x=1/5$; the core is inside.  (b) Section by a plane through the centre of a core, $x=1/2$.  (c) Cross-section of a
rod, drawn schematically: phase~$i$ is white and phase~$j$ dark.  In the structure the layers are much finer than the cells of the cross-section, and these are much finer than the rod.}\label{fig:kelvin}
\end{figure}

\emph{Geometry.}  Let $p$ be the point to which a cell belongs, and let $0<x<1$.  Move every cell, without changing its size and orientation, so that $p$ goes to $p/(1-x)$ (Fig.~\ref{fig:kelvin}).  The cells are the \emph{cores}, of phase~$i$.  The segment between the points of two neighbouring Voronoi cells is orthogonal to their common face, and the points of all cells with a common edge lie in a plane orthogonal to this edge.  So two cells with a common face are now separated by a right prism over
this face, a \emph{wall}, and the cells with a common edge by a right prism along this edge, a \emph{rod}.  If three cells meet at the edge, the cross-section of the rod is a triangle.  The cells with a common vertex are separated by a polyhedron, a \emph{node}, of phase~$j$.
The cores, walls, rods and nodes occupy the fractions $(1-x)^3$, $3x(1-x)^2$, $3x^2(1-x)$ and $x^3$ of the space.

\emph{Walls and rods.}  A wall is a simple laminate with the fraction $2/3$ of phase $i$, with the layers parallel to the face.  A rod is constant along its axis, and its cross-section is a planar honeycomb structure of Sigmund with the fraction $f'=1/3$ of phase $i$ (Fig.~\ref{fig:kelvin}c): regular hexagons of phase $i$, moved apart; between
neighbouring hexagons simple laminates of the phases in equal proportions, with the layers parallel to the sides of the hexagons; and triangles of phase $j$ at the vertices.  A rod can also be a laminate of rank~2 with the same fraction of phase~$i$: a simple laminate with the fraction $2/3$ of phase $i$ and a normal $m_1$ orthogonal to the axis is laminated in equal proportions with phase~$j$, with the normal $m_2$ orthogonal to the axis and to $m_1$.  In both cases the volume fraction of phase $j$ in the whole structure is $x$.

\emph{The bulk modulus.}  First consider a honeycomb structure with the axis $l$ and any fraction $f'$ of phase~$i$.  Take $N=0$ in the hexagons, $N=\frac32\,m\otimes m$ in the laminates with the normal $m$, and $N=\frac32(I-l\otimes l)$ in the triangles.  The conditions of Lemma~\ref{lem:khs}(c) hold, and by the
hexagonal symmetry the average is a multiple of $I-l\otimes l$.  So the honeycomb structure is of the class $H_j(\frac32(1-f')(I-l\otimes l))$, and a rod is of the class $H_j(I-l\otimes l)$.  So is the rod of rank~2: its inner laminate is of the class $H_j(m_1\otimes m_1)$, and with $N=m_1\otimes m_1+2\,m_2\otimes m_2$ in the layers of phase~$j$ the average is $m_1\otimes m_1+m_2\otimes m_2=I-l\otimes l$.  The cores are of the class $H_j(0)$, a wall with the normal $m$ is of the class $H_j(m\otimes m)$, and the nodes are of the class $H_j(I)$.
Between a core and a wall, a wall and a rod, a rod and a node the tensors $N$ differ by $n\otimes n$, where $n$ is the normal of the common boundary.  So there is a continuous displacement with the gradient $N$.  It is constant in every core, and across a wall it changes by the thickness of the wall times $m$.  This is the difference of the shifts of the two cores.  So in the core with the new centre $p/(1-x)$ we can take the displacement equal to the shift
$p/(1-x)-p=x\,p/(1-x)$, that is, to $x$ times the new centre.  Hence $\langle N\rangle=xI$, and for every tiling the structure is of the class $H_j(xI)$.  Under a mean strain proportional to $I$ its mean stress is proportional to~$I$.  In general the effective tensor is not isotropic.  We make it isotropic by~\eqref{eq:sc}; this does not change the bulk modulus.
So $X=4\mu_j$ for every $x$.

\emph{The shear modulus} is computed numerically.  The walls and the rods are replaced by homogeneous materials with the effective tensors of the laminate and of the honeycomb cross-section, and the cell problem is solved by finite elements (Appendix~\ref{sec:num}).

\begin{figure}[t]\centering
\includegraphics[width=0.72\textwidth,trim=0 14 0 0,clip]{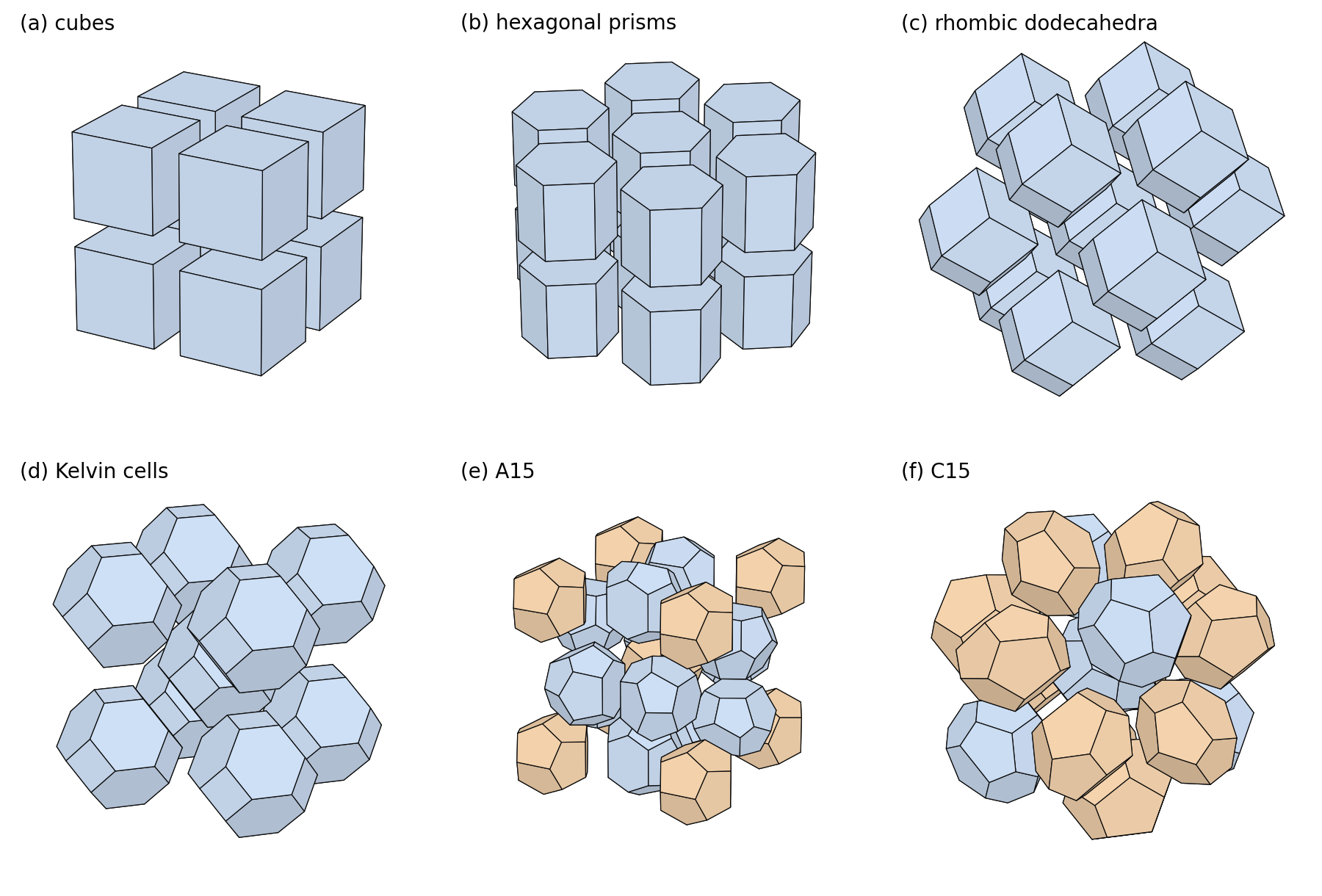}
\caption{The six tilings of Table~\ref{tab:tilings}, with the cells moved apart, $x=1/4$.  In A15 and C15 the cells with $12$ faces are orange, and the cells with $14$ (A15) or $16$ faces (C15) are blue.}\label{fig:tilings}
\end{figure}

\emph{The tilings.}  Fig.~\ref{fig:tilings} shows the six tilings that we compare: cubes, hexagonal prisms, rhombic dodecahedra, Kelvin cells, and the Voronoi cells of the atoms in the crystal structures A15 and C15.  In A15 the cells have $12$ and $14$ faces, and in the cubic
Laves phase C15 they have $12$ and $16$ faces.

\paragraph{Differential laminates.}  In these laminates thin layers are added one after another to a growing matrix, with all orientations of the layers.  Start from phase $j$ and add thin layers with normals $n$ distributed uniformly over all directions.  If the fraction of phase~$i$ in the composite built so far is
$f$, the added layer has the fraction $f'=(1+2f)/3$ of phase~$i$.  The layer is itself a differential laminate in the plane orthogonal to $n$, a planar differential laminate.  The layers added to it have the normals $m$ orthogonal to $n$; each of them is a simple laminate of the two phases with the normal $n\times m$ and the fraction $(1+\varphi)/2$ of phase~$i$, where $\varphi$ is the fraction of phase~$i$ in the planar composite built so far.

The composite is of the class $H_j((1-f)I)$ and the layer of the class $H_j((1-f)(I-n\otimes n))$, so Lemma~\ref{lem:khs}(c) applies to every added layer, in the limit of infinitely thin layers.  The composite is isotropic, and $\mu_*$ is found from an ordinary differential
equation.

\begin{table}[t]\centering\small
\caption{Pair B: gaps, in units of $10^{-3}$, of composites with the volume fractions $f_1=f_2=1/2$ and the bulk modulus of the HS composites with matrix~2 (upper curve, $\kappa_*=0.474$) and matrix~1 (lower curve, $\kappa_*=0.815$).  The smallest gaps are in bold.  Last line: the distance of the curve~\eqref{eq:curve} with
$c=\psi(\BM_2)$ or $c=\psi(\BM_1)$; no composite with these volume fractions and this bulk modulus can have a smaller gap.}\label{tab:tilings}
\begin{tabular}{lcrr}
\toprule
composite & faces of the cells & upper curve & lower curve\\
\midrule
structure of Sigmund, cubes & 6 & $59.3$ & $73.1$\\
structure of Sigmund, hexagonal prisms & 8 & $56.3$ & $68.7$\\
structure of Sigmund, rhombic dodecahedra & 12 & $54.1$ & $65.1$\\
structure of Sigmund, Kelvin cells & 14 & $52.2$ & $63.9$\\
structure of Sigmund, A15 & 12, 14 & $51.9$ & $63.5$\\
structure of Sigmund, C15 & 12, 16 & $\mathbf{51.8}$ & $63.3$\\
\midrule
differential laminate &  & $54.6$ & $\mathbf{63.0}$\\
\midrule
HS composite &  & $78.2$ & $105.8$\\
limit: point $\BM_2$ or $\BM_1$ &  & $47.8$ & $30.2$\\
\bottomrule
\end{tabular}
\end{table}

\paragraph{Which of them has the best shear modulus?}  Table~\ref{tab:tilings} compares the composites of this section at the volume fraction $1/2$.  The HS composites have the largest gaps.  Among the tilings C15 is the best one at both curves.  A15 and the Kelvin cells follow closely: their gaps are larger by less than $1$ per cent.  The gaps for the cubes are larger by about $15$ per cent
at both curves.  At $x=1/8$ and $x=7/8$ the order of C15, A15 and the Kelvin cells is the same.  The differential laminate is nearly as good: its gap is about $5.5$ per cent larger than that of C15 at the upper curve and slightly smaller at the lower one.  At the upper curve the best gap is only $8$ per cent larger than
the limit in the last line of the table; at the lower curve it is $2.1$ times the limit.  In the next sections we use the structures of Sigmund with C15 cells.

\subsection{Optimised cells}\label{sec:cells}
\emph{The design space.}  For the lower curve we take the structure of Sigmund with Kelvin cells, with cores of phase~2 and nodes of phase~1, divide its period into tetrahedra, and allow every tetrahedron to hold a laminate of its own: phase~2 is laminated with phase~1, the result again with phase~1, and then with phase~2, with
free proportions and normals.  The structure itself, with rods made of rank-2 laminates, is a point of this design space.  For the upper curve the phases are interchanged.  We maximise the same function as for the laminates, and the volume fraction is free.  Every optimised design was solved again on finer finite-element meshes, and the value on the finest mesh is reported (Appendix~\ref{sec:num}).  For pair~B the errors of the discretisation make the reported gaps slightly too large at the lower curve and too small at the upper curve.
So the gaps at the upper curve are shown in Fig.~\ref{fig:attain}, but not in Table~\ref{tab:attain}.

\subsection{Results for pair B}\label{sec:results}
\begin{table}[t]\centering\small
\caption{Pair B: the bound on $\mu_*$ and the gaps, in units of $10^{-3}$, of the best laminate trees, the structures of Sigmund with C15 cells (nodes of phase~2 for the upper curve, of phase~1 for the lower) and, at the lower curve, the
optimised cells, whose gaps are interpolated in $\kappa_*$ between the computed cells.  The smallest gap at each curve is in bold.}\label{tab:attain}
\begin{tabular}{r|rrr|rrrr}
\toprule
 & \multicolumn{3}{c|}{upper curve} & \multicolumn{4}{c}{lower curve}\\
$\kappa_*$ & bound & trees & C15 & bound & trees & C15 & cells\\
\midrule
$0.4117$ & $0.2731$ & $\mathbf{16.9}$ & $42.4$ & $0.1681$ & $\mathbf{10.3}$ & $25.6$ & $12.3$\\
$0.6067$ & $0.4140$ & $\mathbf{12.1}$ & $66.5$ & $0.2400$ & $\mathbf{11.2}$ & $45.9$ & $17.0$\\
$0.8017$ & $0.5309$ & $\mathbf{9.6}$ & $78.5$ & $0.3160$ & $\mathbf{10.3}$ & $62.3$ & $19.6$\\
$0.9967$ & $0.6295$ & $\mathbf{7.8}$ & $82.0$ & $0.3965$ & $\mathbf{9.2}$ & $73.7$ & $22.7$\\
$1.1917$ & $0.7137$ & $\mathbf{6.9}$ & $79.4$ & $0.4819$ & $\mathbf{8.2}$ & $79.4$ & $24.2$\\
$1.3867$ & $0.7865$ & $\mathbf{6.4}$ & $72.0$ & $0.5726$ & $\mathbf{7.2}$ & $78.8$ & $23.5$\\
$1.5817$ & $0.8500$ & $\mathbf{5.7}$ & $60.6$ & $0.6691$ & $\mathbf{6.1}$ & $71.2$ & $20.5$\\
$1.7767$ & $0.9060$ & $\mathbf{4.5}$ & $45.3$ & $0.7721$ & $\mathbf{4.7}$ & $56.0$ & $13.8$\\
$1.9717$ & $0.9556$ & $\mathbf{2.5}$ & $25.6$ & $0.8821$ & $\mathbf{2.7}$ & $32.6$ & $6.1$\\
\bottomrule
\end{tabular}
\end{table}

\begin{figure}[t]\centering
\includegraphics[width=0.85\textwidth,trim=0 10 0 0,clip]{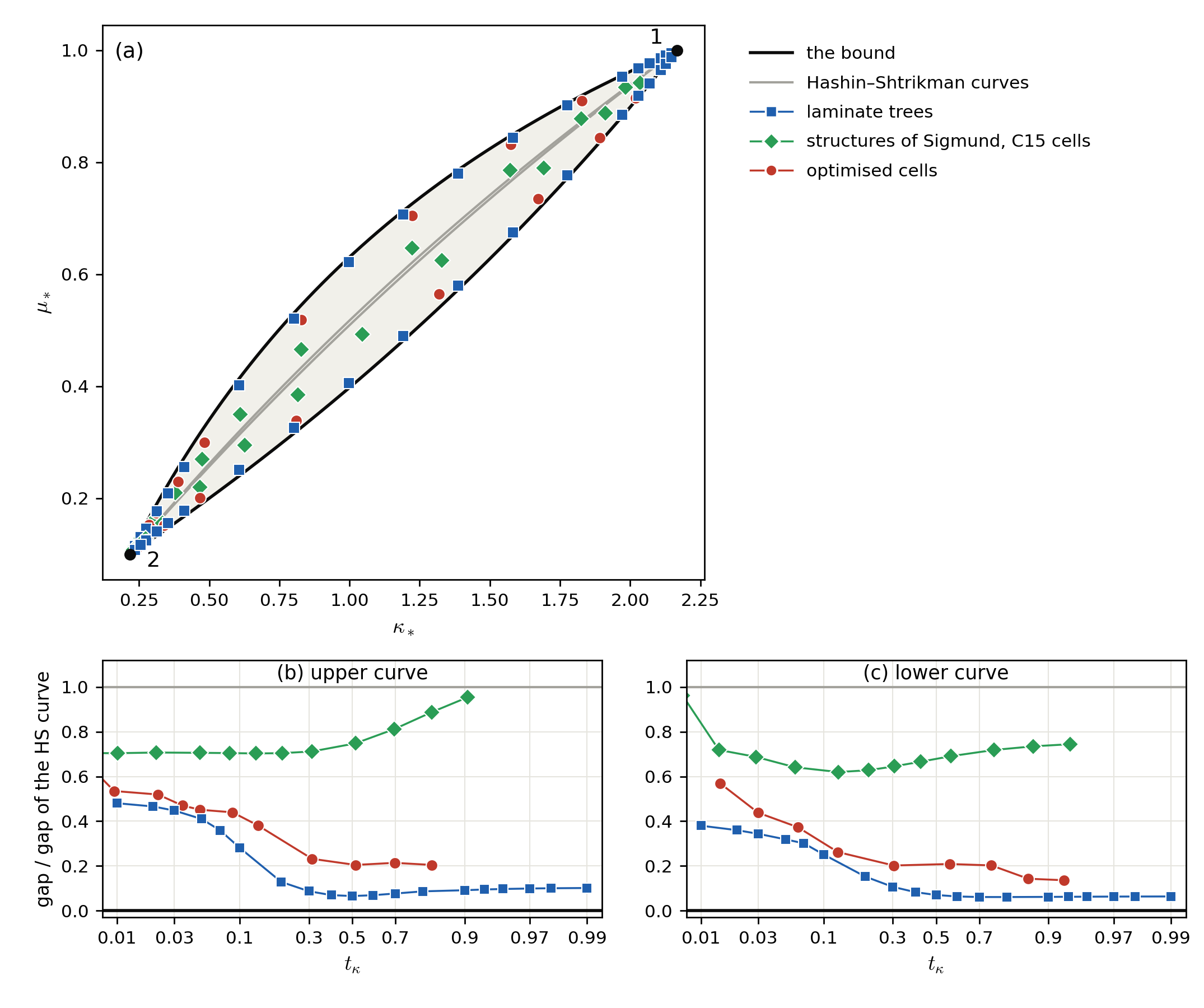}
\caption{Pair B, all volume fractions.  (a) The bound, the HS curves (the two almost coincide) and the structures.  (b), (c) The gaps at the upper and at the lower curve, divided by the distance of the nearer HS curve from the bound at the same $\kappa_*$, so that the bound is at $0$ and the HS curve at $1$.  The horizontal axis is $t_\kappa$, on the scale of $\ln[t_\kappa/(1-t_\kappa)]$, which shows the parts near the two phases.}\label{fig:attain}
\end{figure}

Table~\ref{tab:attain} gives the bound and the gaps at nine values of $\kappa_*$, and Fig.~\ref{fig:attain} shows them over the whole interval.

\emph{Lower curve.}  The laminate trees are the closest structures at all nine values of $\kappa_*$.  Their largest gap is $1.1\cdot10^{-2}$, at $\kappa_*=0.61$, and the gap decreases towards the phases.  In the middle of the interval, at $\kappa_*=1.19$, the bound is $\mu_*\ge0.4819$ and
the best tree has $\mu_*=0.4900$, with $f_1=0.75$.  The optimised cells are the second closest.  At the nine values of $\kappa_*$ their gaps are $1.2$ to $3.4$ times those of the trees; they are $19$ to $48$ per cent of the gaps of the structures of Sigmund.  The gaps of the structures of Sigmund are $26$ to $38$ per cent smaller than the distance of the nearer HS curve from the bound.  These structures have $X=4\mu_1=4$, while the generating point of the lower curve is the interior point of $C_2$ with $s_0=0.678$ and $X=2.84$.  By Section~\ref{sec:khs} no composite with this bulk modulus can come closer to the lower curve than the
curve~\eqref{eq:curve} with $c=\psi(\BM_1)$, whose distance from the bound is up to $0.039$.

\emph{Upper curve.}  Here too the laminate trees are the closest at all nine values.  Their largest gap is $1.7\cdot10^{-2}$, at $\kappa_*=0.41$.  At $\kappa_*=1.19$ the bound is $\mu_*\le0.7137$, and the best tree has $\mu_*=0.7068$, with $f_1=0.84$.  The structures of Sigmund have $X=4\mu_2=0.4$, while the generating point has $X=0.785$.  They cannot come closer than the curve with $c=\psi(\BM_2)$, whose distance from the bound is up to $0.070$, and near the stiff phase they are about as far from the bound as the nearer HS curve.

The optimised cells are again the second closest: their gaps are $1.1$ to $3.1$ times those of the trees at the same $\kappa_*$, although the error of the mesh makes them too small.  The difference is the smallest near the soft phase: at $\kappa_*=0.28$ the gaps are $1.16\cdot10^{-2}$ and $1.08\cdot10^{-2}$, and the first of them still grows when the mesh is refined.

\emph{Near the phases.}  Is there a range of $\kappa_*$ where the structures of Sigmund or the optimised cells are better than the laminates?  We found none: in Fig.~\ref{fig:attain}b,\,c the line of the trees, computed for $0.01\le t_\kappa\le0.99$, is the lowest one everywhere.  Near the stiff phase their gap is $10$ per cent (upper curve) and
$6$ per cent (lower curve) of the distance of the nearer HS curve from the bound.  Near the soft phase, where the volume fraction of the stiff phase is small, the trees and the optimised cells are, in this relative measure, farther from the bound: at $t_\kappa=0.01$ the gaps of the trees are $48$ and $38$ per cent of this distance.

\emph{The attained part of the bound.}  The mixtures of two isotropic composites with the same $\kappa_*$ attain all values of $\mu_*$ between them.  To estimate the attained area we interpolate the gaps of the closest structures linearly in $\kappa_*$, with zero gaps at the phases.
Then about $91$ per cent of the area of $\cB$ is attained; the rest is $4.4$ per cent along the lower and $4.6$ per cent along the upper curve.  The interpolation is not a construction.  If one joins the neighbouring structures by the curves of the HS composites made of them, the attained part is $90$ per cent.  The region between the two HS curves is only $3.5$ per cent of the area.

\subsection{Results for pair I}\label{sec:pairI}
\begin{figure}[t]\centering
\includegraphics[width=0.85\textwidth,trim=0 10 0 0,clip]{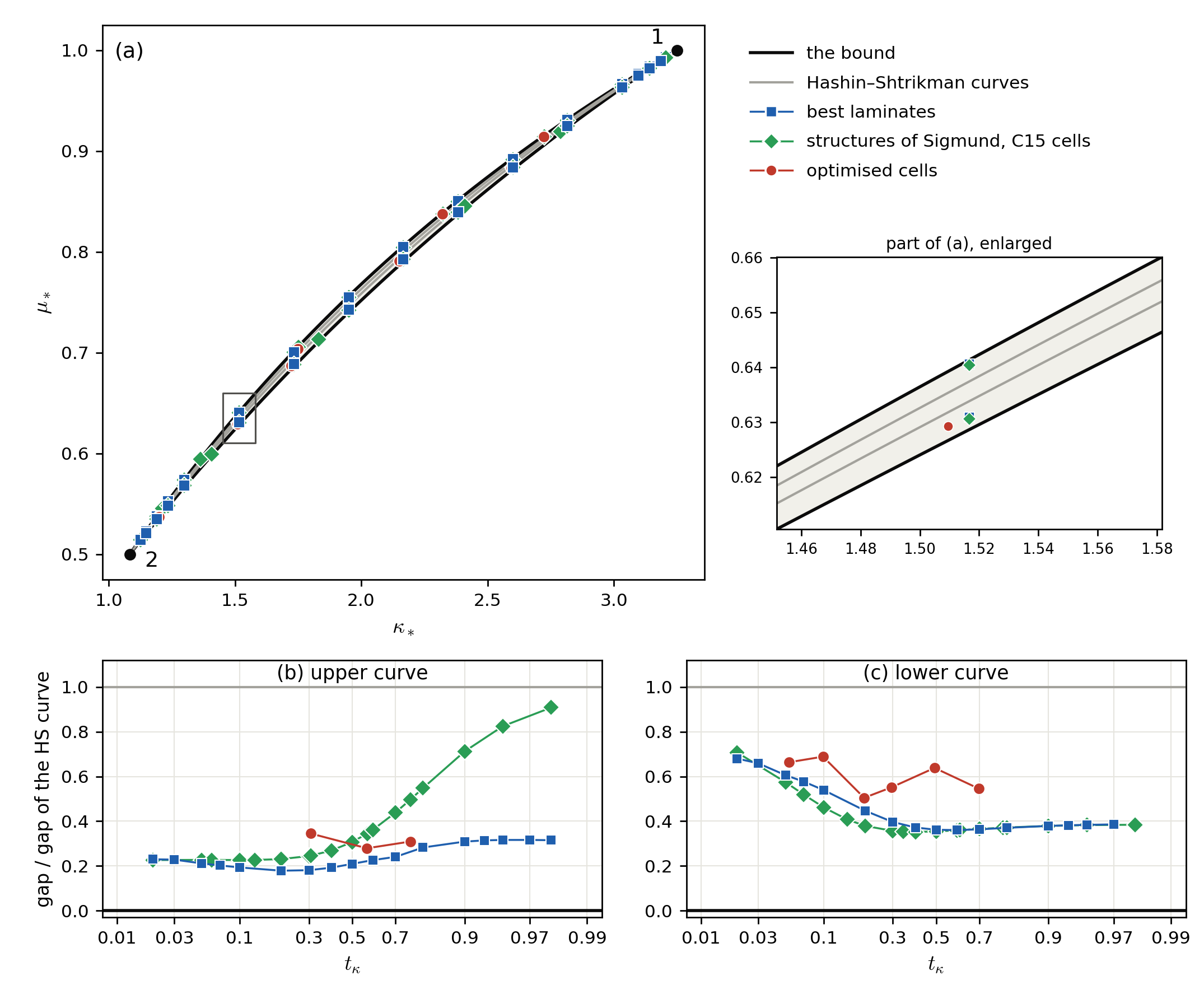}
\caption{Pair I, all volume fractions; the panels are the same as in Fig.~\ref{fig:attain}.  The region is narrow, and a part of (a) is enlarged.  The gaps of the optimised cells are extrapolated to zero mesh size.}\label{fig:pairI}
\end{figure}

In pair B laminates are the closest structures everywhere.  This is not a general rule.  If the generating point is $\BM_1$ or $\BM_2$, the composites with the bulk modulus of the HS composites can come close to the bound.  This is the case when the contrast of the shear moduli is not large and that of the bulk moduli is not much smaller (the orange regions in Fig.~\ref{fig:map}).
Our second example is pair I of Table~\ref{tab:ex},
\[
(\kappa_1,\mu_1)=\bigl(\tfrac{13}4,\,1\bigr),\qquad(\kappa_2,\mu_2)=\bigl(\tfrac{13}{12},\,\tfrac12\bigr):
\]
$\kappa_1/\kappa_2=3$, $\mu_1/\mu_2=2$ and $\nu_2=0.3$.  Here the generating points are $\BM_1$ for the lower and $\BM_2$ for the upper curve.  Table~\ref{tab:pairI} and Fig.~\ref{fig:pairI} show the results in the same way as for pair~B.  Besides the laminate trees we used differential laminates of several types; they are described in Section~\ref{sec:others}.

\begin{table}[t]\centering\small
\caption{Pair I: the bound on $\mu_*$ and the gaps, in units of $10^{-3}$, of the best laminates found and of the structures of Sigmund with C15 cells.  The last two columns for each curve are the same gaps in per cent of the distance of the nearer HS curve from the bound.  The smaller gap is in bold if the two differ by more than $2.5$ per cent.}\label{tab:pairI}
\setlength{\tabcolsep}{4.5pt}
\begin{tabular}{r|rrrrr|rrrrr}
\toprule
 & \multicolumn{5}{c|}{upper curve} & \multicolumn{5}{c}{lower curve}\\
 & & \multicolumn{2}{c}{gap} & \multicolumn{2}{c|}{gap/HS} & & \multicolumn{2}{c}{gap} & \multicolumn{2}{c}{gap/HS}\\
$\kappa_*$ & bound & lam. & C15 & lam. & C15 & bound & lam. & C15 & lam. & C15\\
\midrule
$1.3000$ & $0.5745$ & $\mathbf{0.47}$ & $0.55$ & $19$ & $23$ & $0.5667$ & $1.70$ & $\mathbf{1.45}$ & $54$ & $46$\\
$1.5167$ & $0.6413$ & $\mathbf{0.70}$ & $0.90$ & $18$ & $23$ & $0.6287$ & $2.31$ & $\mathbf{1.96}$ & $45$ & $38$\\
$1.7333$ & $0.7016$ & $\mathbf{0.84}$ & $1.14$ & $18$ & $24$ & $0.6863$ & $2.49$ & $\mathbf{2.24}$ & $40$ & $36$\\
$1.9500$ & $0.7562$ & $\mathbf{0.94}$ & $1.31$ & $19$ & $27$ & $0.7401$ & $2.48$ & $\mathbf{2.35}$ & $37$ & $35$\\
$2.1667$ & $0.8059$ & $\mathbf{0.97}$ & $1.43$ & $21$ & $31$ & $0.7904$ & $2.34$ & $2.29$ & $36$ & $35$\\
$2.3833$ & $0.8514$ & $\mathbf{0.93}$ & $1.48$ & $23$ & $36$ & $0.8376$ & $2.09$ & $2.08$ & $36$ & $36$\\
$2.6000$ & $0.8931$ & $\mathbf{0.80}$ & $1.45$ & $24$ & $44$ & $0.8819$ & $1.73$ & $1.74$ & $36$ & $37$\\
$2.8167$ & $0.9316$ & $\mathbf{0.66}$ & $1.28$ & $28$ & $55$ & $0.9236$ & $1.26$ & $1.26$ & $37$ & $37$\\
$3.0333$ & $0.9671$ & $\mathbf{0.38}$ & $0.87$ & $31$ & $71$ & $0.9629$ & $0.68$ & $0.68$ & $38$ & $38$\\
\bottomrule
\end{tabular}
\end{table}

\emph{Lower curve.}  Near the soft phase the structures of Sigmund, whose rods are planar honeycomb structures (Section~\ref{sec:khs}), are closer to the bound than all laminates found.  For $0.05\le t_\kappa\le0.4$ their gaps are smaller by $5$ to $15$ per cent.  At $t_\kappa=0.02$ laminates are closer, by $4$ per cent, and for $t_\kappa\ge0.5$ the two gaps differ by at most about $2$ per cent.

\emph{Upper curve.}  Here laminates are the closest: at the nine values of $\kappa_*$ the gaps of the structures of Sigmund are $1.2$ to $2.3$ times those of the laminates.  The difference is the largest near the stiff phase.

\emph{Optimised cells.}  We optimised six periodic cells for the lower and three for the upper curve, starting from structures of Sigmund.  Here the errors of the discretisation make most of the gaps too small, at both curves, and they are comparable with the gaps.  So we compare the values extrapolated to zero mesh size (Appendix~\ref{sec:num}).  They are larger than the gaps of the laminates at the same $\kappa_*$, by a factor of $1.1$ to $1.8$ at the lower and $1.2$ to $1.9$ at the upper curve, and at the lower curve also larger than those of the C15 structures.
So these computations gave no better structure.  They do not show that there is none, because the optimiser adapts the design to the mesh.

\begin{table}[t]\centering\small
\caption{Pairs B and I.  $W$: the largest distance in $\mu_*$ between the two curves of $\cB$.  Area, in per cent of the area of $\cB$: the region between the HS curves and the region attained by the structures found.
Gap/$\mu_*$: the largest gap in per cent of the value of $\mu_*$ on the bound, over all $\kappa_*$.  Area and gap/$\mu_*$ are computed for the closest structures joined by the curves of the HS composites made of them.  Gap/$W$: the largest gap of the closest structures at the nine values of $t_\kappa$, in per cent of $W$.
BM point: the largest distance from the bound of the curve with $c=\psi(\BM_2)$ (upper) and $c=\psi(\BM_1)$ (lower), in per cent of $W$; composites with the bulk modulus of the HS composites with matrix~2 or~1, respectively, cannot be closer.}\label{tab:share}
\begin{tabular}{ccrrrrrrrr}
\toprule
 & & \multicolumn{2}{c}{area} & \multicolumn{2}{c}{gap/$\mu_*$} & \multicolumn{2}{c}{gap/$W$} & \multicolumn{2}{c}{BM point}\\
\cmidrule(lr){3-4}\cmidrule(lr){5-6}\cmidrule(lr){7-8}\cmidrule(lr){9-10}
 & $W$ & HS & attained & upper & lower & upper & lower & upper & lower\\
\midrule
B & $0.2346$ & $4$ & $90$ & $7.4$ & $6.5$ & $7.2$ & $4.8$ & $30$ & $17$\\
I & $0.0161$ & $28$ & $78$ & $0.13$ & $0.34$ & $6.0$ & $14.6$ & $0$ & $0$\\
\bottomrule
\end{tabular}
\end{table}

\emph{The two pairs} are compared in Table~\ref{tab:share}.  For pair~B the bound is wide, the structures attain about $90$ per cent of its area, and the gaps are up to $7.4$ per cent of $\mu_*$.  For pair~I the bound is narrow.  The gaps are at most $0.13$ per cent (upper curve) and $0.34$ per cent (lower curve) of $\mu_*$, but as a part of the area more is missing: only about $78$ per cent is attained.  The larger part is missing along the lower curve.  There, near the soft phase, the closest structures are not laminates.

\subsection{Other pairs}\label{sec:others}
\emph{Pairs A, C, D and E.}  We computed the laminate trees and the structures of Sigmund with C15 cells.  In all these pairs the trees are the closest structures, at both curves and at all nine values of $\kappa_*$, as in pair~B.  In the pairs A, B, D and E, where the shear moduli differ by a factor of ten, the attained part of the area is $89$ to $91$ per cent.  The gap is less than $9$ per cent of $\mu_*$; it is largest at small $t_\kappa$, between $0.03$ and $0.25$.

In pair C the stiffness ratio is only $2$, and the bound is narrow, as for pair~I: the distance $W$ is about $1.3$ per cent of $\mu_*$.  The generating point of the lower curve is the point $\BM_1$, and that of the upper curve is close to $\BM_2$.  The structures of Sigmund are not far behind the trees: at the nine values their gap is $1.3$ to $6.1$ times the gap of the trees at the upper curve and only $1.02$ to $1.17$ times at the lower one.  The gaps of the trees are at most $8.4\cdot10^{-4}$ (upper curve) and $1.9\cdot10^{-3}$ (lower
curve), that is, $0.12$ and $0.28$ per cent of $\mu_*$, but the attained part of the area is only about $72$ per cent.

\emph{Pairs J and K.}  To see whether pair~I is an exception, we computed two more pairs with $\mu_1=1$ and $\nu_2=0.3$: pair~J with $\kappa_1/\kappa_2=10$, $\mu_1/\mu_2=2$ and pair~K with $\kappa_1/\kappa_2=10$, $\mu_1/\mu_2=4$, at $t_\kappa=0.1$, $0.3$, $0.5$ and $0.7$.  In pair~J both generating points are the points $\BM_j$, in pair~K only that of the lower curve.  At the lower curve the structures of Sigmund are again closer than all laminates found near the soft phase: at $t_\kappa=0.1$ their gaps are smaller by about $14$, $15$ and $9$ per cent for the pairs I, J and~K.
This does not depend on the extrapolation: on the finest mesh, where the computed $\mu_*$ is too large, the gaps are still smaller by $9$, $11$ and $7$ per cent.  At the other three values the two gaps for pair~J differ by at most about $1$ per cent, and for pair~K laminates are the closest.  At the upper curve laminates are the closest for both pairs.

For the pairs I and~J we optimised more periodic cells at the upper curve, starting from the structures of Sigmund with $x$ between $1/16$ and $3/4$, on several meshes with up to $5.8\cdot10^5$ elements.  On these meshes some of the gaps are up to two times smaller than those of the laminates.  But they grow when the mesh is refined, and their errors are proportional to the mesh size.
The gaps extrapolated to zero mesh size from the solutions with up to $1.0\cdot10^6$ elements are larger than those of the laminates at the same $\kappa_*$, with one exception: for pair~J at $t_\kappa=0.31$ the gap of the cell is $3$ per cent smaller, which is within the accuracy of the comparison.  At the lower curve we optimised one cell near $t_\kappa=0.1$ for each of the pairs J and~K.  Its extrapolated gap is larger than those of the laminates and of the C15 structures.

\emph{The laminates of the pairs I, J and K.}  Besides the laminate trees and the differential laminates we used trees that have differential laminates among their leaves, and differential laminates with optimised layers.  In the latter the layer added at every step is the laminate that moves the point $(\kappa_*,\mu_*)$ in the best direction; it is found among the trees with up to $20$ leaves, which are the phases or planar differential laminates.
At the upper curve this search made laminates the closest composites, but not at the lower one.  For pair~I the search at the lower curve was repeated with twice the number of steps, and for $t_\kappa\ge0.1$ the gaps changed by less than $0.2$ per cent.

\emph{How far are the structures of Sigmund from the bound?}  These structures have $X=4\mu_j$ exactly.  So their distance from a boundary curve depends mainly on the distance between its generating point and the point $\BM_j$.

For the pairs I and~J the generating points are the points $\BM_j$, and the structures with C15 cells come close to both curves.  At $t_\kappa=0.1$, $0.3$, $0.5$ and $0.7$ their gap is only $0.1$ to $0.4$ per cent of $\mu_*$, or $23$ to $66$ per cent of the distance of the nearer HS curve from the bound.  The gap itself is smaller at the upper curve than at the lower one.  For pair~K it is $1.0$ to $2.6$ per cent of $\mu_*$, or $39$ to $68$ per cent of this distance, and in pair C, at the same values of $t_\kappa$, $0.1$ to $0.3$ per cent of $\mu_*$, or $28$ to $56$ per cent of this distance.

In pair B both generating points are interior points far from $\BM_1$ and $\BM_2$, and the structures of Sigmund stay far from the bound: at these four values of $t_\kappa$ their gap is $62$ to $71$ per cent of the distance of the HS curve at the lower curve and $70$ to $81$ per cent at the upper one.  A part of this gap cannot be removed by any composite with the same bulk modulus:
the curves through $\BM_1$ and $\BM_2$ lie at $29$ to $35$ and at $58$ to $66$ per cent of this distance.  So at the upper curve most of the gap is due to the bulk modulus and not to the geometry of the cells.

No structure of Sigmund that we computed reaches the bound, even when the generating point is $\BM_j$.

\section{Summary}\label{sec:discussion}
In this work we found coupled bounds for the bulk and shear moduli of three-dimensional isotropic elastic composites of two isotropic phases taken in any proportion. 
For badly ordered phases, and for well-ordered phases with close bulk moduli, the bounds are exact.  The two curves are attained by rank-6 laminates with a core of one phase and layers of the other phase, and all points between the curves are attained by laminates too.  For the other well-ordered phases one or both curves do not correspond to the Hashin--Shtrikman points, and no composites that attain them are known.

We studied several of these cases numerically.  Although the bounds may not be exact, they and the best structures found are close to each other.  At the upper curve we found no composite that is clearly closer to the bound than laminates, for any pair considered.  At the lower curve, laminates are the closest for some pairs of phases, but we found other pairs for which the structures of Sigmund are closer to the bound, at least in some interval of $\kappa_*$ near the soft phase, than all laminates that we were able to find.  So laminates may not be enough to describe the whole set.  This is numerical evidence and not a proof.

Following the ideas of Sigmund, we also found several new three-dimensional composites with the extreme bulk modulus, one for every tiling of the space by Voronoi cells.  They consist of polyhedral cores of one phase, flat walls made of laminates, rods, which can be made of extruded planar structures of Sigmund, and nodes of the other phase.  Their bulk modulus equals the Hashin--Shtrikman bound for all volume fractions.

\paragraph{Use of AI.}  The numerical analyses and analytical calculations, the computer code that produced the figures,
and the draft of the text were done with the large language models Claude Opus~5.6 and Claude Fable~5.2 (Anthropic) in December 2026, under
the close supervision of the author.  The author posed the problems, chose the approach and interpreted the
results.

Special attention was paid to the verification, which was done in several independent ways.
\begin{itemize}
\setlength{\itemsep}{0pt}
\item \emph{Analytically.}  In successive versions of the paper the proofs were re-derived step by step many times, by both models.  Some of these checks were made in separate sessions that were given only the text of the paper and the task to find errors in it, and that wrote their own code.
\item \emph{By exact computer algebra.}  The long algebraic identities, on which the computer-assisted steps of the proofs rest, were proved in exact arithmetic, without rounding.  Each of these steps is reduced to a finite list of identities between polynomials (Appendix~\ref{sec:algebra}), which the reader can check with any computer algebra system.
\item \emph{Numerically.}  The bounds and the conditions of the proofs were tested for thousands of random pairs of phases, by programs written independently of each other from the printed formulas.  They agree to rounding errors.  As a control, a bound made slightly stronger than the true one was tested too, and it violates the conditions, as it should.
\item \emph{Against known results.}  The bounds agree with those of Berryman and Milton~\cite{BM88} in the cases in which the latter are sufficient, and with the union of the bounds for prescribed volume fractions~\cite{Gm3D}.  All composites that we computed, about $900$ laminates and periodic structures, satisfy the bounds.
\end{itemize}
The author verified the results, checked the references and edited the text, and takes full
responsibility for the content of this paper.

\appendix
\section{Proof of the facts (A1)--(A3)}\label{sec:algebra}
The facts (A1) and (A2) are used in the proof of Lemma~\ref{lem:pair}.  The pair $z$ is found there from the forms $\vphi_0$ and $\vphi_k$ only, and these two facts show that the remaining form $\vphi_{k'}$ satisfies its condition too.  So the bound of Theorem~\ref{th:direct} depends on them.  The fact (A3) is used only in the proof of parts~(b) and~(c) of Proposition~\ref{pr:well}: it shows which point of the curve $C_2$ or $C_1$ gives the bound.

The three statements are homogeneous in the moduli.  We put $\mu_2=1$, for both curves, and use the three positive variables $\kappa_1-\kappa_2$, $\kappa_2$ and $\mu_1-\mu_2$.  All polynomials below are polynomials in these variables.

\emph{(A1)}  The matrix of the form $\frac14\vphi_2+\frac34\chi_2-\vphi_1$ has positive diagonal entries and a positive determinant: after cancellation, the numerators and the denominators are polynomials with positive coefficients (8, 8 and 30 terms in the numerators).  So this form is positive definite.

\emph{The method for (A2) and (A3).}  These facts are reduced to twelve implications of the form ``$p\ge0$ implies $q>0$'' for two polynomials $p,q$.  (They have between $16$ and $146$ terms; factors whose coefficients all have one sign are left out.)  For each of them there is an identity
\begin{equation}\label{eq:cert}
\pi_1\,q=\pi_2\,p+\pi_3,
\end{equation}
where $\pi_1\ne0$, $\pi_2$ and $\pi_3\ne0$ are polynomials with nonnegative integer coefficients.  For positive values of the variables $\pi_1>0$, $\pi_2\ge0$ and $\pi_3>0$, so $p\ge0$ implies $q>0$.  We found the identities by linear programming and checked them in integer arithmetic; they are in the supplementary files, with the scripts that check them.

\emph{(A2)}  Before it is normalised, the pair $z(\lambda)$ is linear in $\lambda$, so $\vphi_2-\vphi_1$ at $z(\lambda)$ is $g_0+g_1\lambda+g_2\lambda^2$ times a positive factor.  Two of the implications are: if $g_0\ge0$, then $g_1>0$ and $g_2>0$.  They give the first statement of (A2).  The other two are: if $g_0\le0$, then the two inequalities of the second statement hold.

\emph{(A3)}  The statement itself consists of eight implications: $-b_i\ge0$ implies $-b_{i+1}>0$, for $i=0,1,2,3$ and each of the two curves.

\section{The plane waves and the matrix \texorpdfstring{$\boldsymbol Q$}{Q}}\label{sec:waves}
Here we derive the matrix~\eqref{eq:Qform} of Section~\ref{sec:qc}.  The wave vector is parallel to $\boldsymbol i$.  In the basis~\eqref{eq:basis}
\begin{equation}\label{eq:fourier}
\begin{aligned}
\hat{\eps}&=\bigl(\tfrac1{\sqrt3}\hat\varepsilon_{11},\ \tfrac2{\sqrt6}\hat\varepsilon_{11},\ \sqrt2\,\hat\varepsilon_{12},\ \sqrt2\,\hat\varepsilon_{13},\ 0,\ 0\bigr),\\
\hat{\sig}&=\bigl(\tfrac1{\sqrt3}(\hat\sigma_{22}+\hat\sigma_{33}),\ -\tfrac1{\sqrt6}(\hat\sigma_{22}+\hat\sigma_{33}),\ 0,\ 0,\ \tfrac1{\sqrt2}(\hat\sigma_{22}-\hat\sigma_{33}),\ \sqrt2\,\hat\sigma_{23}\bigr).
\end{aligned}
\end{equation}
The energies of these fields are sums of squares,
\[
\hat{\eps}\cdot\boldsymbol C_j\cdot\hat{\eps}=\frac{h_j}3\,\hat\varepsilon_{11}^2+4\mu_j\bigl(\hat\varepsilon_{12}^2+\hat\varepsilon_{13}^2\bigr),\qquad
\hat{\sig}\cdot\boldsymbol S_j\cdot\hat{\sig}=\frac{(\hat\sigma_{22}+\hat\sigma_{33})^2}{6\gamma_j}+\frac{(\hat\sigma_{22}-\hat\sigma_{33})^2+4\hat\sigma_{23}^2}{4\mu_j},
\]
where
\[
h_j=3\kappa_j+4\mu_j,\qquad\gamma_j=\frac{6\kappa_j\mu_j}{h_j}.
\]
We need the largest value of $(\boldsymbol m\cdot\hat{\eps})^2/(\hat{\eps}\cdot\boldsymbol C_j\cdot\hat{\eps})$ for a given vector $\boldsymbol m$ of order six, and the same for the stresses.  By the Cauchy inequality the maximum of $(\sum c_kx_k)^2/\sum w_kx_k^2$ over $x_k$ is $\sum c_k^2/w_k$.  So
\[
\begin{aligned}
\max_{\hat{\eps}}\frac{(\boldsymbol m\cdot\hat{\eps})^2}{\hat{\eps}\cdot\boldsymbol C_j\cdot\hat{\eps}}&=\frac{(m_1+\sqrt2\,m_2)^2}{h_j}+\frac{m_3^2+m_4^2}{2\mu_j}=\boldsymbol m\cdot\boldsymbol\Gamma^\varepsilon\cdot\boldsymbol m,\\
\max_{\hat{\sig}}\frac{(\boldsymbol m\cdot\hat{\sig})^2}{\hat{\sig}\cdot\boldsymbol S_j\cdot\hat{\sig}}&=\gamma_j(\sqrt2\,m_1-m_2)^2+2\mu_j(m_5^2+m_6^2)=\boldsymbol m\cdot\boldsymbol\Gamma^\sigma\cdot\boldsymbol m
\end{aligned}
\]
with the matrices
\begin{equation}\label{eq:Gam}
\setlength{\arraycolsep}{4pt}
\boldsymbol\Gamma^\varepsilon=\begin{pmatrix}
\bA{\frac1{h_j}}&\bA{\frac{\sqrt2}{h_j}}&\z&\z&\z&\z\\[2pt]
\bA{\frac{\sqrt2}{h_j}}&\bA{\frac2{h_j}}&\z&\z&\z&\z\\
\z&\z&\bB{\frac1{2\mu_j}}&\z&\z&\z\\
\z&\z&\z&\bB{\frac1{2\mu_j}}&\z&\z\\
\z&\z&\z&\z&\bC0&\z\\
\z&\z&\z&\z&\z&\bC0\end{pmatrix},\qquad
\boldsymbol\Gamma^\sigma=\begin{pmatrix}
\bA{2\gamma_j}&\bA{-\sqrt2\gamma_j}&\z&\z&\z&\z\\
\bA{-\sqrt2\gamma_j}&\bA{\gamma_j}&\z&\z&\z&\z\\
\z&\z&\bB0&\z&\z&\z\\
\z&\z&\z&\bB0&\z&\z\\
\z&\z&\z&\z&\bC{2\mu_j}&\z\\
\z&\z&\z&\z&\z&\bC{2\mu_j}\end{pmatrix}.
\end{equation}
By~\eqref{eq:T} and~\eqref{eq:coord}
\begin{equation}\label{eq:P6}
\begin{gathered}
\boldsymbol E\cdot\boldsymbol T\cdot\boldsymbol E=\boldsymbol E\cdot\cD_j\cdot\boldsymbol E-|\boldsymbol p|^2,\qquad
\boldsymbol p=\bigl(t_1e_1^{(1)}+\sqrt5\,t_2R,\ \ t_3\boldsymbol U+t_4\boldsymbol V+\sqrt7\,t_5\boldsymbol W\bigr)=\sum_{n=1}^6\boldsymbol P_n\cdot\boldsymbol e^{(n)},\\
\boldsymbol P_1=\operatorname{diag}(t_1,t_3,t_3,t_3,t_3,t_3),\qquad
\boldsymbol P_n=\begin{pmatrix}0&t_2\,\delta_{nk}\\t_4\,\delta_{nm}&2\sqrt3\,t_5\,d_{nkm}\end{pmatrix}_{m,k=2,\dots,6}\quad(n=2,\dots,6).
\end{gathered}
\end{equation}
So $\hat{\boldsymbol E}\cdot\boldsymbol T\cdot\hat{\boldsymbol E}\ge0$ says that $|\hat{\boldsymbol p}|^2\le\hat{\boldsymbol E}\cdot\cD_j\cdot\hat{\boldsymbol E}$, that is, $(\boldsymbol m\cdot\hat{\boldsymbol p})^2\le\hat{\boldsymbol E}\cdot\cD_j\cdot\hat{\boldsymbol E}$ for every unit vector $\boldsymbol m$ of order six.  Here $\boldsymbol m\cdot\hat{\boldsymbol p}=\sum_n(\boldsymbol P_n^T\cdot\boldsymbol m)\cdot\hat{\boldsymbol e}^{(n)}$, the six fields are independent, and the energy is the sum of their energies.
So the largest value of $(\boldsymbol m\cdot\hat{\boldsymbol p})^2/(\hat{\boldsymbol E}\cdot\cD_j\cdot\hat{\boldsymbol E})$ is the sum of the six maxima found above, with the vectors $\boldsymbol P_n^T\cdot\boldsymbol m$ in place of $\boldsymbol m$, and (ii) is equivalent to the inequality for a matrix of order six only,
\begin{equation}\label{eq:Q}
\boldsymbol Q=\boldsymbol I-\sum_{n=1}^6\boldsymbol P_n\cdot\boldsymbol\Gamma_n\cdot\boldsymbol P_n^T\ \ge\ 0,
\end{equation}
where $\boldsymbol\Gamma_n$ is $\boldsymbol\Gamma^\varepsilon$ if the field $\boldsymbol e^{(n)}$ is a strain and $\boldsymbol\Gamma^\sigma$ if it is a stress.  The multiplication of the matrices gives the form~\eqref{eq:Qform} with the numbers $q_{mn}$ given in~\eqref{eq:ee2}, \eqref{eq:ss2}, \eqref{eq:se3} and~\eqref{eq:es3}.

\section{The blue block of \texorpdfstring{$\boldsymbol Q$}{Q} for well-ordered phases}\label{sec:blue}
\emph{The lower curve.}  In~\eqref{eq:Q} $\boldsymbol\Gamma_1=\boldsymbol\Gamma^\sigma$ and $\boldsymbol\Gamma_2=\dots=\boldsymbol\Gamma_6=\boldsymbol\Gamma^\varepsilon$.  With $\kappa=\kappa_2$, $\mu=\mu_2$, $h=3\kappa+4\mu$ and $\gamma=6\kappa\mu/h$ the numbers in~\eqref{eq:Qform} are
\begin{equation}\label{eq:se3}
\begin{gathered}
q_{11}=2\gamma t_1^2+\Bigl(\frac1\mu+\frac2h\Bigr)t_2^2,\qquad q_{12}=\frac{t_2\,[2\mu t_4+(3\kappa+8\mu)t_5]}{\sqrt2\,\mu h}-\sqrt2\,\gamma t_1t_3,\\
q_{22}=\gamma t_3^2+\frac{2\mu t_4^2+8\mu t_4t_5+3(\kappa+4\mu)t_5^2}{2\mu h},\\
q_{33}=\frac{4\mu t_4^2+8\mu t_4t_5+(21\kappa+32\mu)t_5^2}{4\mu h},\qquad
q_{44}=2\mu t_3^2+\frac{2\mu t_4^2-8\mu t_4t_5+(9\kappa+20\mu)t_5^2}{2\mu h} .
\end{gathered}
\end{equation}
Let $\ell(z)=1$ and $g=\sqrt{(1+\theta)/\theta}$.  With~\eqref{eq:se4} the bracket in $q_{12}$ is $\frac{3\sqrt3}{\sqrt5}(\kappa_2+2\mu_2)\,r>0$, and $q_{12}$ is a difference of two positive numbers, proportional to $\sqrt\theta$ and to $\sqrt{1+\theta}$.  So the determinant of the block is
\begin{equation}\label{eq:det}
(1-q_{11})(1-q_{22})-q_{12}^2=\theta\,(b_1g^2+2b_2g-b_3),\qquad b_2>0,
\end{equation}
where $b_1$, $b_2$, $b_3$ do not depend on $\theta$.  The common points of the line~\eqref{eq:L} with the level curve $\psi(X,Y)=c$ are the zeros of the polynomial
\begin{equation}\label{eq:P}
\begin{gathered}
\Theta(\lambda)=(1+\lambda)\,L\,\bigl[(X+3\kappa_2)(Y+2\mu_1)-c\,(X+3\kappa_1)(Y+2\mu_2)\bigr],\\
X=\frac{4(\mu_i+\mu_j\lambda)}{1+\lambda},\qquad Y=Y_j+\frac\epsilon{L} .
\end{gathered}
\end{equation}
The degree of $\Theta=\Theta_2\lambda^2+\Theta_1\lambda+\Theta_0$ is at most two.  Let $\Delta=\Theta_1^2-4\Theta_2\Theta_0$, also if $\Theta_2=0$.
If the line touches the level curve, then $\Delta=0$: either $\Theta$ has a double zero, or it is a constant.  A direct computation gives for the value of $c$ from~\eqref{eq:disc}
\begin{equation}\label{eq:discA}
(b_1g^2-b_3)^2-4b_2^2g^2=\Bigl[\frac{9(\kappa_2+2\mu_2)\,r^2}{10\mu_2(3\kappa_2+4\mu_2)^2}\Bigr]^2\Delta .
\end{equation}
So for $\Delta=0$ we have $b_1g^2-b_3=\pm2b_2g$, and the determinant~\eqref{eq:det} is either zero or $4b_2g\theta>0$.

\emph{The upper curve.}  In~\eqref{eq:Q} $\boldsymbol\Gamma_1=\boldsymbol\Gamma^\varepsilon$ and $\boldsymbol\Gamma_2=\dots=\boldsymbol\Gamma_6=\boldsymbol\Gamma^\sigma$.  With $\kappa=\kappa_1$, $\mu=\mu_1$, $h=3\kappa+4\mu$ and $\gamma=6\kappa\mu/h$
\begin{equation}\label{eq:es3}
\begin{gathered}
q_{11}=\frac{t_1^2}h+(4\mu+\gamma)\,t_2^2,\qquad q_{12}=\frac{\sqrt2}h\bigl\{t_1t_3-2\mu t_2\,[3\kappa t_4+(3\kappa+8\mu)t_5]\bigr\},\\
q_{22}=\frac{2t_3^2}h+\frac{4\mu}h\bigl[3\kappa t_4^2-6\kappa t_4t_5+(9\kappa+8\mu)t_5^2\bigr],\\
q_{33}=\frac{t_3^2}{2\mu}+\frac{3\mu}h\bigl[4\kappa t_4^2-4\kappa t_4t_5+(7\kappa+8\mu)t_5^2\bigr],\qquad
q_{44}=\frac{4\mu}h\bigl[3\kappa t_4^2+6\kappa t_4t_5+2(3\kappa+2\mu)t_5^2\bigr] .
\end{gathered}
\end{equation}
Let $\ell(z)=1$.  With~\eqref{eq:es4} the bracket in $q_{12}$ is $\frac{3\sqrt3}{\sqrt5\,\mu_1}(\kappa_1+2\mu_1)\,r>0$, so $q_{12}$ is again a difference of two positive numbers, proportional to $\sqrt{1+\theta}$ and to $\sqrt\theta$.  The determinant has the form~\eqref{eq:det} with other coefficients $b_1$, $b_2>0$, $b_3$, and for the value of $c$ from~\eqref{eq:disc2}
\begin{equation}\label{eq:disc2A}
(b_1g^2-b_3)^2-4b_2^2g^2=\Bigl[\frac{18(\kappa_1+2\mu_1)\,g^2r^2}{5\mu_1(3\kappa_1+4\mu_1)^2}\Bigr]^2\Delta .
\end{equation}
The conclusion is the same.

\emph{The forms $\epsilon\vphi_0$ and $\epsilon\vphi_k$ are positive definite.}  For the lower curve they are sums of $\phi$ and of a nonnegative form.  For the upper curve, where $j=1$, we have $-\phi\ge\frac{2\sigma^2}{3\kappa_1}+\frac{7\tau^2}{\mu_1}$, and by the inequality of Cauchy
$\frac{2(\sigma+\tau)^2}{3(\kappa_1+2\mu_1)}\le\frac{21\kappa_1+2\mu_1}{21\kappa_1+42\mu_1}\bigl(\frac{2\sigma^2}{3\kappa_1}+\frac{7\tau^2}{\mu_1}\bigr)$, so $-\vphi_0$ is positive definite.  In the same way $-\vphi_1$ is at least a positive multiple of $\frac{16\mu_1^2}{3\kappa_1}\sigma^2-8\mu_1\sigma\tau+(21\kappa_1+24\mu_1)\tau^2$, which is positive definite.

\section{Details of the numerical calculations}\label{sec:num}
\emph{The search for laminates} (Section~\ref{sec:lam}).  For a value $t_0$ of $t_\kappa$ we maximise $\pm\ln c(\kappa_*,\mu_*)-\varrho\,(t_\kappa-t_0)^2$, where $c$ is the function~\eqref{eq:psi} and $\varrho$ is a
penalty, $30$ at first and $3000$ at the end, so that $t_\kappa$ differs from $t_0$ by less than $3\cdot10^{-3}$; the remaining difference is removed by moving the point along its curve~\eqref{eq:curve}.  The method is the quasi-Newton method BFGS with exact gradients.  The search had three stages.  In the first stage, without the rotation steps,
random trees with $20$ leaves were optimised, at least $36$ of them at each of the seven values $t_0=0.1$, $0.2$, $0.35$, $0.5$, $0.65$, $0.8$, $0.9$.  In the second stage, at each of the nine values $t_0=0.1,\dots,0.9$, the best trees were extended to $40$ leaves, by five leaves at a time with an optimisation after each extension.  In the third stage the rotation steps were added, one after another, and
all variables were optimised together.  In the last two stages the best trees of all nine values of $t_0$ were used as starting points for every value.  When the third stage was repeated from its own results, the gaps of pair~B changed by less than 0.1 per cent.
For pair~B the search was continued to the ten values $t_0=0.01$, $0.02$, $0.03$, $0.05$, $0.07$ and $0.93$, $0.95$, $0.97$, $0.98$, $0.99$, and for the pairs~A, D and~E to the first five of them, with new random trees at some of these values and with the trees of the neighbouring values as starting points.  There $\varrho$ is
multiplied by $[0.09/(t_0(1-t_0))]^2$, so that the deviation of $t_\kappa$ remains small.  For the pairs I, J and~K the trees were optimised at $t_0=0.1$, $0.3$, $0.5$ and $0.7$, not all of them in the third stage, and for the upper curve of pair~K at all nine values, in the first stage only.  At the other values of $t_\kappa$ we use for these pairs the differential laminates and the structures of Sigmund.

\emph{An independent check.}  The moduli of all trees were recomputed with an independently written code for the laminations and the polycrystal; they agree to $8\cdot10^{-15}$.

\emph{The shear modulus of the structures of Sigmund} (Section~\ref{sec:khs}).  The tensor of the honeycomb cross-section of a rod is found from a planar cell problem, and the tensor of the structure from a
three-dimensional one, with linear finite elements on meshes that contain all interfaces.  On every mesh $\kappa_*$ is equal to its exact value up to the accuracy of the solver.  The computed $\mu_*$ decreases when the mesh is refined, and we extrapolate it from three meshes.  For Table~\ref{tab:tilings} the finest mesh has $4.1\cdot10^{4}$ to $9.5\cdot10^{5}$ tetrahedra, depending on the tiling, and for the other results with C15 cells it has $2.1\cdot10^5$ (pairs~A--E) and $7.1\cdot10^5$ (the pairs I, J and~K).  For Tables~\ref{tab:attain} and~\ref{tab:pairI} these structures were computed at the tabulated values of $\kappa_*$.  For pair~B at $x=1/2$, where both sets of meshes were used, the extrapolated gaps differ by $0.1$ per cent at both curves.  For the lower curve of the pairs I, J and~K at $t_\kappa=0.1$ one more mesh, with $1.7\cdot10^6$ tetrahedra, increases the extrapolated gaps by $0.3$ to $1.0$ per cent.

\emph{The optimised cells} (Section~\ref{sec:cells}).  For the lower curve the period is divided into $15552$ tetrahedra for $x=1/4$, $1/2$ and $3/4$ and into $4608$ for $x=1/32$, $1/16$, $1/8$, $7/8$, $15/16$ and $31/32$, and each of them into eight finite elements.
For the upper curve the phases are interchanged, and the period is divided into $4608$ tetrahedra, with $27$ finite elements each for $x=1/32$, $1/16$, $1/8$, $1/4$, $1/2$, $15/16$ and $31/32$ and with $64$ for $x=5/8$, $3/4$, $13/16$ and $7/8$.

\emph{The optimisation.}  The function is computed for the polycrystal~\eqref{eq:sc} of the cell, with $t_0$ equal to the value of $t_\kappa$ at the start.  The method is L-BFGS-B with exact gradients, in up to four passes.  Some of the optimisations were started from the design found for another $x$, and the better result was kept.  A normal has no effect when one of the two proportions is zero;
before every pass such normals are given the direction, among $48$, in which the function grows fastest.

\emph{Accuracy.}  An optimiser can exploit the errors of the discretisation.  Therefore every design was solved again on finer finite-element meshes.  For example, for the lower curve at $x=1/2$ the gaps on the meshes with $1.2\cdot10^5$ and $4.2\cdot10^5$ elements are $2.06\cdot10^{-2}$ and $1.97\cdot10^{-2}$.  For the upper curve the error has the opposite sign: at $x=3/4$ the gaps on the meshes with $2.9\cdot10^5$, $5.8\cdot10^5$ and $1.0\cdot10^6$ elements are $1.25\cdot10^{-2}$, $1.38\cdot10^{-2}$ and $1.50\cdot10^{-2}$.
So at the upper curve the gaps on the finest mesh, here $1.0\cdot10^6$ elements for every $x$, are still too small.

For the pairs I, J and~K at the lower curve the error of the mesh makes $\kappa_*$ too large, and it can exceed the upper HS bound at the volume fraction of the design.  Near the point $\BM_1$ an optimiser gains only from this error.  So for these cells $\kappa_*$ is replaced in the maximised function by the smaller one of $\kappa_*$ and this bound.  The period is divided into $4608$ tetrahedra with $64$ finite elements each.
The designs were solved again with $5.8\cdot10^5$ and $1.0\cdot10^6$ elements, and $\kappa_*$ and $\mu_*$ were extrapolated linearly in the mesh size.  The extrapolation from another pair of meshes, with $2.9\cdot10^5$ and $1.0\cdot10^6$ elements, changes the gaps by less than $2$ per cent.

\section{R code for the bounds}\label{sec:code}
The function \texttt{gBounds} finds the two curves of Table~\ref{tab:third}.  Its arguments are the moduli $\kappa_1,\mu_1,\kappa_2,\mu_2$; if $\kappa_1<\kappa_2$, the phases are exchanged.  For each curve it returns the case (the HS point, the Berryman--Milton point, or the root), the value of $s$, the third point $(\kappa_0,\mu_0)$ and the constant $c$ of~\eqref{eq:c0}.  The conditions~\eqref{eq:HSl}--\eqref{eq:BMu} are checked by the signs of $\Phi_\mp$ at $s=0$ and $s=1$.  The function \texttt{mBounds} gives the two bounds on $\mu_*$ at given values of $\kappa_*$.  The function \texttt{plotBounds} draws the two curves in a pdf file, with the moduli of the phases and a table of the bounds, and prints this table.  The code uses only the standard functions of R; it is also in the supplementary file \texttt{bounds3d.R}.
\par\vskip0pt plus4\baselineskip\penalty-100\vskip0pt plus-4\baselineskip
\begin{lstlisting}
# The two curves that bound the set of the moduli (k, m) of the isotropic
# composites of the phases (k1, m1) and (k2, m2), for all volume fractions.
# k: bulk modulus, m: shear modulus.  Any units, the same for all moduli.
gBounds <- function(k1, m1, k2, m2) {
  stopifnot(k1 > 0, m1 > 0, k2 > 0, m2 > 0, k1 != k2, m1 != m2)
  if (k1 < k2) return(gBounds(k2, m2, k1, m1))    # so that k1 > k2

  HS <- function(k, m) c(-4*m/3, -m*(9*k + 8*m)/(6*(k + 2*m)))
  if (m1 < m2) {                                  # badly ordered phases
    point <- c("HS1", "HS2")
    s <- c(NA, NA)
    p <- rbind(HS(k1, m1), HS(k2, m2))
  } else {                                        # well-ordered phases
    dk <- k1 - k2
    dm <- m1 - m2
    E  <- 3*k1*(3*m1 + 4*m2) + 4*m2*(5*m1 + 2*m2)
    H  <- 21*k2*(m1 + m2) + 8*m1*(3*m1 + 4*m2)
    Rm <- (3*k2 + 8*m2)^2*dm + 42*m2^2*dk + 9*(k2 + 2*m2)*dk*dm
    Rp <- (3*k1 + 8*m1)^2*dm + 42*m1^2*dk - 9*(k1 + 2*m1)*dk*dm
    ms <- function(s) s*m1 + (1 - s)*m2

    lower <- function(s) {                        # P, Q, D of the lower curve
      d <- s*(1 - s)*dk*dm
      list(P = m2*(s*(3*k2 + 4*m2)*(48*k1*m2 + 56*m1*m2 + 15*k1*m1) +
                   (1 - s)*(9*k2 + 8*m2)*E + 408*m2*d),
           Q = s*m2*(3*k2 + 4*m2)*(21*k1 + 2*m1 + 40*m2) +
               3*(1 - s)*(k2 + 2*m2)*E + 36*m2*d,
           D = 5*m2*(3*k2 + 4*m2)*E*Rm +
               60*m2^2*dk*dm*(3*(1 - s)^2*(5*k2 + 12*m2)*E - s^2*(3*k2 + 4*m2)*
                              (114*k1*m2 - 9*k1*m1 - 20*m1*m2 + 272*m2^2)))
    }
    upper <- function(s) {                        # P, Q, D of the upper curve
      d <- s*(1 - s)*dk*dm
      list(P = ms(s)*(s*m1*(9*k1 + 8*m1)*H + 2*(1 - s)*m2*(3*k1 + 4*m1)*
                      (48*k2*m1 + 56*m1*m2 + 15*k2*m2)) + 144*m1^2*m2*d,
           Q = ms(s)*(3*s*(k1 + 2*m1)*H + 2*(1 - s)*m2*(3*k1 + 4*m1)*
                      (21*k2 + 2*m2 + 40*m1)) - 42*m1*m2*d,
           D = 10*m2*ms(s)^2*(3*k1 + 4*m1)*H*Rp +
               30*m1*m2*dk*dm*(2*(1 - s)^2*m2^2*(3*k1 + 4*m1)*
                               (168*k2*m1 + 21*k2*m2 + 88*m1*m2 + 192*m1^2) -
                               s^2*m1^2*(27*k1 + 40*m1)*H))
    }
    Phi <- function(s, curve) {
      z <- curve(s)
      6*dk*(z$P + 2*m1*z$Q)*(z$P + 2*m2*z$Q) -
        (4*ms(s) + 3*k1)*(4*ms(s) + 3*k2)*z$D
    }
    root <- function(curve)
      uniroot(Phi, c(0, 1), curve = curve, tol = 1e-13, maxiter = 10000)$root
    third <- function(s, curve) { z <- curve(s); c(-4*ms(s)/3, -z$P/(2*z$Q)) }

    # the three cases of the lower curve, then those of the upper curve
    if (Phi(0, lower) <= 0)      { sl <- 0;           pl <- "HS2" }
    else if (Phi(1, lower) >= 0) { sl <- 1;           pl <- "BM1" }
    else                         { sl <- root(lower); pl <- "root" }
    if (Phi(1, upper) <= 0)      { su <- 1;           pu <- "HS1" }
    else if (Phi(0, upper) >= 0) { su <- 0;           pu <- "BM2" }
    else                         { su <- root(upper); pu <- "root" }
    point <- c(pl, pu)
    s <- c(sl, su)
    p <- rbind(third(sl, lower), third(su, upper))
  }
  k0 <- p[, 1]
  m0 <- p[, 2]
  list(phases = list(k1 = k1, m1 = m1, k2 = k2, m2 = m2),
       curves = data.frame(point, s, k0, m0,
                           c = (k0 - k2)*(m1 - m0)/((k1 - k0)*(m0 - m2)),
                           row.names = c("lower", "upper")))
}

# The bounds on the shear modulus at given values k of the bulk modulus.
mBounds <- function(b, k) {
  q <- b$phases
  t <- (k - q$k2)/(q$k1 - q$k2)
  stopifnot(t >= 0, t <= 1)
  m <- function(c) q$m2 + (q$m1 - q$m2)*t/(t + c*(1 - t))
  data.frame(k, lower = m(b$curves["lower", "c"]),
                upper = m(b$curves["upper", "c"]))
}

# The bounds in a pdf file: the two curves, the moduli of the phases and a
# table of the bounds at n values of the bulk modulus.  The table is also
# printed.
plotBounds <- function(b, file = "bounds3d.pdf", n = 11) {
  q <- b$phases
  k <- c(q$k1, q$k2)
  m <- c(q$m1, q$m2)
  tab <- mBounds(b, seq(q$k2, q$k1, length.out = n))
  g <- mBounds(b, seq(q$k2, q$k1, length.out = 401))
  info <- c("Moduli of the phases",
            sprintf("  phase %d: k = %.6g, m = %.6g", 1:2, k, m), "",
            "Curves",
            sprintf("  %s: %-4s  c = %.6g", rownames(b$curves),
                    b$curves$point, b$curves$c), "",
            "Bounds on m",
            capture.output(print(tab, digits = 6, row.names = FALSE)))

  pdf(file, width = 9, height = 5, title = "Bounds")
  layout(matrix(1:2, 1), widths = c(3, 2))
  par(mar = c(4.5, 4.5, 1, 1), las = 1)
  plot(k, m, type = "n",
       xlim = extendrange(k, f = 0.1), ylim = extendrange(m, f = 0.1),
       xlab = "bulk modulus k", ylab = "shear modulus m")
  polygon(c(g$k, rev(g$k)), c(g$lower, rev(g$upper)),
          col = "grey90", border = NA)
  lines(g$k, g$upper, col = "red", lwd = 2)
  lines(g$k, g$lower, col = "blue", lwd = 2)
  points(k, m, pch = 19)
  text(k, m, c("phase 1", "phase 2"),
       pos = if (m[1] > m[2]) c(3, 1) else c(1, 3))
  legend(if (m[1] > m[2]) "topleft" else "topright", bty = "n", lwd = 2,
         legend = c("upper bound", "lower bound"), col = c("red", "blue"))
  par(mar = c(1, 0, 1, 0))
  plot.new()
  text(0, 1, paste(info, collapse = "\n"), adj = c(0, 1),
       family = "mono", cex = 0.8)
  dev.off()

  print(tab, digits = 6, row.names = FALSE)
  invisible(tab)
}
\end{lstlisting}
For example, for the phases $(1,1)$ and $(0.1,0.1)$ (pair A of Table~\ref{tab:ex}):
\begin{lstlisting}
> source("bounds3d.R")
> b <- gBounds(1, 1, 0.1, 0.1)
> print(b$curves, digits = 6)
      point        s        k0        m0        c
lower  root 0.603265 -0.857251 -0.216285 1.982040
upper  root 0.101364 -0.254970 -0.443721 0.751044
> mBounds(b, 0.5)
    k     lower     upper
1 0.5 0.3588029 0.5642034
> plotBounds(b, "pairA.pdf", n = 5)
     k    lower    upper
 0.100 0.100000 0.100000
 0.325 0.229569 0.376656
 0.550 0.401807 0.613979
 0.775 0.641947 0.819800
 1.000 1.000000 1.000000
\end{lstlisting}

\begin{thebibliography}{99}\small
\setlength{\itemsep}{0pt}
\bibitem{Avellaneda87} M.~Avellaneda, Iterated homogenization, differential effective medium theory and applications, \emph{Comm.\ Pure Appl.\ Math.} 40 (1987) 527--554.
\bibitem{Avellaneda87b} M.~Avellaneda, Optimal bounds and microgeometries for elastic two-phase composites, \emph{SIAM J.\ Appl.\ Math.} 47 (1987) 1216--1228.
\bibitem{BM88} J.~G.~Berryman and G.~W.~Milton, Microgeometry of random composites and porous media, \emph{J.\ Phys.\ D: Appl.\ Phys.} 21 (1988) 87--94.
\bibitem{CherkaevBook} A.~Cherkaev, \emph{Variational Methods for Structural Optimization}, Applied Mathematical Sciences 140, Springer, New York, 2000.
\bibitem{CG92} A.~V.~Cherkaev and L.~V.~Gibiansky, The exact coupled bounds for effective tensors of electrical and magnetic properties of two-component two-dimensional composites, \emph{Proc.\ Roy.\ Soc.\ Edinburgh Sect.\ A} 122 (1992) 93--125.
\bibitem{CG93} A.~V.~Cherkaev and L.~V.~Gibiansky, Coupled estimates for the bulk and shear moduli of a two-dimensional isotropic elastic composite, \emph{J.\ Mech.\ Phys.\ Solids} 41 (1993) 937--980.
\bibitem{FM86} G.~A.~Francfort and F.~Murat, Homogenization and optimal bounds in linear elasticity, \emph{Arch.\ Rational Mech.\ Anal.} 94 (1986) 307--334.
\bibitem{Gibiansky99} L.~V.~Gibiansky, Effective properties of a plane two-phase elastic composites: coupled bulk-shear moduli bounds, in \emph{Homogenization: In Memory of Serguei Kozlov} (V.~Berdichevsky, V.~Jikov and G.~Papanicolaou, eds.), Series on Advances in Mathematics for Applied Sciences 50, World Scientific, Singapore, 1999, pp.~214--258.
\bibitem{G2D} L.~V.~Gibiansky, The bulk and shear moduli of planar two-phase elastic isotropic composites. Part~I: the $G$-closure bounds and their attainability, submitted to arXiv, 2026.
\bibitem{GL93} L.~V.~Gibiansky and R.~Lakes, Bounds on the complex bulk modulus of a two-phase viscoelastic composite with arbitrary volume fractions of the components, \emph{Mech.\ Mater.} 16 (1993) 317--331.
\bibitem{GL97} L.~V.~Gibiansky and R.~Lakes, Bounds on the complex bulk and shear moduli of a two-dimensional two-phase viscoelastic composite, \emph{Mech.\ Mater.} 25 (1997) 79--95.
\bibitem{GS00} L.~V.~Gibiansky and O.~Sigmund, Multiphase composites with extremal bulk modulus, \emph{J.\ Mech.\ Phys.\ Solids} 48 (2000) 461--498.
\bibitem{HS63} Z.~Hashin and S.~Shtrikman, A variational approach to the theory of the elastic behaviour of multiphase materials, \emph{J.\ Mech.\ Phys.\ Solids} 11 (1963) 127--140.
\bibitem{Hill63} R.~Hill, Elastic properties of reinforced solids: some theoretical principles, \emph{J.\ Mech.\ Phys.\ Solids} 11 (1963) 357--372.
\bibitem{Kern26} C.~Kern, Limits to the elastic moduli of three-dimensional composites, arXiv:2612.35862 (2026).
\bibitem{Gm3D} C.~Kern and L.~V.~Gibiansky, Coupled bounds on the effective bulk and shear moduli of three-dimensional isotropic two-phase elastic composites by isotropic translations, in preparation, 2026.
\bibitem{LC84} K.~A.~Lurie and A.~V.~Cherkaev, $G$-closure of a set of anisotropically conducting media in the two-dimensional case, \emph{J.\ Optim.\ Theory Appl.} 42 (1984) 283--304.
\bibitem{LC84a} K.~A.~Lurie and A.~V.~Cherkaev, Exact estimates of conductivity of composites formed by two isotropically conducting media taken in prescribed proportion, \emph{Proc.\ Roy.\ Soc.\ Edinburgh Sect.\ A} 99 (1984) 71--87.
\bibitem{Milton85} G.~W.~Milton, The coherent potential approximation is a realizable effective medium scheme, \emph{Comm.\ Math.\ Phys.} 99 (1985) 463--500.
\bibitem{MiltonBook} G.~W.~Milton, \emph{The Theory of Composites}, Cambridge Monographs on Applied and Computational Mathematics 6, Cambridge University Press, Cambridge, 2002.
\bibitem{Milton21} G.~W.~Milton, Some open problems in the theory of composites, \emph{Phil.\ Trans.\ R.\ Soc.\ A} 379 (2021) 20200115.
\bibitem{Sigmund00} O.~Sigmund, A new class of extremal composites, \emph{J.\ Mech.\ Phys.\ Solids} 48 (2000) 397--428.
\bibitem{Walpole66} L.~J.~Walpole, On bounds for the overall elastic moduli of inhomogeneous systems---I, \emph{J.\ Mech.\ Phys.\ Solids} 14 (1966) 151--162.
\end{thebibliography}
\end{document}